\documentclass[aps,pre,reprint,superscriptaddress,amsmath,amssymb,floatfix]{revtex4-2}
\usepackage[T1]{fontenc}
\usepackage{graphicx}
\usepackage{bm}
\usepackage{xcolor}
\usepackage[colorlinks=true,linkcolor=blue,citecolor=blue,urlcolor=blue]{hyperref}

\newcommand{\Pe}{\mathrm{Pe}}
\newcommand{\J}{\mathsf{J}}
\newcommand{\one}{\mathsf{I}}
\newcommand{\E}{\mathsf{E}}
\newcommand{\Ss}{\mathsf{S}}
\newcommand{\Sig}{\bm{\Sigma}}
\newcommand{\tr}{\mathrm{tr}\,}
\newcommand{\sgn}{\mathrm{sgn}}
\newcommand{\Var}{\mathrm{Var}}
\newcommand{\Dd}{\mathcal{D}}
\newcommand{\Gy}{\mathcal{G}}

\begin{document}

\title{Odd diffusion in two-dimensional random landscapes: Height and shape of the percolating level}

\author{Yu Zhang}
\affiliation{School of Physics and Electronics, Hunan University, Changsha 410082, China}
\author{Yi Hu}
\affiliation{Hubei Medical Devices Quality Supervision and Test Institute, Wuhan 430075, China}
\author{Wenjie Cai}
\affiliation{School of Physics and Electronics, Hunan University, Changsha 410082, China}
\author{Gongyi Wang}
\affiliation{School of Physics and Electronics, Hunan University, Changsha 410082, China}
\author{Zihan Huang}
 \email{huangzih@hnu.edu.cn}
\affiliation{School of Physics and Electronics, Hunan University, Changsha 410082, China}

\begin{abstract}
Particles with an odd mobility, such as skyrmions or charged particles in a magnetic field, drift along equipotentials as well as downhill. At large P\'eclet number $\Pe$, their diffusion in a two-dimensional random landscape is known to be controlled by the level at which the landscape percolates. We show that comparing a landscape with its mirror image, in which the potential changes sign, makes this level measurable. For every periodic realization, the ratio $R$ of the two diffusivities is proportional to a Boltzmann average over a positive weight, the one known to fix the Hall conductivity, whereas the Hall angles at weak drive are equal. For a speckle-type mirror pair at a disorder strength of $k_BT$, $R$ rises from 1.08 for ordinary particles to 1.31 at an odd coupling $\kappa=3$, and at $\Pe=10^4$, $\ln R$ agrees within its errors with the value set by the percolating level, which we determine geometrically. To separate connectivity from low-order statistics, we construct a mirror pair whose members share all statistics up to three points. At a disorder strength of $0.5k_BT$, the two diffusivities agree within 0.1\% for ordinary particles, whereas odd particles at $\Pe=10^4$ ($\kappa=2\times10^4$) diffuse 39\% more slowly in the member with the higher percolating level. Finally, a scaling argument predicts that a percolating level at which the potential is flat to order $\mu$ changes the dispersion exponent from $10/13$ to $10/(10+3\mu)$, and the effective exponents measured for $\mu=2$, 3, and 5 support it.
\end{abstract}

\maketitle

\section{Introduction}\label{sec:intro}

Many particles respond to a force with a velocity that is not parallel to it. A magnetic skyrmion is deflected by its gyrotropic force~\cite{Thiele1973,NagaosaTokura2013,Fert2017}, a charged Brownian particle by the Lorentz force~\cite{ChunDurangNoh2018,Vuijk2019,Abdoli2020}, and a vortex in a superconductor by the Magnus force~\cite{AoThouless1993,Blatter1994}. In the overdamped limit such particles have an \textit{odd mobility}~\cite{PoggioliLimmer2023}: their mobility tensor has an antisymmetric part, which rotates the response to a force by a fixed angle. The odd part does no work, so it leaves the Boltzmann distribution unchanged, but it changes how density fluctuations relax. Odd diffusion produces fluxes perpendicular to density gradients~\cite{Hargus2021,Fruchart2023}, oscillatory force correlations in equilibrium~\cite{Kalz2024}, and self-diffusion that is enhanced rather than hindered by collisions~\cite{Kalz2022}; lattice versions of chiral motion have been worked out in detail~\cite{WojcikKalz2026,Kalz2026review}. On percolation clusters above the threshold chirality enhances diffusion~\cite{Uhlig2026JCP}, and on critical clusters a fully chiral walker follows the hulls of the clusters, with exponents set by percolation geometry alone~\cite{Uhlig2026hull}. In a smooth landscape the odd drift acts in the same way: it carries particles along equipotentials, and the hull of the percolating level becomes the stochastic layer of Sec.~\ref{sec:layer}. The thermal diffusion of skyrmions~\cite{Dohi2023,HlushchenkoEtAl2026SAF} has been simulated~\cite{WeissenhoferNowak2020,Rieger2023,Hlushchenko2026} and measured in pinning landscapes~\cite{Zazvorka2019,Brems2025,Frohlich2026}; Ref.~\cite{Reichhardt2022RMP} reviews skyrmions in disorder. In a disordered environment, the question is which property of the disorder controls the long-time diffusion of such particles~\cite{YuNingChen2025,Wang2026}.

For ordinary Brownian particles, two limits are well understood. At weak disorder the long-time diffusivity is a series in the disorder strength whose coefficients are moments and correlation functions of the potential~\cite{Zwanzig1988,BouchaudGeorges1990,DeanDrummondHorgan2007}; in two dimensions a duality fixes it exactly for landscapes whose statistics are symmetric under a change of sign~\cite{Dykhne1971,DeanDrummondHorgan2007}. At strong disorder, critical-path arguments place the bottleneck at the level at which the landscape first percolates~\cite{AHL1971}. For odd particles a third limit appears when the odd part of the mobility dominates. Transport then follows the contours of the landscape, and three lines of work have shown that it is controlled by the contour that percolates. In magnetotransport, an inhomogeneous conductor in a strong magnetic field carries its current along the percolating contour~\cite{DreizinDykhne1973,Isichenko1989,Isichenko1992,Ruzin1993}. Electrons thermally activated above a quantum Hall plateau, whose local conductivity has exactly the form of the problem studied here~\cite{SimonHalperin1994,FoglerShklovskii1995,PolyakovShklovskii1995}, conduct along the percolation network~\cite{PolyakovShklovskii1995}, and in the high-temperature regime of quantum Hall transitions the longitudinal conductance scales as the power $10/13$ of the amplitude of the local Hall-conductivity fluctuations, an exponent obtained by resummed perturbation theory~\cite{Floser2011} and, through the temperature dependence of the peak conductance, from experiments on GaAs electron gases~\cite{Floser2013}. In advection--diffusion, a tracer in a steady, incompressible random flow spreads in a stochastic layer around the percolating streamline, with an effective diffusivity proportional to the power $10/13$ of the P\'eclet number~\cite{Isichenko1989,Gruzinov1990,IsichenkoKalda1991,Isichenko1992}; random flows that change in time give other exponents~\cite{Ottaviani1992,ReussMisguich1996,Vlad1998}. Translated to odd Brownian particles, these results state that at large P\'eclet number the diffusivity is the Boltzmann factor of the percolating level times the dispersion of a passive tracer [Eq.~\eqref{eq:layer} below].

This statement leaves several questions open. It identifies the percolating level only asymptotically. At finite P\'eclet number transport is spread over a layer of levels~\cite{ParkHou2004}, and it is not known how precisely a given P\'eclet number selects the level, or how the selected level can be read off from transport. In statistically symmetric landscapes, and in their monotone transforms, the percolating level coincides with the median of the one-point distribution, so the role of connectivity has not been separated from that of the one-point statistics.

If odd transport depends on connectivity, odd particles should distinguish two kinds of disorder that share their low-order statistics but differ in connectivity, and ordinary particles at weak disorder should not. That low-order statistics do not fix connectivity is known~\cite{JiaoEtAl2009}: porous media with equal histograms and covariances can have very different flows~\cite{ZinnHarvey2003}, two-point correlation functions are degenerate~\cite{SkolnickTorquato2021}, $k$-wise independent percolation models may or may not percolate, for every $k$~\cite{BenjaminiGGPeled2012}, and recent examples include random fields~\cite{Zhang2026} and two-phase composites~\cite{Goel2026} whose statistics agree up to a given order but whose connectivity is opposite. In transport, such differences show up at high contrast, whereas ordinary diffusion at weak disorder depends only on low-order statistics~\cite{DrummondEtAl1998,DeanEtAl2004Scatterers,DeanTouya2008}.

The exponent $10/13$ follows from percolation exponents together with a finite slope of the potential at the percolating level, and it is not known whether it survives when the potential is flat there; in periodic and closed flows, exponents of this kind depend on how the flow behaves near its stagnation points~\cite{FannjiangPapanicolaou1994} or near the extrema of a shear velocity~\cite{Giona2004}. Finally, the effective conductivity that sets the diffusivity also fixes the Hall angle of the drift under a weak force, but the relation of this angle to diffusion is known only for statistically symmetric landscapes~\cite{FoglerShklovskii1995,SimonHalperin1994}.

In this work, we address these questions for odd Brownian particles in two-dimensional random landscapes by comparing a landscape $U$ with its mirror image $-U$, using Brownian dynamics, numerical homogenization, and percolation geometry. For every periodic realization, every odd coupling, and every disorder strength, the ratio $R=D[U]/D[-U]$ of the two diffusivities is proportional to an average of Boltzmann factors over one positive weight $W$, the weight that is known to fix the Hall conductivity, and the two landscapes have equal Hall angles at weak drive. The stochastic-layer law implies that this weight concentrates on the percolating level as the P\'eclet number grows, which we confirm numerically for a speckle-type field. The mirror ratio therefore measures the height of the percolating level.

We test this on two kinds of mirror pairs. The members of a speckle-type pair have the same one-point distribution and covariance. At a disorder strength of $k_BT$ their diffusivities differ by a factor of 1.31 at an odd coupling $\kappa=3$, compared with 1.08 for ordinary particles, and at $\Pe=10^4$ the level that follows from $\ln R$ agrees within its errors with the one obtained from the geometry alone. In the second kind, a landscape and its mirror image share their one-, two-, and three-point statistics but differ in connectivity. At a disorder strength of $0.5\,k_BT$, the two diffusivities agree within 0.1\% for ordinary particles, whereas odd particles at $\Pe=10^4$ ($\kappa=2\times10^4$) diffuse 39\% more slowly in the member with the higher percolating level. There $\ln R$ reaches $(93.5\pm3.0)\%$ of its percolation limit, compared with less than 3\% for ordinary particles up to $4\,k_BT$ in the same construction. At $2\,k_BT$, odd particles diffuse 31\% more slowly in this member already at $\kappa=30$.

The shape of the level matters as well. If the potential approaches it as $|U-U_c|\propto|G|^\mu$ for a smooth random field $G$, a scaling argument gives the dispersion exponent $10/(10+3\mu)$, and the effective exponents we measure support it. That the percolating level controls odd transport, the exponent $10/13$, the duality, and the Hall form of the weight were known. The expression of the mirror ratio as an average over this weight, the exponents for flat levels, and the two tests are new. Table~\ref{tab:known} in Appendix~\ref{app:tables} lists the results one by one.

The paper is organized as follows. Section~\ref{sec:model} defines the model and its mapping onto a conductor, and Sec.~\ref{sec:weight} derives the transport weight and its two limits. Section~\ref{sec:gauss} treats Gaussian landscapes, Sec.~\ref{sec:height} the height of the percolating level, Sec.~\ref{sec:flat} its shape, Sec.~\ref{sec:hall} the Hall response at weak drive, and Sec.~\ref{sec:real} physical realizations. The appendixes contain the proofs, the numerical methods, the finite-size analyses, the tests whose criteria were fixed before the runs, further landscapes, a summary of known and new results, and the data tables.

\section{Model and conductor mapping}\label{sec:model}

\subsection{Equation of motion}\label{sec:langevin}

We consider an overdamped particle in a two-dimensional potential $U(\bm r)=\sigma V(\bm r)$, where $\sigma$ sets the energy scale. For Gaussian and speckle-type landscapes $\langle V^2\rangle=1$ in the ensemble, so that $\sigma$ is the standard deviation of $U$; for the other families $V$ is defined in Table~\ref{tab:landscapes}, and its standard deviation differs from one. The position obeys
\begin{equation}
\dot{\bm r}=-\gamma^{-1}(\one+\kappa\J)\nabla U+\sqrt{2D_s}\,\bm\xi(t),
\label{eq:model}
\end{equation}
where $\J=\bigl(\begin{smallmatrix}0&-1\\1&0\end{smallmatrix}\bigr)$ rotates vectors by $\pi/2$, $\bm\xi$ is Gaussian white noise with $\langle\xi_i(t)\xi_j(t')\rangle=\delta_{ij}\delta(t-t')$, $1/\gamma$ is the diagonal part of the mobility tensor $\gamma^{-1}(\one+\kappa\J)$, and $D_s=k_BT/\gamma$ is the diffusivity without the landscape. The odd coupling $\kappa$ is the tangent of the intrinsic Hall angle, $\theta_0=\arctan\kappa$: a uniform force $\bm f$ produces the velocity $\gamma^{-1}(\one+\kappa\J)\bm f$, which makes an angle $\theta_0$ with the force. For a particle of charge $q$ with friction coefficient $\zeta$ in a magnetic field $B_z\hat{\bm z}$, the overdamped force balance gives Eq.~\eqref{eq:model} with $\kappa=-qB_z/\zeta$ and $\gamma=\zeta(1+\kappa^2)$; this limit describes the statistics of the positions~\cite{Park2026Odd}, not every microscopic current of the particle~\cite{ChunDurangNoh2018,Vuijk2019}. For a rigid skyrmion, the Thiele equation with thermal noise gives $\kappa=\Gy/\alpha\Dd$ and $\gamma=\alpha\Dd(1+\kappa^2)$, where $\Gy$ is the gyrocoupling, whose sign is that of the topological charge, $\alpha$ the Gilbert damping, and $\Dd$ the dissipation constant~\cite{Thiele1973,Schutte2014}. In both cases $D_s$ depends on $\kappa$; throughout this paper, diffusivities at different $\kappa$, and gains such as $D(\kappa)/D(0)$, are compared at the same $D_s$. The same equation defines a nonreversible Langevin sampler, in which $\kappa$ is a free parameter~\cite{Duncan2016,ReyBelletSpiliopoulos2015}. Unless stated otherwise we measure lengths in the correlation length $\ell$ of the landscape, times in $\ell^2/D_s$, and energies in $k_BT=1/\beta$. The P\'eclet number
\begin{equation}
\Pe=\kappa\beta\sigma
\label{eq:Pe}
\end{equation}
compares circulation along equipotentials, at the speed $\kappa|\nabla U|/\gamma\sim D_s\kappa\beta\sigma/\ell$, with diffusion across them over the distance $\ell$.

The odd drift is divergence free with respect to the Boltzmann factor, $\nabla\cdot(e^{-\beta U}\J\nabla U)=0$, so the Boltzmann distribution is stationary for every $\kappa$. All Brownian-dynamics simulations start from it. The long-time diffusivity $D$ is defined by $\langle|\bm r(t)-\bm r(0)|^2\rangle\simeq4Dt$; for a realization that is not isotropic, $D$ is half the trace of the diffusion tensor. Because the number of particles is fixed, the stationary density is normalized by
\begin{equation}
Z_\pm=\langle e^{\mp\beta U}\rangle,
\label{eq:Z}
\end{equation}
where $\langle\cdot\rangle$ denotes the average over a period of the landscape (or over the ensemble); $Z_+$ belongs to $U$ and $Z_-$ to the mirror landscape $-U$.

\subsection{Conductor mapping}\label{sec:mapping}

Writing the probability density as $p=e^{-\beta U}\phi$ and using $\nabla\cdot(\J\nabla g)=0$ for any smooth $g$, the Fokker--Planck equation of Eq.~\eqref{eq:model} becomes
\begin{equation}
\partial_t\bigl(e^{-\beta U}\phi\bigr)=\nabla\cdot\bigl[\Sig(\bm r)\nabla\phi\bigr],
\label{eq:conductor}
\end{equation}
with
\begin{equation}
\Sig(\bm r)=D_se^{-\beta U(\bm r)}(\one+\kappa\J).
\label{eq:Sigma}
\end{equation}
This is charge conservation in a two-dimensional conductor with local conductivity tensor $\Sig(\bm r)$: the carrier density $e^{-\beta U}$ varies in space, whereas the local Hall angle $\theta_0$ is the same everywhere. For a periodic landscape, homogenization replaces $\Sig(\bm r)$ by a constant effective tensor $\Sig^*$ (Appendix~\ref{app:proofs}), and the diffusivity is
\begin{equation}
D=\frac{\tr\Sig^*}{2Z_+}.
\label{eq:D}
\end{equation}
The same tensor gives the mean velocity under a weak uniform force, $\bm v=\Sig^*\bm f/(k_BTZ_+)$, whose direction defines the Hall angle (Sec.~\ref{sec:hall}). The adjoint cell problem gives the Onsager relation $\Sig^*(-\kappa)=\Sig^*(\kappa)^{\mathsf T}$, so $D$ is even in $\kappa$: the sign of the odd coupling, i.e., the chirality of a skyrmion or the sign of a charge, does not affect diffusion. The local tensor, Eq.~\eqref{eq:Sigma}, is that of electrons thermally activated above a quantum Hall plateau, $\propto e^{-(\Delta+\varphi)/T}(\alpha_H\one+\J)$ with $\alpha_H=1/\kappa$~\cite{FoglerShklovskii1995,PolyakovShklovskii1995}. What distinguishes the Brownian problem is the fixed particle number, which enters through $Z_+$ in Eq.~\eqref{eq:D}.

Three limits of Eq.~\eqref{eq:conductor} are known. (i)~For $\kappa=0$, the Keller--Dykhne duality~\cite{Keller1964,Dykhne1971,Mendelson1975} maps the conductor of $U$ onto that of $-U$. For a statistically isotropic, ergodic landscape whose statistics are invariant under $U\to-U$ it fixes the diffusivity, $D=D_s/\sqrt{Z_+Z_-}$~\cite{DeanEtAl2004Charged}, which is $D_se^{-\beta^2\sigma^2/2}$ for a Gaussian landscape~\cite{Dykhne1971,DeanDrummondHorgan2007}. (ii)~In the \textit{passive limit}, $\beta\sigma\to0$ at fixed $\Pe$, the local tensor becomes $D_s[(\Pe/\beta\sigma)\J+\one-\Pe\,V\J]+O(\beta\sigma)$. The constant antisymmetric term drops out of the cell problem, and what remains is the conductor $D_s(\one-\Pe\,V\J)$ of a passive tracer advected by the incompressible flow with stream function $D_s\Pe\,V$~\cite{DreizinDykhne1973,Isichenko1992}. The diffusivity then tends to $D_sF(\Pe)$, where $F$ is the dispersion of the tracer, the half trace of the symmetric part $\Ss$ of the effective tensor of $\one-\Pe\,V\J$. (iii)~For the landscapes of (i), the duality bounds the gain in diffusivity, $D(\kappa)/D(0)\le\sqrt{1+\kappa^2}$; for a finite slope of the potential at the percolating level, strong disorder, $\beta\sigma\gtrsim\kappa^{3/10}$, saturates the bound~\cite{FoglerShklovskii1995} (Secs.~\ref{sec:gauss} and \ref{sec:hall}; for flat levels, Sec.~\ref{sec:flatth}). Between these limits lies the stochastic-layer regime of Sec.~\ref{sec:gauss}, which is the subject of this paper.

\subsection{Landscapes}\label{sec:landscapes}

Each of the landscapes in Table~\ref{tab:landscapes} is designed to isolate one property. Gaussian landscapes are statistically symmetric, so their percolating level coincides with the median and with the mean. Skewed monotone transforms of a Gaussian field separate the percolating level from the mean but not from the median. The members $U$ and $-U$ of the speckle-type mirror pair have the same one-point distribution and the same covariance, but different percolating levels. In the statistically matched ensembles, $U$ and $-U$ share all statistics up to three points and differ at four. The flat-level family keeps the percolation geometry of a Gaussian field and changes only how the potential approaches the percolating level. Two further families, a two-scale field and a field with sparse deep traps, test a reversal rule (Sec.~\ref{sec:reversal}), and sparse traps on a plateau test the Hall response of pinning landscapes (Sec.~\ref{sec:traps}). All landscapes are periodic, as the cell problem by which we homogenize Eq.~\eqref{eq:conductor} requires; the boxes are much larger than $\ell$ (Appendix~\ref{app:methods}).

\begin{table*}[t]
\caption{Landscapes used in this work. $G$, $G_1$, and $G_2$ are independent Gaussian random fields with zero mean, unit variance, and correlation function $e^{-r^2/2\ell^2}$. $U_{c+}$ is the percolating level of $U$, the infimum of the levels $u$ at which the sublevel set $\{U<u\}$ percolates in an infinite system, and $U_{c-}$ that of $-U$; we assume that the critical levels of the sub- and superlevel sets of $U$ coincide, so that $U_{c-}=-U_{c+}$ (Sec.~\ref{sec:meter}).}
\label{tab:landscapes}
\begin{ruledtabular}
\begin{tabular}{p{0.15\textwidth}p{0.33\textwidth}p{0.2\textwidth}p{0.13\textwidth}p{0.1\textwidth}}
Family & Definition & Statistics of $U$ and $-U$ & $U_{c+}/\sigma$ & Section \\ \hline
Gaussian & $U=\sigma G$ & identical & 0 & \ref{sec:gauss}, \ref{sec:hall} \\
Skewed & $U=\sigma[G+c(\sqrt{1+G^2}-1)]$, $c=\pm0.6$ & different & 0 (median) & \ref{sec:gauss}, App.~\ref{app:other} \\
Speckle-type mirror pair & $U_\pm=\pm\sqrt3\,\sigma\,[1-2e^{-(G_1^2+G_2^2)/2}]$ & equal one-point distribution and covariance & $-0.3057\pm0.0015$ & \ref{sec:speckle}, \ref{sec:hall} \\
Matched ensembles 1--3 & checkerboard with saddle bumps of signs $-\tau_i\tau_j$ [Eq.~\eqref{eq:matched}] & equal one-, two-, and three-point statistics & $+a=0.525$ (ens.~1) & \ref{sec:matched} \\
Flat levels & $U=\sigma f(G)$, $f\propto\sgn(G)|G|^\mu$ near $G=0$; $\mu=2$, 3, 5 & identical & 0 & \ref{sec:flat} \\
Two-scale, deep-trap & two-scale skewed field; speckle field plus sparse deep pits & different & same sign as $B_3$ & \ref{sec:reversal} \\
Plateau with traps & $U=\sigma_bG-\sum_iU_0e^{-|\bm r-\bm r_i|^2/2w_t^2}$ & different & -- & \ref{sec:traps}, App.~\ref{app:other} \\
\end{tabular}
\end{ruledtabular}
\end{table*}

\section{Exact transport weight}\label{sec:weight}

We derive an exact representation of three properties of the effective tensor that holds for each periodic realization, for any odd coupling, and for any disorder strength. In each realization we shift $V$ to zero mean over the period, $\langle V\rangle=0$, which changes neither $D$ nor $R$. Section~\ref{sec:known} states which parts are known, and the proofs are in Appendix~\ref{app:proofs}.

\subsection{Harmonic coordinates and the weight}\label{sec:Wdef}

The effective tensor of a periodic landscape follows from the cell problem. Let $\chi_j$ ($j=1,2$) be periodic functions that solve
\begin{equation}
\nabla\cdot\bigl[\Sig(\bm e_j+\nabla\chi_j)\bigr]=0,
\label{eq:cell}
\end{equation}
and let $\E$ be the $2\times2$ matrix with columns $\bm e_j+\nabla\chi_j$. Then $\Sig^*=\langle\Sig\E\rangle$. The columns of $\E$ are the gradients of the harmonic coordinates $\bm r+\bm\chi(\bm r)$, the solutions of $\nabla\cdot(\Sig\nabla\Phi)=0$ that grow linearly on average. Their Jacobian,
\begin{equation}
W=\det\E,
\label{eq:W}
\end{equation}
has two properties that make it a probability density on the landscape. First, $\det\E-1$ is a divergence, because the columns of $\E$ are gradients of a linear function plus a periodic one; hence $\langle W\rangle=1$. Second, $W>0$~\cite{AlessandriniNesi2018}: the Jacobian of the harmonic coordinates of a two-dimensional elliptic operator does not vanish~\cite{BaumanMariniNesi2001}, whether the coefficients are symmetric or not~\cite{AlessandriniNesi2009}. We call $W$ the \textit{transport weight} and write $\langle g\rangle_W=\langle Wg\rangle$. For a uniform landscape $W=1$. At $\kappa=0$, $W$ is the Jacobian weight that fixes the low-field Hall coefficient of two-dimensional composites~\cite{Bergman1983,BrianeManceauMilton2008}.

\subsection{Three identities}\label{sec:identities}

Three properties of the effective tensor are $W$-weighted averages of the local Boltzmann factor. For every periodic realization, every $\kappa$, and every $\beta\sigma$,
\begin{subequations}
\label{eq:exact}
\begin{align}
R\equiv\frac{D[U]}{D[-U]}&=\frac{Z_-}{Z_+}\,\frac{\det\Sig^*}{D_s^2(1+\kappa^2)}=\frac{Z_-}{Z_+}\,\bigl\langle e^{-2\beta U}\bigr\rangle_W, \label{eq:exactR}\\
\Sigma_H&=D_s\kappa\,\bigl\langle e^{-\beta U}\bigr\rangle_W, \label{eq:exactH}\\
\det\Sig^*&=D_s^2(1+\kappa^2)\,\bigl\langle e^{-2\beta U}\bigr\rangle_W, \label{eq:exactdet}
\end{align}
\end{subequations}
where $\Sigma_H$ is the Hall conductivity, defined by the antisymmetric part $\Sigma_H\J$ of $\Sig^*$, and $W$ is the weight of $U$. Equation~\eqref{eq:exactH} is known (Sec.~\ref{sec:known}). Equation~\eqref{eq:exactdet} holds because $\det(\Sig\E)$, like $\det\E$, is a null Lagrangian: the columns of $\Sig\E$ are divergence free, so in two dimensions $\Sig\E$ is a rotated gradient matrix and $\langle\det\Sig\E\rangle=\det\langle\Sig\E\rangle=\det\Sig^*$. Equation~\eqref{eq:exactH} follows from the energy form $\Sig^*=\langle\E^{\mathsf T}\Sig\E\rangle$ and the identity $\mathsf M^{\mathsf T}\J\mathsf M=(\det\mathsf M)\J$ for $2\times2$ matrices. The first equality in Eq.~\eqref{eq:exactR} follows from the Keller--Dykhne duality, which maps the conductor of $(U,\kappa)$ onto that of $(-U,-\kappa)$~\cite{Keller1964,Dykhne1971,Mendelson1975,Dykhne1970Hall}. Combined with the Onsager relation, the duality gives for every realization
\begin{equation}
\Sig^*[-U]=\frac{D_s^2(1+\kappa^2)}{\det\Sig^*[U]}\,\Sig^*[U],
\label{eq:mirror}
\end{equation}
so that the effective tensors of a landscape and of its mirror image are proportional~\cite{Grabovsky2009Hall}, and $R$ is the same for the diffusivity in every direction. Taking the trace of Eq.~\eqref{eq:mirror} and using Eq.~\eqref{eq:D} gives the first equality in Eq.~\eqref{eq:exactR}, and Eq.~\eqref{eq:exactdet} the second. Our solvers confirm Eqs.~\eqref{eq:exact} to $10^{-8}$--$10^{-11}$ in single realizations, including anisotropic ones with principal diffusivities differing by a factor of 7 and strongly skewed ones (Appendix~\ref{app:methods}).

By Eq.~\eqref{eq:exactR}, the mirror ratio is $Z_-/Z_+$ times the average of $e^{-2\beta U}$ over the weight. Eliminating this average with Eq.~\eqref{eq:exactH} gives
\begin{equation}
R=\frac{Z_-}{Z_+}\left[\left(\frac{\Sigma_H}{D_s\kappa}\right)^2+\Var_W\bigl(e^{-\beta U}\bigr)\right],
\label{eq:RHall}
\end{equation}
where $\Var_W$ is the $W$-weighted variance; at $\kappa=0$, $\Sigma_H/D_s\kappa$ stands for its limit $\langle e^{-\beta U}\rangle_W$. Apart from the factor $Z_-/Z_+$, the mirror ratio thus exceeds the square of the normalized Hall conductivity by the spread of the Boltzmann factor under the weight. If the weight concentrates on a single level $U_*$, the spread vanishes and $R=(Z_-/Z_+)e^{-2\beta U_*}$. Equations~\eqref{eq:exact} do not determine $U_*$, but they relate the rate at which the weight narrows to the growth of the dispersion (Sec.~\ref{sec:passive}).

The duality also relates the weights of the two members of a pair. It maps the field matrix $\E$ of $(U,\kappa)$ onto that of $(-U,-\kappa)$, and taking determinants gives, for every realization (Appendix~\ref{app:proofs}),
\begin{equation}
W[-U,-\kappa]=\frac{e^{-2\beta U}\,W[U,\kappa]}{\langle e^{-2\beta U}\rangle_W}.
\label{eq:Wdual}
\end{equation}
At finite $\beta\sigma$ the weight is therefore tilted toward the high levels of its own landscape, where the local conductivity is small and the field strong, whereas the normalized product $\tilde W=e^{-\beta U}W/\langle e^{-\beta U}\rangle_W$ is the same for $(U,\kappa)$ and $(-U,-\kappa)$. In terms of $\tilde W$, Eq.~\eqref{eq:exactR} reads $R=(Z_-/Z_+)\langle e^{-\beta U}\rangle_{\tilde W}/\langle e^{\beta U}\rangle_{\tilde W}$, so that only the odd cumulants of $U$ under $\tilde W$ enter $\ln R-\ln(Z_-/Z_+)$, the first of them as $-2\beta\langle U\rangle_{\tilde W}$. At finite disorder the level measured by $R$ is thus that of $\tilde W$, whereas the mean level of $W$ is shifted upward by the tilt; in the passive limit both weights reduce to the same $W_\Pe$.

\subsection{Weak disorder: a cubic law}\label{sec:cubic}

At fixed $\kappa$ and small $x=\beta\sigma$, that is, for $(1+\kappa^2)x^2\ll1$, the weight is nearly uniform. Expanding the cell problem in $x$ (Appendix~\ref{app:proofs}), $W=1+xV+x^2[\tr\E_2+(1+\kappa^2)\det\mathsf T]+O(x^3)$, where $\mathsf T=\nabla\nabla\Delta^{-1}V$ is the Hessian of the inverse Laplacian of $V$ and $\E_2$ the second-order corrector matrix. Because $\langle W\rangle=1$ at every order and $R(-x)=1/R(x)$, Eq.~\eqref{eq:exactR} gives
\begin{equation}
\ln R=(1+\kappa^2)B_3\,(\beta\sigma)^3+O\bigl((\beta\sigma)^5\bigr),
\label{eq:cubic}
\end{equation}
where
\begin{equation}
B_3=2\bigl\langle V\det(\nabla\nabla\Delta^{-1}V)\bigr\rangle.
\label{eq:B3}
\end{equation}
Equation~\eqref{eq:cubic} contains only odd powers of $\beta\sigma$. The one-point skewness $\langle V^3\rangle$ cancels exactly between $\langle e^{-2\beta U}\rangle_W$ and $Z_-/Z_+$, so a difference in the one-point distributions of $U$ and $-U$ does not by itself make $R$ differ from one at third order. Because $\det\mathsf T$ is quadratic in $V$, $B_3$ is a three-point statistic of $V$. At weak disorder, ordinary and odd particles therefore distinguish a landscape from its mirror image only through $B_3$, and the odd coupling multiplies it by $1+\kappa^2$. If the three-point statistics of $U$ and $-U$ coincide, $B_3=0$ in the ensemble and $\ln R=O((\beta\sigma)^5)$. For the speckle-type pair of Sec.~\ref{sec:speckle}, $B_3=0.095\pm0.005$ (computed by fast Fourier transform in boxes of $32\ell$ and $64\ell$ with 4 and 8 grid points per $\ell$; single boxes scatter by 0.01--0.03). The coefficient $\ln R/[(1+\kappa^2)(\beta\sigma)^3]$, obtained from numerical homogenization at $\beta\sigma=0.04$ and 0.02 by Richardson extrapolation, agrees with the $B_3$ of the same realization within 0.1\% at $\kappa=0$, 1, and 3; for a log-normal landscape with $\langle V^3\rangle=2.8$ it is 1.11743, 1.11741, and 1.11616 at $\kappa=0$, 1, and 3, compared with $B_3=1.11743$, which confirms that the skewness cancels.

\subsection{Passive limit and a width identity}\label{sec:passive}

At fixed $\Pe$ and $\beta\sigma\to0$, the weight tends to the weight $W_\Pe$ of the passive conductor $\one-\Pe\,V\J$ of Sec.~\ref{sec:mapping}, and Eq.~\eqref{eq:exactR} gives
\begin{equation}
\frac{\ln R}{\beta\sigma}\;\longrightarrow\;m_1(\Pe)=-2\langle V\rangle_{W_\Pe}.
\label{eq:m1}
\end{equation}
At fixed $\Pe$, the mirror ratio is therefore of first order in the disorder strength, with a coefficient set by the $W$-mean level of the passive problem. Its small-$\Pe$ expansion, $m_1=B_3\Pe^2+O(\Pe^4)$, matches Eq.~\eqref{eq:cubic} at $\kappa=\Pe/\beta\sigma$; $m_1$ is even in $\Pe$ because $D$ is even in $\kappa$.

Applying Eqs.~\eqref{eq:exactH} and \eqref{eq:exactdet} to the passive conductor gives its determinant, $1+\Pe^2\langle V^2\rangle_{W_\Pe}$, and its antisymmetric part, $-\Pe\langle V\rangle_{W_\Pe}\J$. Subtracting the square of the latter from the former shows that the symmetric part $\Ss$ of the passive tensor, the dispersion tensor of the tracer, obeys
\begin{equation}
\det\Ss=1+\Pe^2\,\Var_{W_\Pe}(V).
\label{eq:width}
\end{equation}
Equation~\eqref{eq:width} is the passive limit of an identity that holds for every $\kappa$ and $\beta\sigma$: Eqs.~\eqref{eq:exactH} and \eqref{eq:exactdet} give the determinant of the symmetric part of the effective tensor, $\det(\mathrm{sym}\,\Sig^*)=D_s^2[\langle e^{-2\beta U}\rangle_W+\kappa^2\Var_W(e^{-\beta U})]$. For an isotropic ensemble $\det\Ss\simeq F^2$, so the width of the weight in level space is $(F^2-1)^{1/2}/\Pe$. A dispersion that grows as $\Pe^{\theta}$ with $\theta<1$ thus forces the weight to narrow as $\Pe^{\theta-1}$. For $\theta=10/13$ this is $\Pe^{-3/13}$, the scaling of the width of the stochastic layer obtained from scaling arguments~\cite{Isichenko1992}; the identity relates the width of the weight to $\theta$ but fixes neither $\theta$ nor the level around which the weight narrows. By Eq.~\eqref{eq:m1}, $\ln R$ approaches its limit as the $W$-mean level moves toward that level; we do not derive the rate of this approach.

\subsection{Relation to known results}\label{sec:known}

The building blocks of Eqs.~\eqref{eq:exact} are known. The duality of two-dimensional conductors goes back to Refs.~\cite{Keller1964,Dykhne1971,Mendelson1975}, and with a Hall component to Ref.~\cite{Dykhne1970Hall} (see Ref.~\cite{Milton2002}); the realizable effective tensors of two-dimensional Hall composites were characterized in Ref.~\cite{Milton1988}. That the Jacobian weight of the zero-field corrector fixes the low-field Hall coefficient was shown in Refs.~\cite{Bergman1983,BrianeManceauMilton2008}. At any field, the Hall part of the effective tensor of a conductor $a\one+c\J$ is $\langle c\,\det\E\rangle\J$, which is Eq.~(3.13) of Ref.~\cite{BrianeMilton2011} in two dimensions; with $c=D_s\kappa e^{-\beta U}$ it is Eq.~\eqref{eq:exactH}, and with the positivity of the weight~\cite{BaumanMariniNesi2001,AlessandriniNesi2009} it bounds the effective Hall conductivity by the local extremes of $c$~\cite{BrianeMilton2010}. Equation~\eqref{eq:exactdet} is the special case $\det\Sig=D_s^2(1+\kappa^2)e^{-2\beta U}$ of the identity $\det\Sig^*=\langle(\det\Sig)\det\E\rangle$, which follows from the null-Lagrangian property of determinants~\cite{Milton2002}. At $\kappa=0$ the cubic term of $\ln R$ follows from the third-order term of the weak-contrast expansion of the effective conductivity, which involves three-point statistics~\cite{Brown1955,Milton2002}, combined with the duality. A duality has also been used to relate the two components of the effective resistivity of a two-phase quantum Hall system, which then lie on a semicircle~\cite{DykhneRuzin1994}. New here are the expression of the mirror ratio as an average over the weight, Eq.~\eqref{eq:exactR}, and the relation between the weights of a pair, Eq.~\eqref{eq:Wdual}; the interpretation of $W$ as a density in level space; the factor $1+\kappa^2$ of the cubic law and the cancellation of the skewness; the passive-limit identities, Eqs.~\eqref{eq:m1} and \eqref{eq:width}, which follow from Eqs.~\eqref{eq:exactH} and \eqref{eq:exactdet}; and the use of these results to measure the percolating level (Sec.~\ref{sec:height}).

\section{Gaussian landscapes}\label{sec:gauss}

For Gaussian landscapes, $U=\sigma G$, the percolating level is $U_c=0$~\cite{MuirheadVanneuville2020}, which is a theorem for the correlation function used here~\cite{RiveraVanneuville2020}. It coincides with the median and with the mean ($U_{c+}=U_{c-}=U_c$). We use these landscapes to confirm the stochastic-layer law, which also calibrates our methods, and to locate the transport in level space.

\subsection{The stochastic-layer law}\label{sec:layer}

At $\Pe\gg1$ the odd drift carries a particle around a closed equipotential much faster than the particle diffuses across it, so that long-range transport takes place in a layer of levels around $U_c$~\cite{PolyakovEtAl2001}, the stochastic layer, whose width shrinks as $\Pe$ grows~\cite{Isichenko1989,Gruzinov1990,Isichenko1992}. If the layer is thin in energy, the Boltzmann factor is frozen across it, and the effective conductivity of Eq.~\eqref{eq:conductor} is $e^{-\beta U_c}$ times that of a passive tracer~\cite{FoglerShklovskii1995,PolyakovShklovskii1995}. With Eq.~\eqref{eq:D} this gives
\begin{equation}
D\simeq D_s\,\frac{e^{-\beta U_c}}{Z_+}\,F(\Pe),\qquad F\simeq A\,\Pe^{\theta},\quad\theta=\frac{10}{13}.
\label{eq:layer}
\end{equation}
The exponent $\theta=(\nu d_h+1)/(\nu d_h+2)$ follows from the correlation-length exponent $\nu=4/3$ and the hull dimension $d_h=7/4$ of two-dimensional percolation~\cite{SaleurDuplantier1987,Isichenko1992,KondevHenley1995}, and the layer has a width $\propto\Pe^{-\lambda}$ in units of $\sigma$, with $\lambda=3/13$. The derivation requires a layer that is thin in energy, $\beta\sigma\lesssim\kappa^{3/10}$; at stronger disorder, transport passes through saddle points and $D(\kappa)/D(0)$ approaches the duality bound $\sqrt{1+\kappa^2}$~\cite{FoglerShklovskii1995}.

\begin{figure}[t]
\includegraphics[width=\columnwidth]{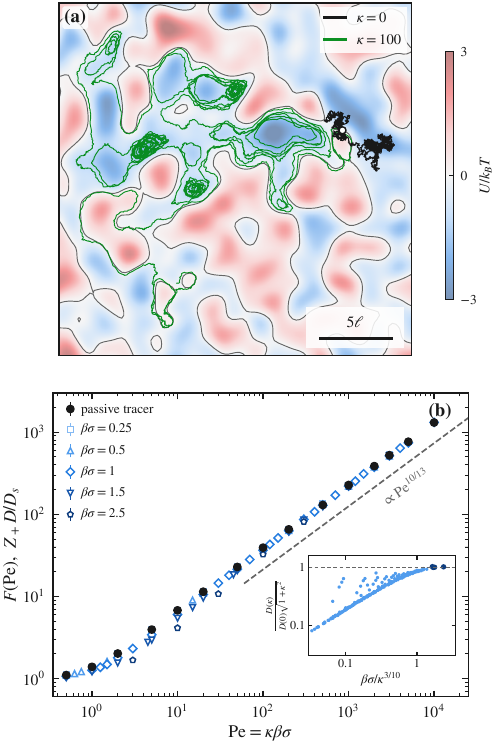}
\caption{Gaussian landscapes. (a)~Trajectories of an ordinary ($\kappa=0$) and an odd ($\kappa=100$) particle of the same duration in one landscape with $\beta\sigma=1$, started at the same point (white circle); gray lines: the percolating level $U=0$. (b)~Dispersion $F(\Pe)$ of a passive tracer (black) and $Z_+D/D_s$ of the full model for $\beta\sigma=0.25$--2.5 (blue, light to dark); dashed: slope $10/13$. Inset: $D(\kappa)/D(0)$, with $D(0)=D_se^{-\beta^2\sigma^2/2}$, divided by the duality bound $\sqrt{1+\kappa^2}$, against $\beta\sigma/\kappa^{3/10}$ for all full-model points with $\kappa\ge0.5$; dark: $\beta\sigma/\kappa^{3/10}\ge1.6$; the points at small $\beta\sigma/\kappa^{3/10}$ that lie high have small $\Pe$, where $D(\kappa)\approx D(0)$. Errors are jackknife estimates over landscapes and are smaller than the symbols.}
\label{fig:gauss}
\end{figure}

Brownian dynamics in periodic boxes of $256\ell$ and $512\ell$, with 16 to 128 landscapes (Appendix~\ref{app:methods}, Table~\ref{tab:runs}), confirms Eq.~\eqref{eq:layer} [Fig.~\ref{fig:gauss}(b)]. Over $\Pe=10^2$--$10^4$ the dispersion of a passive tracer grows with $\theta=0.764\pm0.003$, close to $10/13=0.769$; the exponent $0.767\pm0.002$ has also been obtained for the same conductor by resummed perturbation theory~\cite{Floser2011}. At $\Pe=3\times10^3$ the full model gives $Z_+D/(D_sF)$ between 0.96 and 1.02 for $\beta\sigma=0.25$--2.5, and it approaches this collapse from below at smaller $\Pe$, more slowly at larger $\beta\sigma$, where the layer is not yet thin in energy. At strong disorder the bound is nearly reached [inset of Fig.~\ref{fig:gauss}(b)]. With the ensemble value $D(0)=D_se^{-\beta^2\sigma^2/2}$, the four points with $\beta\sigma/\kappa^{3/10}\ge1.6$ ($\beta\sigma=1.5$--2.5, $\kappa=0.67$--4) give $D(\kappa)/[D(0)\sqrt{1+\kappa^2}]$ from $0.996\pm0.011$ to $1.028\pm0.022$; nearer the crossover, at $\beta\sigma=1.5$ and $\kappa=1.3$--3.3, the ratio is 0.85--0.93. The finite run time raises the four ratios by 2\%--7\%, and numerical homogenization gives long-time ratios of 0.96--0.99 (Appendix~\ref{app:finite}). The largest of the four, $1.028\pm0.022$ at $\beta\sigma=2.5$ and $\kappa=4$, comes from 16 landscapes whose $Z_+$ lies 2.5\% below its ensemble value, which raises $D(\kappa)$ by the same factor.

Gaussian landscapes do not test which level enters Eq.~\eqref{eq:layer}, because $U_c$ coincides there with every symmetric statistic of the one-point distribution. Skewed monotone transforms, $U=\sigma[G+c(\sqrt{1+G^2}-1)]$ with $c=\pm0.6$, separate $U_c=0$ from the mean, $\pm0.21\sigma$. At $\beta\sigma=1$ and $\Pe=3\times10^3$, Eq.~\eqref{eq:layer} with $U_c=0$ and the $F$ measured on Gaussian landscapes reproduces $D$ within 1\%, whereas a Boltzmann factor taken at the mean misses by factors of 1.24 and 0.80 (Appendix~\ref{app:other}). The percolating level of a monotone transform, however, is still its median; separating connectivity from the one-point distribution requires the landscapes of Sec.~\ref{sec:height}.

\subsection{Level-resolved transport}\label{sec:levels}

To see where in the landscape the transport takes place, we use an additive estimator of the mean-squared displacement by level. Let $\bm S_b(t)$ be the sum of the displacement increments that a particle makes while its level $U(\bm r)$ lies in bin $b$, so that $\sum_b\bm S_b(t)=\bm r(t)-\bm r(0)\equiv\Delta\bm r(t)$. The covariances
\begin{equation}
C_b=\frac{\langle\bm S_b(T)\cdot\Delta\bm r(T)\rangle-\langle\bm S_b(T/2)\cdot\Delta\bm r(T/2)\rangle}{2T}
\label{eq:Cb}
\end{equation}
add up to the two-point estimator of $D$, $\sum_bC_b=[\langle\Delta r^2(T)\rangle-\langle\Delta r^2(T/2)\rangle]/2T$. This estimator attributes each displacement increment to the level at which it is made. A decomposition by the initial level of each trajectory would not do so, because the thermal noise changes the level along the trajectory. We subtract from each $C_b$ the contribution of the bare noise, $D_s$ times the fraction $p_b$ of time spent in bin $b$, and call the remainder, which contains the drift and its correlations with the noise, the excess transport of the bin. Being covariances, the $C_b$ can be negative at the edges of the layer (Appendix~\ref{app:methods}).

\begin{figure}[t]
\includegraphics[width=\columnwidth]{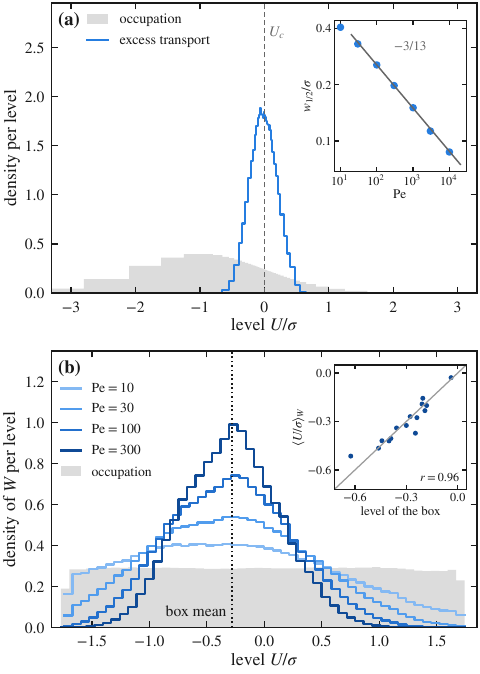}
\caption{Where transport takes place. (a)~Gaussian landscape, $\beta\sigma=1$, $\kappa=1000$: occupation $p_b$ (gray) and excess transport $C_b-D_sp_b$ (blue), each per unit level and normalized to unit area; dashed: the percolating level. Inset: half-width (in units of $\sigma$) of the band of levels that carries half of the excess transport of a passive tracer, against $\Pe$; line: slope $-3/13$. (b)~Speckle-type field $V_+$ in the passive limit, numerical homogenization in 16 boxes of $24\ell$: level density of the weight $W_\Pe$ at $\Pe=10$, 30, 100, and 300 (light to dark), and the uniform occupation (gray); dotted: mean percolating level of the 16 boxes, $-0.279\sigma$ (infinite system: $U_{c+}=-0.306\sigma$, Sec.~\ref{sec:speckle}). Inset: $W$-mean level of each box against the percolating level of that box at $\Pe=300$; line: equality.}
\label{fig:levels}
\end{figure}

For odd particles at $\beta\sigma=1$ and $\kappa=1000$, levels with $|U|<0.47\sigma$ carry about 99\% of the excess transport but hold only 23\% of the particles [Fig.~\ref{fig:levels}(a)]: the occupation is the Boltzmann-weighted Gaussian centered at $U=-\sigma$, whereas the transport is centered on the percolating level, with a mean of $-0.004\sigma$. At $\kappa=100$ the same band carries 81\%. For a passive tracer the band that carries half of the excess transport narrows as $\Pe^{-\lambda}$ with $\lambda=0.235\pm0.003$ over $\Pe=10^2$--$10^4$, consistent with $3/13=0.231$ [inset of Fig.~\ref{fig:levels}(a)], and the bands that carry 30\% and 70\% narrow with the same exponent within 0.001, so the profile of the Gaussian layer is approximately self-similar. Odd particles at large $\Pe$ thus spend most of their time near $U\approx-\beta\sigma^2$, where the Boltzmann-weighted occupation peaks, and move almost only near the percolating level.

\section{Height of the percolating level}\label{sec:height}

In the Gaussian landscapes of Sec.~\ref{sec:gauss} the percolating level is also the median. To separate the two, we use a speckle-type mirror pair, whose members differ in connectivity but not in their one-point distribution or covariance, and then a statistically matched pair, whose members agree in all statistics up to three points.

\subsection{Percolating level from the mirror ratio}\label{sec:meter}

If the weight of $U$ concentrates on its percolating level $U_{c+}$ as $\Pe\to\infty$ at fixed $\beta\sigma$, Eq.~\eqref{eq:exactR} gives $R\to(Z_-/Z_+)e^{-2\beta U_{c+}}$, and Eq.~\eqref{eq:exactH} gives $\Sigma_H\to D_s\kappa e^{-\beta U_{c+}}$: the Hall conductivity becomes that of a uniform conductor with the carrier density of the percolating level. We assume that the critical levels of the sub- and superlevel sets of $U$ coincide in an infinite system; for ensemble~1 of Sec.~\ref{sec:matched} this follows from a theorem on domain walls~\cite{GaretMarchandMarcovici2018} and from the bound $p_c>0.556$ for site percolation on the square lattice~\cite{vandenBergErmakov1996}, and for the speckle-type field the two are measured separately and agree (Appendix~\ref{app:finite}). Then $U_{c-}=-U_{c+}$, and, with the infinite system taken first and then $\Pe\to\infty$ at fixed $\beta\sigma$, so that the layer is thin in energy ($\beta\sigma\ll\kappa^{3/10}$ for a finite slope, Sec.~\ref{sec:layer}),
\begin{equation}
R\;\longrightarrow\;\frac{Z_-}{Z_+}\,e^{\beta(U_{c-}-U_{c+})}.
\label{eq:Rlimit}
\end{equation}
This limit is a corollary of known results: it is the ratio that Eq.~\eqref{eq:layer} gives for the pair, because reversing the flow transposes the passive tensor and leaves $F$ unchanged. With Eq.~\eqref{eq:exactR}, $R$ can be used to measure the percolating level. For ensembles of landscapes we use $\ln R=\ln(\langle D[U]\rangle/\langle D[-U]\rangle)$, with $\langle\cdot\rangle$ the average over landscapes, unless stated otherwise; in the passive limit this estimator gives the $F$-weighted mean of the values of $m_1$ of the single landscapes. For pairs whose one-point distributions coincide, $Z_+=Z_-$, we define the \textit{selection efficiency}
\begin{equation}
\eta=\frac{\ln R}{\beta(U_{c-}-U_{c+})},
\label{eq:eta}
\end{equation}
the fraction of the percolation limit of $\ln R$, Eq.~\eqref{eq:Rlimit}, that transport reaches. Any rule based on the one-point distribution gives $\eta=0$, and Eq.~\eqref{eq:Rlimit} gives $\eta=1$.

The two limits of Sec.~\ref{sec:weight} show how $\eta$ depends on the parameters. Write $U_{c+}=u_c\sigma$. At weak disorder and fixed $\kappa$, Eq.~\eqref{eq:cubic} gives $\eta=-(1+\kappa^2)B_3(\beta\sigma)^2/2u_c$. For ordinary particles $\eta$ is therefore small at weak disorder and approaches one only through critical paths at low temperature~\cite{AHL1971,CampilloPiatnitski2002}. At fixed $\Pe$, that is, with $\kappa\propto1/\beta\sigma$, Eq.~\eqref{eq:m1} gives instead $\eta=-m_1(\Pe)/2u_c$ at weak disorder, independent of $\beta\sigma$, which tends to one if the passive weight concentrates on the percolating level. At fixed $\Pe$, odd particles thus respond to the percolating level at first order in the disorder strength, whereas at fixed $\kappa$, and for ordinary particles, the effect is of third order. At small $\Pe$, $m_1\simeq B_3\Pe^2$ and $\eta\simeq-B_3\Pe^2/2u_c$; extrapolating this law to $\eta=1$ gives the scale $\Pe_\times=(-2u_c/B_3)^{1/2}$ at which the selection sets in, 2.5 for the speckle-type pair of Sec.~\ref{sec:speckle}.

The width identity, Eq.~\eqref{eq:width}, makes the weight narrow, but Eqs.~\eqref{eq:exact} do not determine whether it concentrates on the percolating level. In an isotropic infinite system the stochastic-layer law implies that it does if $\Pe$ grows at fixed $\beta\sigma$. The law gives Eq.~\eqref{eq:Rlimit}, so that $\langle e^{-2\beta U}\rangle_W\to e^{-2\beta U_{c+}}$ by Eq.~\eqref{eq:exactR}. The finite-$\beta\sigma$ form of the width identity (Sec.~\ref{sec:passive}), $(DZ_+/D_s)^2=\langle e^{-2\beta U}\rangle_W+\kappa^2\Var_W(e^{-\beta U})$, then gives $\Var_W(e^{-\beta U})\to0$, because $D$ grows more slowly than $\kappa$. The passive weight $W_\Pe$ involves the opposite order of limits, $\beta\sigma\to0$ before $\Pe\to\infty$, for which the law at fixed $\beta\sigma$ is not sufficient by itself. For bounded landscapes, such as both mirror pairs below, a comparison closes this gap (Appendix~\ref{app:proofs}). The landscape $U_n=-k_BT\ln(v_0-V)$, with a constant $v_0>\sup V$, has the contours of $V$, and at $\kappa=\Pe$ its effective tensor differs from the passive one, apart from the constant Hall part $\Pe\,v_0\J$, by at most a multiple of its symmetric part, with a factor independent of $\Pe$ and of the box size. If the law holds for $U_n$ and $-U_n$, this symmetric part grows more slowly than $\Pe$ in an infinite system, so that $\langle V\rangle_{W_\Pe}\to u_c$ and $\Var_{W_\Pe}(V)\to0$. An argument that does not use the law leads to the same conclusion. Inside a region bounded by a closed contour, the harmonic coordinates become functions of $V$ alone at large $\Pe$, because the flow averages them along streamlines~\cite{FreidlinWentzell1994,Koralov2004}; their gradients are then parallel and $W\to0$. The normalization $\langle W\rangle=1$ then forces the weight onto the contours that are not closed, which lie near the percolating level. Neither argument is a proof: the stochastic-layer law is a scaling result, and the second argument is heuristic for random landscapes.

We therefore tested the concentration numerically on one field, the speckle-type field $V_+$ of Sec.~\ref{sec:speckle}. We solved the passive cell problem (Appendix~\ref{app:methods}) in boxes of $12\ell$ (32 realizations), $24\ell$, and $48\ell$ (16 each), for $\Pe$ up to 300, and compared the $W$-mean level of each box with the percolating level of the same box, the midpoint of its band of wrapping thresholds (Appendix~\ref{app:methods}). The field in each box is shifted to zero mean before either level is computed.

As $\Pe$ grows, the level density of the weight narrows and moves toward the percolating level, while the occupation stays uniform [Fig.~\ref{fig:levels}(b)]. In the $24\ell$ boxes the $W$-mean level moves monotonically from $-0.005\sigma$ at $\Pe=0.3$ to $-0.282\sigma$ at $\Pe=30$, where the mean percolating level of the boxes is $-0.279\sigma$, within one standard error ($0.03\sigma$) of the infinite-system value $U_{c+}=-0.306\sigma$. At $\Pe=300$ the difference between the two is $(-0.006\pm0.013)\sigma$ in the $24\ell$ boxes and $(+0.011\pm0.014)\sigma$ in the $48\ell$ boxes. The weight also follows the level of each box. In the $12\ell$ boxes at $\Pe=100$, the $W$-mean level of a box correlates with its percolating level with coefficient $r=0.98$ (95\% confidence interval 0.96--0.99) and regression slope 0.92; in the $24\ell$ boxes at $\Pe=300$, $r=0.96$ (0.89--0.99) and the slope is 0.86, both still rising with $\Pe$. In the $48\ell$ boxes, whose levels differ less from one another (standard deviation $0.09\sigma$, compared with $0.2\sigma$ at $12\ell$), $r=0.67$ at $\Pe=300$, with a 95\% confidence interval of 0.26--0.88 (slope 0.58). The width of the weight narrows with a local exponent between $-0.23$ and $-0.26$ in the $24\ell$ and $48\ell$ boxes, consistent with $-3/13$ through Eq.~\eqref{eq:width}, and with $-0.29$ in the $12\ell$ boxes, where the dispersion has not reached its asymptotic growth. The scaling picture of the layer also gives the size of the corrections to Eq.~\eqref{eq:m1} at finite $\beta\sigma$. The normalization contributes $\ln(Z_-/Z_+)=(\beta\sigma)^3\langle V^3\rangle/3+O((\beta\sigma)^5)$, which does not depend on $\Pe$ and vanishes if the one-point distribution is symmetric. The rest of $\ln R$, $\ln\langle e^{-2\beta U}\rangle_W$, is odd in $\beta\sigma$ at fixed $\Pe$, so that its leading correction is of third order, and since the Boltzmann factor varies by a relative amount of order $\beta\sigma\Pe^{-3/13}$ across the layer, we expect a correction of order $(\beta\sigma\Pe^{-3/13})^3$. The level that $R$ measures after division by $Z_-/Z_+$, $-\ln\langle e^{-2\beta U}\rangle_W/2\beta$, should then differ from the passive one by an amount of order $(\beta\sigma)^2\Pe^{-9/13}\sigma$. In 16 further boxes of $12\ell$ (Appendix~\ref{app:methods}), the two levels of a box differ at $\beta\sigma=1$ by $0.0098\sigma$ (rms) at $\Pe=10$ and by $0.0012\sigma$ at $\Pe=300$; the difference decreases as $\Pe^{-0.61\pm0.12}$, compatible with $\Pe^{-9/13}$, and it is 3.3 to 3.8 times smaller at $\beta\sigma=0.5$, where a quadratic dependence gives a factor of 4. These results are limited to the speckle-type field, boxes up to $48\ell$, and $\Pe\le300$; for the statistically matched disorder of Sec.~\ref{sec:matched} the concentration is slower and not complete at $\Pe\le100$. At $\Pe=300$ the correlation length of the contours in the layer is about $36\ell$, if the Gaussian value of Appendix~\ref{app:methods} is used as a guide, comparable to these boxes. The test therefore shows that the weight concentrates on the level of each finite box; for the infinite system, the evidence is the agreement of the Brownian dynamics in $256\ell$ boxes with the geometric level.

\subsection{Speckle-type mirror pair}\label{sec:speckle}

With two independent Gaussian fields $G_1$ and $G_2$, $X=G_1^2+G_2^2$ is $\chi^2$-distributed with two degrees of freedom, so $e^{-X/2}$ is uniform on $(0,1)$. The pair
\begin{equation}
U_\pm=\pm\sqrt3\,\sigma\bigl[1-2e^{-(G_1^2+G_2^2)/2}\bigr]
\label{eq:speckle}
\end{equation}
is therefore uniformly distributed on $[-\sqrt3\sigma,\sqrt3\sigma]$~\cite{BenderEtAl2018}, and $U_-=-U_+$ has the same one-point distribution and the same covariance as $U_+$. Their joint distributions at two points already differ: with $q=\rho(r)^2$, where $\rho$ is the correlation coefficient of the Gaussian fields, $\langle U_+(\bm x)^2U_+(\bm y)\rangle=2\sqrt3\,\sigma^3q(1-q)/[(4-q)(3-q)]>0$, which changes sign for $U_-$, and $B_3=0.095\pm0.005$. Because $X/2$ is the normalized intensity of a complex Gaussian field, $U_\pm$ are monotone transforms of the potential of a speckle pattern acting on repelled and on attracted particles, and the sublevel sets of $U_+$ are the dark regions of the speckle~\cite{SmithLobb1979,Weinrib1982}. Speckle potentials are standard for cold atoms, where their classical percolation threshold controls transport~\cite{Pezze2011,MorongDeMarco2015}. Without the transform, an attracted and a repelled particle in the same speckle field would see different one-point distributions, and a rule based on them could not be excluded (Appendix~\ref{app:other}).

We determined the percolating level of $U_+$ from the probability that a sub- or superlevel set wraps around the periodic box, using the Newman--Ziff method~\cite{NewmanZiff2000} on 8192 boxes of $32\ell$ down to 192 boxes of $512\ell$, refined grids, and an extrapolation to infinite box size (Appendix~\ref{app:finite}). The result for the continuum field is $U_{c+}=(-0.3057\pm0.0015)\sigma$, so that Eq.~\eqref{eq:Rlimit} predicts $\ln R\to0.611\beta\sigma$: $0.611\pm0.003$ at $\beta\sigma=1$ and $1.223\pm0.006$ at $\beta\sigma=2$ ($R=1.843$ and 3.396). The particles move on a spline surface through the node values of $U$ (Appendix~\ref{app:methods}). On the 32 landscape pairs used below, that surface percolates $(0.0020\pm0.0007)\sigma$ higher than the continuum field, and its one-point distribution is slightly skewed, which raises $\ln(Z_-/Z_+)$ by 0.0005 and 0.0023 at $\beta\sigma=1$ and 2 (Appendix~\ref{app:finite}). For the surface on which the particles move, the prediction is therefore $0.608\pm0.003$ and $1.217\pm0.007$.

\begin{table}[t]
\caption{Mirror ratio of the speckle-type pair, $\ln R=\ln(\langle D[U_+]\rangle/\langle D[U_-]\rangle)$, from Brownian dynamics (32 landscape pairs, two independent sets of 16, in boxes of $256\ell$; the point at $\Pe=3\times10^4$ is computed with the RK4-drift scheme). Errors are jackknife estimates over landscape pairs. The finite run time makes the values at $\beta\sigma=2$ too low by about 0.03 at $\Pe=10$ and 0.01 at $\Pe=10^2$ (Appendix~\ref{app:finite}). The row $\infty$ gives $\ln R_\infty$ from the fit $\ln R=\ln R_\infty-c_R\Pe^{-6/13}$, the form fixed before the runs (Appendix~\ref{app:finite}), with errors from a jackknife over pairs that refits all points; the row ``level'' gives $2\beta|U_{c+}|$ with the geometric percolating level; the row $\kappa=0$ gives numerical homogenization on the same 32 pairs.}
\label{tab:speckle}
\begin{ruledtabular}
\begin{tabular}{rcc}
$\Pe$ & $\ln R$, $\beta\sigma=1$ & $\ln R$, $\beta\sigma=2$ \\ \hline
10 & $0.483\pm0.011$ & $0.892\pm0.013$ \\
$10^2$ & $0.564\pm0.011$ & $1.149\pm0.013$ \\
$10^3$ & $0.606\pm0.012$ & $1.195\pm0.019$ \\
$4\times10^3$ & $0.610\pm0.013$ & $1.212\pm0.017$ \\
$10^4$ & $0.608\pm0.013$ & $1.238\pm0.018$ \\
$3\times10^4$ & $0.622\pm0.012$ & -- \\
$\infty$ & $0.619\pm0.008$ & $1.250\pm0.016$ \\
level & $0.611\pm0.003$ & $1.223\pm0.006$ \\
$\kappa=0$ & $0.081\pm0.001$ & $0.458\pm0.003$ \\
\end{tabular}
\end{ruledtabular}
\end{table}

\begin{figure}[t]
\includegraphics[width=\columnwidth]{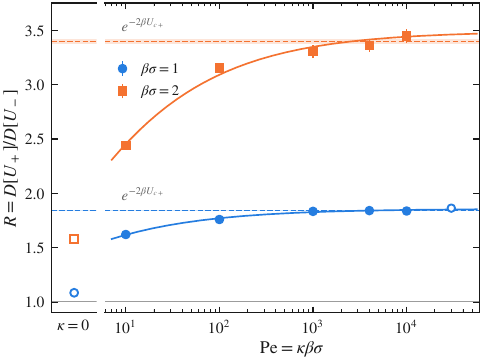}
\caption{Mirror ratio of the speckle-type pair against $\Pe$, from Brownian dynamics at $\beta\sigma=1$ (circles) and 2 (squares), 32 landscape pairs in boxes of $256\ell$; the open circle at $\Pe=3\times10^4$ uses the RK4-drift scheme. Solid lines: fits $\ln R=\ln R_\infty-c_R\Pe^{-6/13}$, the form fixed before the runs (Appendix~\ref{app:finite}); dashed lines and bands: the prediction $e^{-2\beta U_{c+}}$ with the geometric level $U_{c+}=(-0.3057\pm0.0015)\sigma$; open symbols at left: ordinary particles ($\kappa=0$, numerical homogenization on the same 32 pairs). The finite run time lowers the squares at $\Pe=10$ and $10^2$ by about 3\% and 1\% (Appendix~\ref{app:finite}). Errors are jackknife estimates over landscape pairs and mostly smaller than the symbols.}
\label{fig:speckle}
\end{figure}

Ordinary particles distinguish the two members only weakly: numerical homogenization at $\kappa=0$ on the 32 landscape pairs gives $R=1.084$ and 1.58 at $\beta\sigma=1$ and 2. For odd particles, $R$ from Brownian dynamics rises with $\Pe$ toward a plateau (Table~\ref{tab:speckle} and Fig.~\ref{fig:speckle}). At $\Pe=10^4$, $\ln R=0.608\pm0.013$ and $1.238\pm0.018$ at $\beta\sigma=1$ and 2. The geometric level of the continuum field predicts $0.611\pm0.003$ and $1.223\pm0.006$. The differences are $-0.3$ and $+0.8$ combined standard errors ($0.0$ and $+1.1$ for the spline surface), and $\eta=0.994\pm0.021$ and $1.012\pm0.015$. The level implied by the transport is $(-0.304\pm0.006)\sigma$ at $\beta\sigma=1$ and $(-0.309\pm0.005)\sigma$ at $\beta\sigma=2$, in agreement with the geometric $U_{c+}=(-0.3057\pm0.0015)\sigma$. Extrapolations to $\Pe\to\infty$ depend on the correction exponent $\omega$ in $\ln R=\ln R_\infty-c_R\Pe^{-\omega}$, which we do not derive (Sec.~\ref{sec:passive}). A joint fit of both disorder strengths with a common free exponent, weighted with the covariance of the points, gives $\omega=0.55\pm0.08$ and $\eta_\infty=1.011\pm0.014$ and $1.014\pm0.015$; fixed exponents of $6/13$ and $1/2$ give 1.009--1.022, whereas $\omega=1$ and $3/13$ fit the whole range of $\Pe$ less well (Appendix~\ref{app:finite}).

Boxes of $128\ell$ and $512\ell$, runs four times longer, and the RK4-drift scheme give the same $\ln R$ at $\Pe=10^4$ within the errors (Appendix~\ref{app:finite}), and the level implied by the transport of each pair at $\Pe=10^4$ correlates with the percolating level of that pair's own box ($r=0.61$--0.65 for the two sets of 16 pairs and the two values of $\beta\sigma$).

\begin{figure}[t]
\includegraphics[width=\columnwidth]{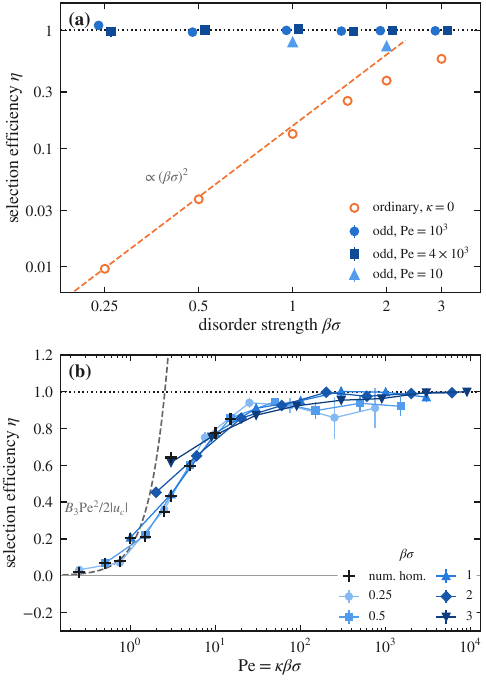}
\caption{First versus third order. (a)~Selection efficiency of the speckle-type pair against disorder strength. Filled symbols: odd particles from Brownian dynamics at $\Pe=10$ (triangles; 32 pairs; the one at $\beta\sigma=2$ is too low by about 0.03 because of the finite run time, Appendix~\ref{app:finite}), $10^3$ (circles), and $4\times10^3$ (squares), the last two on 16 pairs; open circles: ordinary particles, numerical homogenization at $\kappa=0$ on 32 pairs. Dashed: the weak-disorder law $\eta=-B_3(\beta\sigma)^2/2u_c$ with $B_3=0.095$; dotted: $\eta=1$. The symbols at $\Pe=10^3$ and $4\times10^3$ are displaced horizontally for clarity. (b)~Selection efficiency of odd particles against $\Pe$ for $\beta\sigma=0.25$, 0.5, 1, 2, and 3 (light to dark; Brownian dynamics, 16 pairs, for $\Pe\le100$ the means of 18 runs at $\kappa\le10$, $\beta\sigma\le1$ and of eight runs elsewhere; $\beta\sigma=1.5$ is in Table~\ref{tab:etamap}); crosses: numerical homogenization of the same pairs for $\kappa\le10$ and $\beta\sigma\le1$, at $(\beta\sigma,\kappa)=(0.5,30)$, and at $(3,1)$; dashed: the small-$\Pe$ law $-B_3\Pe^2/2u_c$. All efficiencies use $U_{c+}=u_c\sigma=(-0.3057\pm0.0015)\sigma$.}
\label{fig:eta}
\end{figure}

Figure~\ref{fig:eta}(a) compares odd and ordinary particles over a twelvefold range of disorder strength. For odd particles at $\Pe=10^3$ and $4\times10^3$, all twelve values of $\eta$ between $\beta\sigma=0.25$ and 3 lie within about 1.2 standard errors of one (Table~\ref{tab:eta12}). For ordinary particles, $\eta=0.0096$ at $\beta\sigma=0.25$; it grows as $(\beta\sigma)^2$, as Eq.~\eqref{eq:cubic} predicts with $B_3=0.095$, and reaches 0.57 at $\beta\sigma=3$, where higher orders take over. At $\beta\sigma=0.25$ and $\Pe\ge10^3$, the selection efficiency of odd particles is thus about 100 times that of ordinary ones.

The selection sets in between $\Pe\approx1$ and 30 [Fig.~\ref{fig:eta}(b)]. Plotted against $\Pe$, the efficiencies for different $\beta\sigma$ lie close to one another, as the passive limit suggests, and they rise from the small-$\Pe$ law toward one in this range, consistent with $\Pe_\times\approx2.5$. A moderate odd coupling thus already changes the mirror ratio: at $\beta\sigma=1$, $R$ rises from 1.084 for ordinary particles to $1.311\pm0.004$ at $\kappa=3$ and $1.606\pm0.006$ at $\kappa=10$. On the grid of Table~\ref{tab:etamap}, $\eta$ lies between 0.86 and 1.00 for $\kappa\ge30$ and $\beta\sigma=0.5$--3, and at $\Pe=10$ it is already 0.79 at $\beta\sigma=1$ (Table~\ref{tab:speckle}) and 0.76 at $\beta\sigma=2$ (numerical homogenization of the 32 pairs of Table~\ref{tab:speckle}; the Brownian dynamics gives 0.73 there because its run time is slightly too short, Appendix~\ref{app:finite}). Where $\ln R$ is small, numerical homogenization of the same landscapes at finite $\kappa$ provides a reference [crosses in Fig.~\ref{fig:eta}(b)]. For $\beta\sigma\le0.5$ and $\Pe\le1$ it lies 4\%--20\% below the weak-disorder law, Eq.~\eqref{eq:cubic}, and further below it at larger $\Pe$, as the passive limit requires. At the nine points with $\beta\sigma\le1$ and $\kappa\le10$, the mean of 18 Brownian-dynamics runs agrees with this reference ($\chi^2=4.6$ for nine points, largest deviation 1.5 standard errors of about 0.003 in $\ln R$); a first run deviated at three of these points for reasons we have not identified (Appendix~\ref{app:methods}). At $\beta\sigma=3$ and $\kappa\le30$ the runs end before the long-time limit is reached, which lowers $\eta$ by 0.02--0.03 at $\kappa\le3$ and by about 0.01 at $\kappa=10$ and 30 [the upper cross at $\Pe=3$ in Fig.~\ref{fig:eta}(b) lies above its symbol; Appendix~\ref{app:methods}].

\subsection{Statistically matched disorder}\label{sec:matched}

The speckle-type pair has a nonzero $B_3$, so even ordinary particles distinguish its two members weakly. A sharper test removes this difference: if $U$ and $-U$ share their three-point statistics, $B_3=0$ and Eq.~\eqref{eq:cubic} gives $\ln R=O((\beta\sigma)^5)$ for every $\kappa$ at weak disorder, whereas Eq.~\eqref{eq:m1} still allows a first-order response at fixed $\Pe$ if the connectivity differs. We construct such disorder on the checkerboard $\psi=\cos x+\cos y$, whose valleys, at $((2m+1)\pi,(2n+1)\pi)$, form a square lattice with saddles midway between neighboring valleys. Every valley $i$ carries an independent spin $\tau_i=\pm1$, and the saddle between valleys $i$ and $j$ carries a smooth bump of sign $s_{ij}=-\tau_i\tau_j$,
\begin{equation}
V=\psi+\sum_{\langle ij\rangle}s_{ij}\,a_{ij}\,b(|\bm r-\bm r_{ij}|),
\label{eq:matched}
\end{equation}
where $b(r)=(1-r^2/4)^3$ for $r<2$ and $b=0$ otherwise, so that the bumps do not overlap. The signs are a gauge transform of uniform ones, as in Mattis' random-exchange model~\cite{Mattis1976}: saddles between equal spins are lowered by $a_{ij}$ and those between opposite spins raised. In ensemble~1, $a_{ij}=a=0.525$; in ensembles~2 and 3, the $a_{ij}$ are independent and uniform in $[0.45,0.60]$ and $[0.30,0.75]$. The standard deviation of $V$ is 1.01, and $Z_+=Z_-$ in the ensemble. Lengths in this section are measured in units in which the checkerboard has period $2\pi$.

\textit{Equal statistics up to three points.}---Each value of $V$ is the background $\psi$ plus at most one bump with its sign, so the joint distribution of $V$ at $n$ points is fixed by the joint law of at most $n$ saddle signs. A product of signs $s_{ij}=-\tau_i\tau_j$ over a set of bonds is a nontrivial product of independent spins unless the bonds contain a closed loop, and the shortest loop on the square lattice has four bonds. Any three signs are therefore independent and unbiased, as in textures built from random signs~\cite{Julesz1978}. The map $V(\bm r)\to-V(\bm r+(\pi,\pi))$ leaves $\psi$ invariant and moves every saddle onto a saddle of the dual lattice with its sign reversed, and the reversed signs again have independent, unbiased joint laws for any three bonds. For an origin chosen uniformly over a period, the one-, \mbox{two-,} and three-point distributions of $V$ and $-V$ therefore coincide, and $B_3=0$ in the ensemble. At four points they differ: in $V$ the four signs around a peak of $\psi$, the bonds of one plaquette of the valley lattice, multiply to $+1$, whereas the four signs around a valley are unconstrained. This holds exactly for Eq.~\eqref{eq:matched}; the spline on which the particles move (Appendix~\ref{app:methods}) is linear in the node values and keeps the moments up to third order, and $B_3=0$, equal for the pair, but its tails outside the bumps, at most $2\times10^{-4}$, make the joint distributions agree only approximately.

\begin{figure}[t]
\includegraphics[width=\columnwidth]{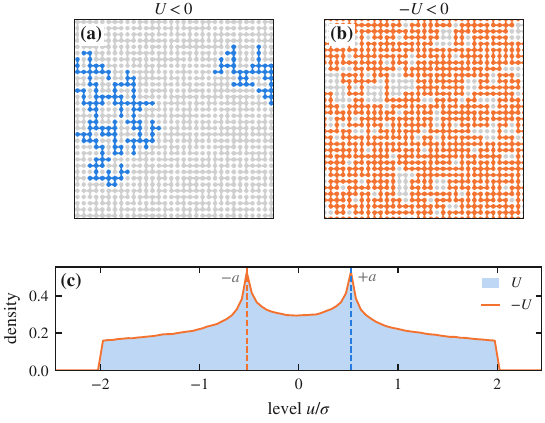}
\caption{A statistically matched pair, ensemble~1 ($32\times32$ periods, $a=0.525$). (a)~Sublevel set $U<0$ of one realization: valleys joined through lowered saddles form finite clusters of equal spins; blue: the largest cluster. (b)~The same set for $-U$: peaks joined through the saddles raised in $U$, i.e., the domain walls between spin clusters, form a network that wraps around the box (orange). (c)~One-point distributions of $U$ (shaded) and $-U$ (line) over eight realizations; dashed: the percolating levels $+\sigma a$ of $U$ and $-\sigma a$ of $-U$.}
\label{fig:matched}
\end{figure}

\textit{Different connectivity.}---The four-point constraint decides which member percolates. At levels between $-\sigma a$ and $+\sigma a$ the sublevel set of $U$ consists of valleys joined through lowered saddles, that is, of clusters of equal spins [Fig.~\ref{fig:matched}(a)]. These clusters are site clusters at occupation $1/2$ on the square lattice and do not percolate, since site percolation there has the threshold $0.593$~\cite{NewmanZiff2000}. The sublevel set of $-U$ joins the peaks of $\psi$ through the saddles raised in $U$, which form the network of domain walls between the clusters [Fig.~\ref{fig:matched}(b)]. The domain walls of independent spins percolate almost surely~\cite{GaretMarchandMarcovici2018}, so that in ensemble~1 $U_{c+}=+\sigma a$ and $U_{c-}=-\sigma a$ in the infinite system, as in every box we generated, from 64 to 256 periods, while the one-point distributions coincide [Fig.~\ref{fig:matched}(c)]. In ensembles~2 and 3 the levels fluctuate from box to box, with means near the lower end of the range of saddle heights, $\pm0.46\sigma$ and $\pm0.33\sigma$; we compute $\eta$ with the level of each box. For ensemble~1, Eq.~\eqref{eq:Rlimit} predicts $\ln R\to-2\beta\sigma a$ for odd particles at $\Pe\gg1$, and Eq.~\eqref{eq:cubic} predicts $\ln R=O((\beta\sigma)^5)$ for ordinary particles at weak disorder. Because $B_3=0$, the passive coefficient also starts at higher order, $m_1=O(\Pe^4)$ at small $\Pe$, so the selection should set in at larger $\Pe$ than for the speckle-type pair.

The saddle heights of ensemble~1 are all $\pm a$, so that its percolating level is a network of separatrices that join saddles of equal height, as in a cellular flow, where the boundary layers around the separatrices have a width $\propto\Pe^{-1/2}$~\cite{Shraiman1987,Rosenbluth1987,NovikovPapanicolaouRyzhik2005}. The dispersion behaves accordingly: the geometric mean of the two diffusivities, $F=(D[U]D[-U]Z_+Z_-)^{1/2}/D_s$, grows as $\Pe^{0.49\pm0.01}$ between $\Pe=10^3$ and $10^4$ in the 256-period boxes, the exponent $1/2$ of cellular flows rather than the $10/13$ of Eq.~\eqref{eq:layer}. Ensemble~1 therefore tests which level transport selects, not the exponent of the stochastic layer. Ensembles~2 and 3, whose saddle heights are spread over 0.15 and 0.45, have larger effective exponents between $\Pe=10^3$ and $3\times10^3$, $0.55\pm0.03$ and $0.61\pm0.02$, consistent with a crossover toward $10/13$ when the spread exceeds the width of the layer; in general the exponent depends on the density of saddle heights near the percolating level~\cite{FannjiangPapanicolaou1997}.

\begin{figure}[t]
\includegraphics[width=\columnwidth]{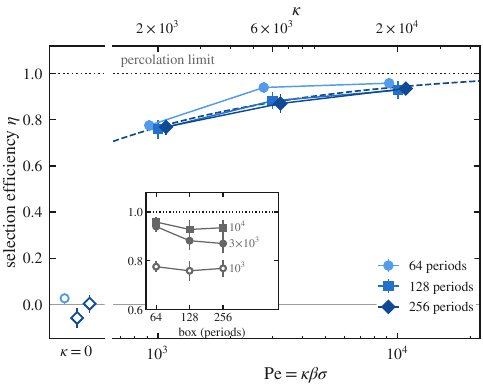}
\caption{Odd particles distinguish the matched pair. Selection efficiency $\eta=\ln R/(-2\beta\sigma a)$, with $\ln R=\ln(\langle D[U]\rangle/\langle D[-U]\rangle)$, of ensemble~1 at $\beta\sigma=0.5$ against $\Pe$ (bottom) and $\kappa=2\Pe$ (top), in boxes of 64, 128, and 256 periods (light to dark), 16 landscapes each; at $\Pe=10^4$ the 256-period point combines the original 16 landscapes with 16 new ones (RK4-drift scheme). Left: ordinary particles ($\kappa=0$, Brownian dynamics) in 64-period boxes and in the two sets of 256-period boxes. Dashed: the fit $\eta_\infty-c_\eta\Pe^{-1/2}$ to the original 256-period data; dotted: the percolation limit. Inset: $\eta$ against box size at $\Pe=10^3$ (open circles), $3\times10^3$ (filled circles), and $10^4$ (squares). Symbols are displaced horizontally for clarity. Errors are jackknife estimates over landscapes.}
\label{fig:central}
\end{figure}

\textit{Results.}---We integrated Eq.~\eqref{eq:model} at $\beta\sigma=0.5$ for 16 landscapes of ensemble~1 in periodic boxes of 64, 128, and 256 periods, at $\Pe=10^3$, $3\times10^3$, and $10^4$ ($\kappa=2\times10^3$ to $2\times10^4$; Appendix~\ref{app:methods}). For ordinary particles, numerical homogenization in 64-period boxes gives $\ln R=0.0000\pm0.0001$, $0.0003\pm0.0004$, and $-0.0004\pm0.0023$ at $\beta\sigma=0.5$, 1, and 2, and Brownian dynamics in 256-period boxes gives $\ln R=+0.031\pm0.022$ and $-0.001\pm0.021$ at $\beta\sigma=0.5$ for two independent sets of 16 landscapes [left part of Fig.~\ref{fig:central}], whereas the percolation limit is $-2\beta\sigma a=-0.525$. At stronger disorder critical paths separate the two members for ordinary particles as well, but slowly. At $\beta\sigma=3$ and 4, numerical homogenization gives $\eta=0.006\pm0.002$ and $0.021\pm0.003$ in the same 64-period boxes ($\ln R=-0.018\pm0.006$ and $-0.089\pm0.011$), and $0.006\pm0.001$ and $0.022\pm0.001$ in 16 boxes of 128 periods ($\ln R=-0.020\pm0.002$ and $-0.092\pm0.005$). Ordinary particles thus reach less than 3\% of the percolation limit up to $\beta\sigma=4$ at both box sizes.

The size of this effect depends on the construction, because the bumps change the shape of the saddles as well as their height: a raised saddle is wide and short, a lowered one narrow and long. Solving the cell problem with all saddles lowered or all raised gives effective conductivities, in units of $D_s$, of 1.61 and 0.62 at $\beta\sigma=2$, 2.48 and 0.40 at $\beta\sigma=3$, and 3.98 and 0.25 at $\beta\sigma=4$, so that the two kinds of saddle differ by factors of 2.6, 6.2, and 16 rather than by $e^{2\beta\sigma a}=8.2$, 23, and 67. A resistor network on the valley lattice with these two conductances and the spins of the 128-period boxes reproduces the homogenized values, $\ln R=-0.020$ and $-0.092$ at $\beta\sigma=3$ and 4. In the same network, a bump of equal height that leaves the curvature of the saddles unchanged, $b(r)=(1-r^4/16)^3$, gives $\eta=0.022$ and 0.059 at these two strengths, and the bare Boltzmann factors give 0.046 and 0.090. Ordinary particles thus respond weakly for each of these saddles, but the bound of 3\% applies only to the bump of Eq.~\eqref{eq:matched}; the limit of odd particles at large $\Pe$ depends only on the levels.

Odd particles do distinguish the two members (Fig.~\ref{fig:central}). In the largest boxes their selection efficiency rises from $\eta=0.769\pm0.034$ at $\Pe=10^3$ to $0.870\pm0.041$ at $3\times10^3$ and $0.946\pm0.044$ at $10^4$. A repetition at $\Pe=10^4$ on 16 new landscapes, with the RK4-drift scheme, gives $0.926\pm0.040$; the two sets combine to $\eta=0.935\pm0.030$, that is, $R=0.612\pm0.010$: the member with the higher percolating level diffuses 39\% more slowly. The product $(1-\eta)\Pe^{1/2}$ is $7.3\pm1.1$, $7.1\pm2.2$, and $6.5\pm3.0$ at the three values of $\Pe$, consistent with an approach $\propto\Pe^{-1/2}$ as in cellular flows, which we have not derived for this random network. Ordinary and odd particles thus respond differently to a difference between $U$ and $-U$ that first appears in the joint distribution at four points.

The data are consistent with an approach to the percolation limit, $\eta=1$. Fits $\eta_\infty-c_\eta\Pe^{-\omega}$ to the original 256-period data (16 landscapes at each $\Pe$) give $\eta_\infty$ between 0.95 and 1.04 for $\omega=1$, $1/2$, and $6/13$, and the three values of $\Pe$ cannot distinguish the exponents (Appendix~\ref{app:finite}). In terms of the ratio, $\ln R_\infty=-0.537\pm0.031$ ($\omega=1/2$), compared with $-0.525$, so the prefactors of $D[U]$ and $D[-U]$, equal in Eq.~\eqref{eq:layer}, agree within $0.01\pm0.03$ in the logarithm. We therefore quote the measured value at $\Pe=10^4$ as the main result.

At fixed $\Pe$ the three box sizes agree [inset of Fig.~\ref{fig:central}]. At $\Pe=10^4$, $\eta=0.959\pm0.023$, $0.928\pm0.038$, and $0.935\pm0.030$ in boxes of 64, 128, and 256 periods; the largest difference between box sizes, $0.07\pm0.05$, occurs at $\Pe=3\times10^3$. Ensembles~2 and 3, whose levels fluctuate from box to box, behave alike: at $\Pe=3\times10^3$ in 64-period boxes, $\eta=0.944\pm0.030$ and $0.987\pm0.034$, and ensemble~2 gives $0.909\pm0.035$ in 256-period boxes (a first run and its repetition, pooled; Appendix~\ref{app:finite}). The RK4-drift scheme, the occupation of levels, and the conservation of the potential along noise-free trajectories were checked at $\kappa=2\times10^4$ on these landscapes (Appendix~\ref{app:methods}).

The matched pair needs larger $\Pe$ than the speckle-type pair, as expected from $m_1=O(\Pe^4)$. In ensemble~2, $\eta=0.32\pm0.04$ at $\Pe=10^2$ and $0.66\pm0.03$ at $3\times10^2$. In ensemble~1 at stronger disorder and moderate $\kappa$, $\eta=0.085\pm0.017$ ($\kappa=30$) and $0.285\pm0.015$ ($\kappa=100$) at $\beta\sigma=1$, and $0.178\pm0.013$ and $0.454\pm0.016$ at $\beta\sigma=2$. The weight also converges slowly. We repeated the test of Sec.~\ref{sec:meter} by numerical homogenization in the passive limit, in 16 boxes of 8 periods. These boxes are small enough for clusters of equal spins, or the domain walls between them, to wrap around them, so that the level of a box, the midpoint of its wrapping band (Appendix~\ref{app:methods}), is $-0.525\sigma$ (4 boxes), 0 (9 boxes, in which both wrap), or $+0.525\sigma$ (3 boxes). From $\Pe=10$ to 100, the $W$-mean level moves from $-0.031\sigma$ to $-0.197\sigma$ in the first group and from $+0.046\sigma$ to $+0.291\sigma$ in the third, and stays between $-0.002\sigma$ and $+0.035\sigma$ in the second. The weight moves toward the level of each box, but at $\Pe=100$ it has covered only 38\% and 55\% of the distance, and values from boxes this small scatter strongly. In 18 boxes of 32 periods the weight has covered a fraction $0.30\pm0.02$ of the distance to the percolating level of the infinite system at $\Pe=100$, in line with $\eta\approx0.29$.

\subsection{Reversal}\label{sec:reversal}

The two limits of Eq.~\eqref{eq:exactR} are controlled by different quantities: at weak disorder by the three-point statistic $B_3$, Eq.~\eqref{eq:cubic}, and at large $\Pe$ by the percolating level, Eq.~\eqref{eq:Rlimit}. If $\ln R$, including the term $\ln(Z_-/Z_+)$, has opposite signs at $\kappa=0$ and at large $\Pe$, it changes sign at least once as $\kappa$ grows at fixed $\beta\sigma$. This is a sufficient condition; limits of equal sign do not exclude an even number of changes. At weak disorder the sign of $\ln R$ at $\kappa=0$ is that of $B_3$, and at large $\Pe$, for $Z_+=Z_-$, that of $-U_{c+}$, so that candidates for a reversal have $B_3$ and $U_{c+}$ of the same sign. For the speckle-type pair, $B_3>0$ and $U_{c+}<0$, and $\ln R$ is positive at all points of Table~\ref{tab:speckle}. A screen of random-field families by $B_3$ and by the geometric level (monotone transforms of Gaussian and speckle fields, fields with raised saddles, and two-scale fields) found this sign combination in two families that we examined further: a two-scale skewed field, and a large-scale speckle field with sparse deep pits (Appendix~\ref{app:other}). In both families the one-point distributions of $U$ and $-U$ differ, which adds $\ln(Z_-/Z_+)\approx-0.04$ at $\beta\sigma=0.5$; this term vanishes in the passive limit.

\begin{figure}[t]
\includegraphics[width=\columnwidth]{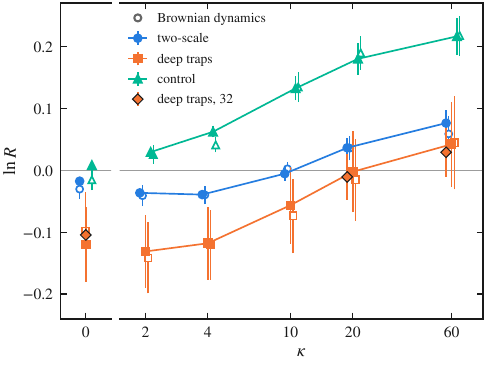}
\caption{Reversal of the mirror ratio. $\ln R=\ln(\langle D[U]\rangle/\langle D[-U]\rangle)$ against $\kappa$ at $\beta\sigma=0.5$ from numerical homogenization (filled, lines) and Brownian dynamics (open) on the same 16 landscapes of each family: two-scale family, deep-trap family, and the control, the deep-trap field mapped onto a uniform one-point distribution; diamonds: numerical homogenization of the deep-trap family on 32 landscapes at $\kappa=0$, 20, and 60. Left: $\kappa=0$. Symbols are displaced horizontally for clarity. Errors are jackknife estimates over landscapes.}
\label{fig:reversal}
\end{figure}

In the two-scale family at $\beta\sigma=0.5$, the member that diffuses faster changes as $\kappa$ grows (Fig.~\ref{fig:reversal}). Numerical homogenization gives $\ln R=-0.037\pm0.003$ at $\kappa=2$ and $+0.076\pm0.021$ at $\kappa=60$ (the mean of the per-landscape values gives the same, $-0.037\pm0.003$ and $+0.078\pm0.020$), and Brownian dynamics on the same 16 landscapes gives $-0.041\pm0.017$ and $+0.059\pm0.029$. For the deep-trap family, $\ln R$ also rises with $\kappa$. On 32 landscapes it goes from $-0.104\pm0.034$ at $\kappa=0$ to $-0.011\pm0.037$ at $\kappa=20$ and $+0.029\pm0.040$ at $\kappa=60$, and the per-landscape $\ln R$ rises between $\kappa=0$ and 60 by $0.132\pm0.019$ on average, in 28 of the 32 landscapes. The sign, however, is not significantly reversed at $\kappa=60$; the mean of the per-landscape values of $\ln R$, the statistic fixed in advance, gives $-0.019\pm0.077$ there. Both statistics are dominated by a few landscapes with extremely deep traps; in one of them $\ln R\approx-2.3$ at every $\kappa$. The pits are a negative log-normal component, whose Boltzmann factor has no finite mean in an infinite system; the field is standardized in each box of $16\ell$ (Appendix~\ref{app:other}), and the results for this family hold for such finite boxes. The control, a uniform transform of the deep-trap field with $B_3$ and $U_{c+}$ of opposite sign, has $\ln R>0$ at every $\kappa>0$ computed. Brownian dynamics and numerical homogenization agree in all 18 comparisons on the original 16 landscapes of the three families within $\max(2\,{\rm SE},0.01)$, the largest difference being 0.024, and on the 16 added deep-trap landscapes their mean difference is at most 0.013, with errors of 0.01. A change of sign of $\ln R$ with $\kappa$ is thus a direct signature of the two limits of Eq.~\eqref{eq:exactR}; we found a clear example in one of the two families that the rule selected.

\section{Shape of the percolating level}\label{sec:flat}

The stochastic-layer law, Eq.~\eqref{eq:layer}, assumes that the drift along the percolating contour, $\kappa|\nabla U|/\gamma$, is finite there. We relax this assumption for landscapes whose level sets are those of a Gaussian field but whose slope vanishes at the percolating level.

\subsection{Exponents of a flat level}\label{sec:flatth}

Let $U$ be a monotone function of a generic Gaussian field $G$, $U=\sigma f(G)$, with
\begin{equation}
f(G)\simeq c_\mu\,\sgn(G)\,|G|^\mu\quad\text{near }G=0.
\label{eq:flatf}
\end{equation}
The level sets of $U$ are those of $G$~\cite{PaladePom2022}, so the percolating level is $U_c=0$, and the exponents $\nu$ and $d_h$ of the contours near it are those of percolation. Only the drift along the contours changes: near the percolating contour it vanishes as $|G|^{\mu-1}$. To see what this does to the stochastic layer, we repeat the matching of circulation and cross-contour diffusion of Refs.~\cite{Isichenko1989,Gruzinov1990} with this drift. Let $\psi_0=D_s\Pe$ set the scale of the stream function $\kappa U/\gamma$, and consider contours of linear size $\zeta\gg\ell$, which lie at a distance $\Delta G\sim(\zeta/\ell)^{-1/\nu}$ from the percolating level. Their length is $\Lambda\sim\ell(\zeta/\ell)^{d_h}$, the drift along them is $v\sim(\psi_0/\ell)\Delta G^{\mu-1}$, and one circulation takes $\tau_\zeta\sim\Lambda/v$. During $\tau_\zeta$ the particle diffuses across contours by $\delta=(D_s\tau_\zeta)^{1/2}$, which corresponds to a change $\Delta G\sim\delta/\ell$. The layer consists of the contours for which these two values of $\Delta G$ agree, which gives a layer of width
\begin{equation}
\Delta G\sim\Pe^{-\lambda},\qquad\lambda=\frac{1}{\nu d_h+1+\mu}=\frac{3}{10+3\mu}.
\label{eq:lambda}
\end{equation}
A fraction $(\zeta/\ell)^{d_h-2}\delta/\ell$ of the area lies in the layer, where particles move a distance $\zeta$ in a time $\tau_\zeta$, so
\begin{equation}
F\sim\Delta G^{-(\nu d_h+1)}=\Delta G^{-10/3},
\label{eq:Fw}
\end{equation}
independently of $\mu$, and with Eq.~\eqref{eq:lambda}
\begin{equation}
F\sim\Pe^{\theta},\qquad\theta=\frac{\nu d_h+1}{\nu d_h+1+\mu}=\frac{10}{10+3\mu}.
\label{eq:theta}
\end{equation}
For $\mu=1$ these are the Gaussian exponents $10/13$ and $3/13$. One relation between $\theta$ and $\lambda$ does not rest on the scaling argument. For $F\gg1$ in an isotropic landscape, Eq.~\eqref{eq:width} gives $F\simeq\Pe\,\Var_W(V)^{1/2}\sim\Pe\,\Delta G^{\mu}$ without an estimate of the circulation time, so that $\theta=1-\mu\lambda$ for any layer characterized by a single width; only the geometric relation, Eq.~\eqref{eq:Fw}, remains a scaling assumption. The flat level slows circulation exactly on the contours that carry long-range transport, so the layer must reach farther from the percolating level, where the contours are smaller, before circulation and cross-contour diffusion balance; $\theta$ decreases with $\mu$. For $\mu\to0$ the stream function jumps at the percolating level, and $\theta\to1$, the exact result for an isotropic network of narrow jets~\cite[Eq.~(4.161)]{Isichenko1992}; Eq.~\eqref{eq:width} gives it directly, since $V=\pm1$ has $\Var_W(V)=1$ and $F=(1+\Pe^2)^{1/2}$.

Equation~\eqref{eq:layer} holds with the new $F$ as long as the Boltzmann factor is frozen across the layer, whose width in energy is $\Delta U\sim\sigma\Delta G^\mu\sim\sigma\Pe^{-3\mu/(10+3\mu)}$, that is, for $\beta\sigma\ll\kappa^{3\mu/10}$; this replaces the condition $\beta\sigma\lesssim\kappa^{3/10}$ of a finite slope, and the Hall deficit of Sec.~\ref{sec:hallsym} then falls as $\kappa^{\theta-1}=\kappa^{-3\mu/(10+3\mu)}$. A residual slope $\varepsilon$ at the percolating level, as in $f=(1+\varepsilon)G-\tanh G$, dominates once $\Delta G^{\mu-1}\lesssim\varepsilon$, that is, beyond the crossover $\Pe_\varepsilon\sim\varepsilon^{-(\nu d_h+\mu+1)/(\mu-1)}$, which is $\varepsilon^{-19/6}$ for $\mu=3$.

Equation~\eqref{eq:theta} differs from earlier variable exponents. In periodic and closed flows the exponents depend on how the velocity behaves near the stagnation points~\cite{FannjiangPapanicolaou1994} or, for shear flows, near the extrema of the velocity~\cite{Giona2004}, and Ref.~\cite{FannjiangPapanicolaou1994} noted that a velocity vanishing on the separatrices would change the scaling, without working this case out. For random flows, Ref.~\cite{FannjiangPapanicolaou1997} obtained $\theta=(10+7\beta')/(13+7\beta')$ by giving the saddle heights a density $\propto|s|^{\beta'}$ near zero while keeping $|\nabla U|$ bounded away from zero. A monotone flattening produces the same statistics of saddle heights with $\beta'=1/\mu-1$, but it violates the second assumption along the whole percolating contour. Inserted into the saddle-statistics form it would give $\theta=(3\mu+7)/(6\mu+7)$, that is 0.684, 0.640, and 0.595 for $\mu=2$, 3, and 5, rather than 0.625, 0.526, and 0.400. The degenerate potentials of Ref.~\cite{TrugmanWeinrib1985} change the percolation geometry itself; here the geometry is unchanged and only the dynamics on it changes.

\subsection{Numerical test}\label{sec:flatnum}

\begin{figure*}[t]
\includegraphics[width=\textwidth]{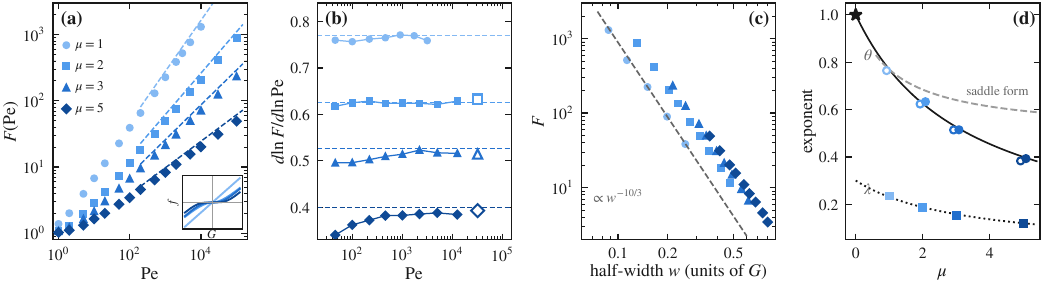}
\caption{Flat percolating levels. (a)~Passive dispersion for $\mu=1$ (Gaussian), 2, 3, and 5 (light to dark); dashed: slopes $10/(10+3\mu)$. Inset: the functions $f(G)$. (b)~Local slope $d\ln F/d\ln\Pe$ from five consecutive points (the 16 landscapes of the runs up to $\Pe=10^4$, with the Heun scheme there and the RK4-drift scheme above), with jackknife errors; dashed: $10/(10+3\mu)$; large open symbols: effective exponents over the highest decade, $\Pe=10^4$--$10^5$, on 64 landscapes with the RK4-drift scheme, drawn at $\Pe=10^{4.5}$. (c)~Dispersion against the half-width $w$ of the band of levels that carries half of the transport, in units of $G$, for $\Pe\ge10^2$; dashed: slope $-10/3$. (d)~Exponents against $\mu$: $\theta$ over the highest decade (filled circles) and over $\Pe=10^2$--$10^4$ (open circles); $\lambda$ (squares); solid: Eq.~\eqref{eq:theta}; dotted: Eq.~\eqref{eq:lambda}; dashed: the saddle-statistics form $(3\mu+7)/(6\mu+7)$; star: the exact limit $\theta=1$ at $\mu=0$; the circles are displaced horizontally for clarity.}
\label{fig:flat}
\end{figure*}

We tested Eqs.~\eqref{eq:lambda}--\eqref{eq:theta} on landscapes $U=\sigma f(G)$ that share the percolating contours of a Gaussian field but approach them as $|G|^2$, $|G|^3$, and $|G|^5$: $f=G-\sgn(G)(1-e^{-|G|})$ ($\mu=2$), $f=G-\tanh G$ ($\mu=3$), and $f=G-\tanh G-\tfrac13\tanh^3G$ ($\mu=5$), each with slope one at large $|G|$ [inset of Fig.~\ref{fig:flat}(a)]. Since the exponents are properties of the passive problem, we simulated passive tracers, in periodic boxes of $128\ell$ with a grid spacing of $\ell/16$, so that the interpolating spline reproduces the flat level; for $\mu=2$, whose $f$ has a jump of the second derivative at $G=0$, the spline leaves a residual slope of order $0.01$ there, whose crossover $\Pe_\varepsilon$ lies many decades beyond our range (Appendix~\ref{app:methods}). Up to $\Pe=10^4$ we used 16 landscapes; at $\Pe=10^4$, $3\times10^4$, and $10^5$ we used 64 landscapes and the RK4-drift scheme.

\begin{table}[t]
\caption{Exponents of flat percolating levels. $\theta_{\rm th}=10/(10+3\mu)$; $\theta_{2-4}$ and $\theta_{4-5}$ are fitted over $\Pe=10^2$--$10^4$ (16 landscapes) and over the highest decade, $\Pe=10^4$--$10^5$ (64 landscapes, RK4-drift scheme); $\lambda_{\rm th}=3/(10+3\mu)$; $\lambda$ and the slope $s_w=d\ln F/d\ln w$ are fitted from $\Pe=10^2$ to the highest point; $\theta_{\rm sad}=(3\mu+7)/(6\mu+7)$ is the saddle-statistics form. Errors in parentheses are statistical (jackknife over landscapes); $\theta_{4-5}$ has in addition a systematic uncertainty of about $\pm0.019$, and $\lambda$ and $s_w$ depend on the quantile that defines the width (text).}
\label{tab:flat}
\begin{ruledtabular}
\begin{tabular}{cccccccc}
$\mu$ & $\theta_{\rm th}$ & $\theta_{2-4}$ & $\theta_{4-5}$ & $\lambda_{\rm th}$ & $\lambda$ & $s_w$ & $\theta_{\rm sad}$ \\ \hline
1 & 0.769 & $0.764(3)$ & -- & 0.231 & $0.235(3)$ & $-3.25(5)$ & 0.769 \\
2 & 0.625 & $0.623(5)$ & $0.633(5)$ & 0.188 & $0.188(2)$ & $-3.33(5)$ & 0.684 \\
3 & 0.526 & $0.514(2)$ & $0.515(4)$ & 0.158 & $0.154(1)$ & $-3.35(4)$ & 0.640 \\
5 & 0.400 & $0.383(4)$ & $0.393(4)$ & 0.120 & $0.118(1)$ & $-3.25(4)$ & 0.595 \\
\end{tabular}
\end{ruledtabular}
\end{table}

The effective exponents over the highest decade, $\Pe=10^4$--$10^5$, are $\theta=0.633\pm0.005$, $0.515\pm0.004$, and $0.393\pm0.004$ for $\mu=2$, 3, and 5 (statistical errors; Table~\ref{tab:flat} and Fig.~\ref{fig:flat}). The convergence checks at $\Pe=10^5$ below resolve changes of $F$ of about 4.3\% (grid, box, and time step combined in quadrature; the box and time-step checks were not run for every $\mu$), which corresponds to $\pm0.019$ in an exponent over one decade. We use this as the scale of the systematic uncertainty; it is the resolution of the checks, not a measured bias. The exponents differ from $10/(10+3\mu)$ by $+1.3\%$, $-2.2\%$, and $-1.8\%$, within these combined errors. Over $\Pe=10^2$--$10^4$ the exponents lie 0.3\%, 2.4\%, and 4.3\% below the prediction, which for $\mu=3$ and 5 is about 6 and 4 statistical errors. For $\mu=3$ the exponent hardly changes between the two windows, and in the highest decade it lies 2.8 statistical errors below the prediction, more than the two allowed by the test of Appendix~\ref{app:tests}. Without the bare diffusion, the exponents of $F-1$ are 0.636, 0.519, and 0.406, which differ by $+1.7\%$, $-1.4\%$, and $+1.5\%$; the bare term matters mainly for $\mu=5$, where $F$ is only 20--50. Extrapolated outside its hypotheses, the saddle-statistics form lies 0.05 to 0.20 above the measured exponents, 2.7 to 10.5 combined errors. Equation~\eqref{eq:theta} thus describes how the exponent depends on $\mu$, within 2.2\% over the highest decade of $\Pe$ that we reach.

How close this decade is to the asymptotic regime can be judged from the size of the contours in the layer. The layer narrows in $G$ only as $\Pe^{-3/(10+3\mu)}$: at $\Pe=10^4$ its half-width is $w=0.20$, 0.31, and 0.47 in units of $G$ for $\mu=2$, 3, and 5, compared with $w=0.087$ for the Gaussian layer at the same $\Pe$. On Gaussian fields the clusters bounded by the contours at level $\pm w$ have an area-weighted mean radius of gyration of about $11\ell$, $7\ell$, and $4\ell$ at these $w$ ($30\ell$ for the Gaussian layer) and a correlation length of $35\ell$, $20\ell$, and $11\ell$ ($108\ell$ for the Gaussian layer; Appendix~\ref{app:methods}). At $\Pe=10^5$ the correlation lengths are $62\ell$, $33\ell$, and $16\ell$ for $\mu=2$, 3, and 5, compared with a box size of $128\ell$; for $\mu=2$, where the ratio is largest, doubling the box changes $F$ by $(-2.6\pm3.7)\%$ (below). The scaling argument requires these contours to be much larger than $\ell$, which for $\mu=3$ and 5 holds only marginally.

Slow corrections of this sign and size also occur where the exponent is known. A periodic cellular flow with the stream function $\pm\Pe\,|\sin x\sin y|^\mu$ is flat to order $\mu$ at the separatrices between its cells, and the boundary-layer argument gives $F\propto\Pe^{1/(1+\mu)}$~\cite{Heinze2003}. For $\mu=3$ our numerical solution (Appendix~\ref{app:methods}) has a local exponent 4.2\% below $1/4$ between $\Pe=50$ and 200, 2.0\% below it between 3200 and 12\,800, and 0.4\% below it between $8\times10^5$ and $3\times10^6$; for $\mu=5$ the deviation stays near 4\% up to $\Pe\approx10^4$. In the random landscape the layer narrows more slowly, for $\mu=3$ as $\Pe^{-3/19}$ instead of $\Pe^{-1/4}$, so its corrections should persist to larger $\Pe$. The deviation of 2.2\% at $\mu=3$ is therefore compatible with Eq.~\eqref{eq:theta}, although this comparison does not show that it vanishes at larger $\Pe$. We made the comparison after the test of Appendix~\ref{app:tests} had failed, and it does not replace that test.

A second test eliminates $\Pe$. Equation~\eqref{eq:Fw} predicts $F\propto w^{-10/3}$ for every $\mu$, where $w$ is the measured half-width of the layer. The slopes, with errors from a jackknife over landscapes that recomputes $F$ and $w$ before each fit, are $-3.25\pm0.05$, $-3.33\pm0.05$, $-3.35\pm0.04$, and $-3.25\pm0.04$ for $\mu=1$, 2, 3, and 5 [Fig.~\ref{fig:flat}(c)], close to $-10/3$. For the three values of $\mu$ studied, this supports the geometric part of the argument, which is the same for every $\mu$; since $w$ is a quantile of the transport and crossover effects enter both $F$ and $w$, it is not an independent test of the asymptotic regime. By the relations of Sec.~\ref{sec:flatth} the columns $\theta$, $\lambda$, and $s_w$ of Table~\ref{tab:flat} are not independent: a self-similar layer has $\theta=1-\mu\lambda$ and $s_w=-\theta/\lambda$. The measured $\lambda$ give $1-\mu\lambda=0.765$, 0.624, 0.538, and 0.410; the differences from $\theta_{2-4}$ at $\mu=3$ and 5 measure how far the layer still is from self-similarity. Because the drift vanishes at $G=0$, the transport of a flat level peaks on both sides of the percolating level rather than at it: the transport per unit area is largest at $|G|\approx0.20$, 0.33, and 0.51 for $\mu=2$, 3, and 5 at $\Pe=10^4$, and at 0.12, 0.23, and 0.38 at $\Pe=10^5$, whereas for the Gaussian landscape it is largest at $G=0$. This shifts the curves for $\mu>1$ in Fig.~\ref{fig:flat}(c) to larger $w$. The width exponents themselves are $\lambda=0.188\pm0.002$, $0.154\pm0.001$, and $0.118\pm0.001$, compared with the predicted 0.188, 0.158, and 0.120. Since the flat-level profiles are not yet self-similar, the slopes depend on the quantile that defines the width more than on statistics: they lie between $-3.1$ and $-3.5$ for quantiles 0.3--0.7, and $\lambda$ changes by up to 0.013.

The numerical checks at the highest $\Pe$ change $F$ by at most 1.3 of their own errors (Appendix~\ref{app:methods}). At $\Pe=10^5$, refining the grid to $\ell/32$ on the same landscapes changes $F$ by $(-0.1\pm1.3)\%$, $(+0.8\pm1.8)\%$, and $(+1.9\pm1.5)\%$ for $\mu=2$, 3, and 5; doubling the box to $256\ell$ changes it by $(-2.6\pm3.7)\%$ and $(-2.0\pm3.6)\%$ for $\mu=2$ and 3; halving the time step changes it by $(+0.6\pm1.7)\%$ for $\mu=3$. The Heun and RK4-drift schemes agree at $\Pe=10^4$ within 2\%. Restoring a small slope, $f=(1+\varepsilon)G-\tanh G$, returns the dispersion to the $10/13$ class: the data for $\varepsilon=0.1$ and 0.3 collapse onto one curve of $\Pe\,\varepsilon^{19/6}$ within 2\%--7\% (Appendix~\ref{app:other}). For odd particles on the $\mu=3$ landscape, Eq.~\eqref{eq:layer} with the measured $F$ and $U_c=0$ gives $D$ within 3\% for $\kappa=10$--$10^4$ at $\beta\sigma=1$.

A flat percolating level is a fine-tuned property: any residual slope restores the $10/13$ class beyond $\Pe_\varepsilon$. We know of no physical landscape in which it arises naturally (Sec.~\ref{sec:real}). The result shows, however, that percolation alone does not fix the exponent of odd transport: the shape of the potential at the percolating level can change it.

\section{Hall response at weak drive}\label{sec:hall}

The effective tensor that sets the diffusivity also sets the drift under a weak force. Diffusion depends only on its symmetric part, the Hall angle on the ratio of its antisymmetric to its symmetric part, and the dualities of Sec.~\ref{sec:weight} relate the two parts. The relations of Secs.~\ref{sec:hallmirror} and \ref{sec:hallsym} are corollaries of Eq.~\eqref{eq:mirror} and the Onsager relation. All results of this section hold in linear response, whose range is discussed in Sec.~\ref{sec:linear}.

To first order in a uniform force $\bm f$, the stationary solution of Eq.~\eqref{eq:conductor} with the force included is $\phi=1-\beta\bm\chi\cdot\bm f$, and the mean velocity is $\bm v=\Sig^*\bm f/(k_BTZ_+)$ (Appendix~\ref{app:proofs}). The mobility tensor $\Sig^*/(k_BTZ_+)$ has the symmetric part $D/k_BT$ for an isotropic landscape, which is the Einstein relation, and the antisymmetric part $\Sigma_H/(k_BTZ_+)$, which the symmetric mean-squared displacement does not contain. For an isotropic landscape, $\Sig^*=\Sigma_{xx}\one+\Sigma_H\J$, and the drift makes the Hall angle $\theta_H$ with the force, $\tan\theta_H=\Sigma_H/\Sigma_{xx}$. Without a landscape $\theta_H=\theta_0$.

\subsection{Mirror pairs}\label{sec:hallmirror}

By Eq.~\eqref{eq:mirror}, the effective tensors of a landscape and of its mirror image are proportional in every realization. Their Hall angles are therefore equal, although their diffusivities differ by the factor $R$ of Sec.~\ref{sec:height}. For an isotropic pair, Eq.~\eqref{eq:mirror} also fixes the product of the diffusivities, $D[U]D[-U]Z_+Z_-=D_s^2(1+\kappa^2)\cos^2\theta_H$, which at $\kappa=0$ is the Dykhne product $D_s^2$. Our numerical homogenization confirms Eq.~\eqref{eq:mirror} to $10^{-13}$ per realization. Drift simulations of the speckle-type pair (16 pairs; $f=0.05\,k_BT/\ell$ at $\beta\sigma=1$ and two forces between $10^{-3}$ and $5\times10^{-3}\,k_BT/\ell$ at $\beta\sigma=2$, extrapolated to $f\to0$ linearly in $f^2$) give at $\beta\sigma=1$ $\theta_H=(38.8\pm0.8)^\circ$ for $U_+$ and $(38.1\pm0.7)^\circ$ for $U_-$ at $\kappa=3$, where the diffusivities of the two members differ by a factor of about 1.3, and $(45.9\pm0.3)^\circ$ and $(46.2\pm0.4)^\circ$ at $\kappa=10$, where they differ by about 1.6; the paired differences are $(0.7\pm1.2)^\circ$ and $(-0.3\pm0.4)^\circ$. At $\beta\sigma=2$ and $\Pe=10^4$, where the diffusivities differ by a factor of about 3.4, $\theta_H=(69.5\pm1.0)^\circ$ and $(69.5\pm1.5)^\circ$; at $\Pe=10^3$, $(57.9\pm1.2)^\circ$ and $(59.9\pm2.6)^\circ$. The product identity holds within $(-0.6\pm1.8)\%$ and $(-0.9\pm0.9)\%$ at $\beta\sigma=1$, and within $(8\pm8)\%$ and $(-8\pm9)\%$ at $\beta\sigma=2$. Mirror reversal thus moves the percolating level, and with it the Boltzmann weight of diffusion, but preserves the Hall angle. An experiment on a mirror pair can test this without knowing the percolating level.

\subsection{Statistically symmetric landscapes}\label{sec:hallsym}

If $U$ and $-U$ have the same statistics, Eq.~\eqref{eq:mirror} for the deterministic effective tensor of an isotropic, ergodic ensemble gives $\Sig^*[-U]=\Sig^*[U]$, hence $\det\Sig^*=D_s^2(1+\kappa^2)$ and, at $\kappa=0$, $\Sig^*=D_s\one$~\cite{Dykhne1971,SimonHalperin1994,FoglerShklovskii1995}. With $D(\kappa)/D(0)=\Sigma_{xx}/D_s$ this gives
\begin{equation}
\cos\theta_H=\frac{D(\kappa)}{D(0)}\cos\theta_0
\label{eq:hallsym}
\end{equation}
without adjustable parameters. Disorder rotates the effective tensor from odd toward even response while preserving its magnitude $D_s\sqrt{1+\kappa^2}$; the tensor moves on a circle, as the two-phase quantum Hall tensor of Ref.~\cite{DykhneRuzin1994} moves on a semicircle. In the stochastic-layer regime $D(\kappa)/D(0)\simeq F\ll\kappa$, so the Hall deficit is $\cot\theta_H\simeq F/\kappa$, which for a finite slope at the percolating level falls at fixed $\beta\sigma$ as $\kappa^{-3/13}$ (for a level flat to order $\mu$ as $\kappa^{-3\mu/(10+3\mu)}$, Sec.~\ref{sec:flatth}), while the Hall conductivity $\Sigma_H=D_s(1+\kappa^2-F^2)^{1/2}$ stays close to its clean value $D_s\kappa$. In the saddle-point regime, $\beta\sigma\gtrsim\kappa^{3/10}$ for a finite slope, $D(\kappa)/D(0)$ approaches the duality bound and $\theta_H\to0$. A vanishing Hall angle in linear response thus requires a rough landscape at strong disorder.

\begin{figure*}[t]
\includegraphics[width=\textwidth]{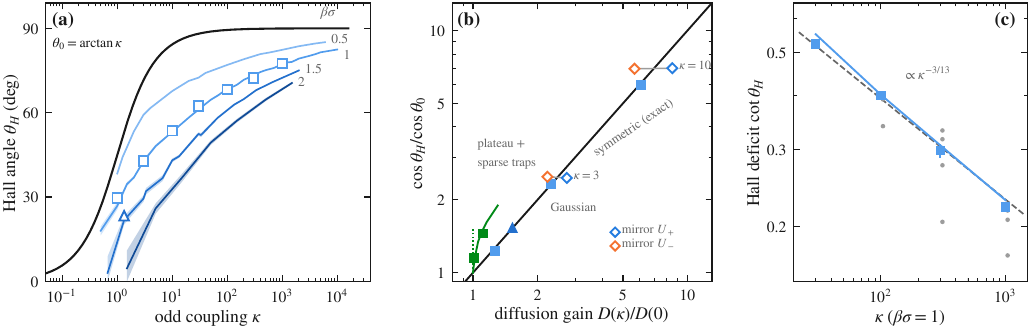}
\caption{Hall angle at weak drive. (a)~Gaussian landscapes: Hall angle from Eq.~\eqref{eq:hallsym} with the measured diffusion gain (lines, which connect the simulated points and whose small notches are statistical; bands: error of the gain) for $\beta\sigma=0.5$, 1, 1.5, and 2 (light to dark); open symbols: direction of the drift under a weak force ($f=0.05\,k_BT/\ell$ for $\kappa\le10$, the smallest well-resolved force for $\kappa=30$--1000); black: $\theta_0=\arctan\kappa$. (b)~$\cos\theta_H/\cos\theta_0$ against the diffusion gain $D(\kappa)/D(0)$. Diagonal: Eq.~\eqref{eq:hallsym}, exact for statistically symmetric landscapes; filled blue: Gaussian landscapes at $\beta\sigma=1$ and 1.5; diamonds: mirror pairs at $\beta\sigma=1$ ($U_+$ blue, $U_-$ orange); green: plateau with traps $6\,k_BT$ deep at density $0.015/\ell^2$ (squares: drift simulations; line: numerical homogenization; dotted: ideal-inclusion reference). (c)~Hall deficit $\cot\theta_H$ at $\beta\sigma=1$ against $\kappa$: line, Eq.~\eqref{eq:hallsym} evaluated with the diffusion gain; squares, drift extrapolated to $f\to0$ ($\kappa=300$, 1000) or at the smallest force ($\kappa=30$, 100); gray, drift at larger forces; dashed: slope $-3/13$. Errors are joint jackknife estimates over 16 landscapes.}
\label{fig:hall}
\end{figure*}

Drift simulations confirm Eq.~\eqref{eq:hallsym} [Fig.~\ref{fig:hall}(a)]. On Gaussian landscapes with $\beta\sigma=1$, $\theta_H=(29.7\pm1.3)^\circ$, $(42.9\pm0.8)^\circ$, and $(53.6\pm0.4)^\circ$ at $\kappa=1$, 3, and 10, compared with $\theta_0=45^\circ$, $71.6^\circ$, and $84.3^\circ$ without a landscape; at $\beta\sigma=1.5$ and $\kappa=4/3$, $\theta_H=(23.4\pm0.9)^\circ$ instead of $53.1^\circ$. With the gain measured on the same landscapes, the residuals of Eq.~\eqref{eq:hallsym} in $\cos\theta_H$ range from $(-3.0\pm1.5)\%$ to $(+0.1\pm1.5)\%$. At $\kappa=30$--1000 the drift becomes nonlinear in the force already at $f\approx0.02\,k_BT/\ell$ (Sec.~\ref{sec:linear}). At $\kappa=100$, 300, and 1000 the residuals $\cos\theta_H/[(D(\kappa)/D(0))\cos\theta_0]-1$, extrapolated to $f\to0$ as $r_0+af^2$ from three or four forces between 0.0025 and $0.05\,k_BT/\ell$, are $(+0.2\pm1.5)\%$, $(+3.3\pm2.2)\%$, and $(-2.3\pm2.2)\%$; at $\kappa=300$ and 1000, later runs with six forces down to $6.25\times10^{-4}\,k_BT/\ell$ give $(-2.5\pm3.5)\%$ and $(-3.2\pm2.8)\%$. Equation~\eqref{eq:hallsym} thus holds within about 3\% up to $\Pe=10^3$. The Hall deficit falls from $\cot\theta_H=0.400\pm0.008$ at $\kappa=100$, at the smallest force, $f=0.01\,k_BT/\ell$, to $0.299\pm0.011$ at $\kappa=300$ and $0.222\pm0.005$ at $\kappa=1000$, extrapolated to $f\to0$ from six forces down to $6.25\times10^{-4}\,k_BT/\ell$, in agreement with Eq.~\eqref{eq:hallsym} evaluated with the diffusion gain, 0.401, 0.307, and 0.230 [Fig.~\ref{fig:hall}(c)]; between the last two the local exponent is $-0.25\pm0.04$, consistent with $-3/13$. At $\kappa=30$, where only $f=0.05\,k_BT/\ell$ was run, the drift gives 0.524, 5\% below the value from the gain, 0.551, as expected from the nonlinear correction at this force (Sec.~\ref{sec:linear}). The drift at the smallest forces gives $\Sigma_H/(D_s\kappa)=0.94$--0.99 for $\kappa=100$--1000 (0.90 at $\kappa=30$), and Eq.~\eqref{eq:hallsym} with the diffusion gain gives 0.93--0.97: the Hall conductivity stays close to its clean value. Applied to all our diffusion data on Gaussian landscapes, Eq.~\eqref{eq:hallsym} predicts the Hall angle over the full range of $\kappa$ and $\beta\sigma$ [lines in Fig.~\ref{fig:hall}(a)].

\subsection{Sparse deep traps}\label{sec:traps}

Pinning landscapes, here a flat plateau with sparse, deep traps, deviate from Eq.~\eqref{eq:hallsym}: at $\kappa\lesssim3$ they lower the Hall angle with little gain in diffusion. Inside a trap the carrier density $e^{-\beta U}$ is large and the potential nearly constant, so the trap acts almost as a perfectly conducting inclusion, on whose boundary $\phi$ is constant. Because $\nabla\phi$ is then normal to the boundary, the Hall current $D_s\kappa\J\nabla\phi$ has no normal component there, and the boundary-value problem does not involve $\kappa$. For perfectly conducting traps the effective tensor is therefore (Appendix~\ref{app:proofs})
\begin{equation}
\Sig^*=\Sigma_0\one+D_s\kappa\J,
\label{eq:traps}
\end{equation}
exactly, where $\Sigma_0$ is the effective conductivity at $\kappa=0$ (for an anisotropic arrangement, $\Sigma_0\one$ stands for the symmetric effective tensor at $\kappa=0$); for disks covering an area fraction $c_t$, $\Sigma_0/D_s=1+2c_t+O(c_t^2)$. This is the Brownian counterpart of exact results for Hall conductors with superconducting inclusions~\cite{StroudBergman1984,Balagurov1982,BergmanStroud1992}; here the inclusions are wells, whose Boltzmann weight slows diffusion exponentially while the Hall conductivity stays at its clean value. Hence $D(\kappa)/D(0)=1$ and $\cot\theta_H=\Sigma_0/(D_s\kappa)$: ideal traps lower the Hall angle without enhancing diffusion.

Real wells have soft edges. For Gaussian wells $6\,k_BT$ deep and $\ell$ wide, placed without overlap at a density of $0.015/\ell^2$ on a flat plateau, drift simulations give $\theta_H=(35.4\pm0.7)^\circ$ at $\kappa=1$ and $(62.7\pm0.4)^\circ$ at $\kappa=3$, with gains $D(\kappa)/D(0)=1.01\pm0.01$ and $1.11\pm0.02$ from diffusion runs on the same landscapes; Brownian dynamics on 64 landscapes gives $1.020\pm0.010$ and $1.094\pm0.010$ (Appendix~\ref{app:other}). Numerical homogenization of the same landscape statistics gives $35.0^\circ$ and $62.5^\circ$ with gains 1.021 and 1.093, and the ideal-inclusion reference with the same $\Sigma_0$ gives $33.3^\circ$ and $63.1^\circ$ with gain one. The soft edges of the wells add a gain that grows to 1.30 at $\kappa=10$ (numerical homogenization). A statistically symmetric landscape with the same Hall angles would have gains of 1.15 and 1.45. In the plane of Fig.~\ref{fig:hall}(b), statistically symmetric landscapes lie on the diagonal, mirror pairs straddle it at equal height, and the pinning landscape studied here rises steeply from a gain of one.

\subsection{Range of linear response}\label{sec:linear}

These relations hold in linear response, which at large $\kappa$ requires small forces. At $\beta\sigma=1$ and $\kappa\ge100$, the residuals of Eq.~\eqref{eq:hallsym} and of the Einstein relation grow roughly as $(f\kappa^{0.6})^2$, reach $-10\%$ to $-30\%$ at $f=0.02$--$0.05\,k_BT/\ell$, and move $\theta_H$ toward $\theta_0$; forces $f\lesssim0.01\,k_BT/\ell$ are needed. A simple estimate gives the scale. The force tilts the potential across the largest loops of the stochastic layer, of size $\ell\Pe^{4/13}$, by $f\ell\Pe^{4/13}$, which must stay below the width of the layer in energy, $\sigma\Pe^{-3/13}$; this requires $f\ll(\sigma/\ell)\Pe^{-7/13}$. Beyond this force the drift is no longer linear in the force, and the Hall angle of driven particles differs from that of Eq.~\eqref{eq:hallsym}; the vanishing Hall angle of driven skyrmions in the creep regime~\cite{Reichhardt2018JPCM} is such a nonlinear effect. The nonlinear response is beyond the scope of this paper.

\section{Physical realizations}\label{sec:real}

The results above are stated in terms of $\kappa$ and $\beta\sigma$. We now compare the values they require with the odd couplings of known carriers and discuss how mirror landscapes can be realized.

\subsection{Odd couplings of known carriers}\label{sec:carriers}

For a rigid skyrmion, $\kappa=\Gy/\alpha\Dd$ (Sec.~\ref{sec:langevin}). Measured skyrmion Hall angles, $9^\circ\pm2^\circ$ in chiral multilayers at 6~m/s~\cite{Zeissler2020} and about $20^\circ$ in ferrimagnetic GdFeCo at 50~m/s~\cite{Woo2018} (tangents 0.16 and 0.36), are effective angles of current-driven motion that depend on the drive through pinning~\cite{Juge2019}; they do not measure the $\kappa$ of Eq.~\eqref{eq:model} directly. Small damping would give large $\kappa$, but at finite temperature the exchange of energy with the magnons of the film adds a friction that does not vanish with $\alpha$~\cite{Weissenhofer2021}, and this bounds $\kappa$. For a charged Brownian particle, $|\kappa|=|qB_z|/\zeta$ is the product of the cyclotron frequency and the momentum relaxation time. It is far below one for colloids in laboratory fields and large for electrons in clean semiconductors, which, however, are degenerate or interacting and do not obey Eq.~\eqref{eq:model}. Electrons thermally activated above a quantum Hall plateau obey the conductor equation, Eq.~\eqref{eq:conductor}, with large $\kappa$ but without the constraint of a fixed number~\cite{FoglerShklovskii1995,PolyakovShklovskii1995}, so the identities of Sec.~\ref{sec:weight}, which concern $\Sig^*$, apply to them. Particles in optical speckle potentials, which could be shaped into the speckle-type pair or a flat level, have small odd couplings. In nonreversible Langevin samplers $\kappa$ is free~\cite{Duncan2016,ReyBelletSpiliopoulos2015}. At fixed friction $D_s$ decreases as $\kappa$ grows, and at fixed gyrocoupling it does so for $\kappa>1$ (Sec.~\ref{sec:langevin}); this lengthens the time to reach the long-time diffusion but does not enter the mirror ratio.

The level selection on the speckle-type pair needs $\kappa\approx10$--30, some 30 to 190 times the tangents of the measured skyrmion Hall angles: for $\beta\sigma=0.5$--3, $\eta$ lies between 0.6 and 0.9 at $\kappa=10$ and between 0.86 and 1.00 at $\kappa\ge30$ in Table~\ref{tab:etamap} [Fig.~\ref{fig:eta}(b)], compared with 0.04--0.57 for ordinary particles. Part of the effect appears at smaller $\kappa$: at $\beta\sigma=1$ and $\kappa=3$, 8 to 19 times these tangents, $R=1.31$, compared with 1.08 for ordinary particles. The matched pair needs $\kappa\sim10^4$ for the full effect, which no known Brownian carrier reaches: at $\beta\sigma=0.5$, $\eta=0.77$ at $\kappa=2\times10^3$ and 0.94 at $\kappa=2\times10^4$. At $\kappa=30$ the member with the higher percolating level diffuses 9\% ($\beta\sigma=1$) and 31\% ($\beta\sigma=2$) more slowly than the other, and at $\kappa=100$, 26\% and 61\% more slowly. A flat percolating level does not arise naturally in any system we know and would have to be shaped, for example in a speckle potential. The equality of the Hall angles of a mirror pair, Sec.~\ref{sec:hallmirror}, holds at every $\kappa$.

\subsection{Realizing mirror landscapes}\label{sec:mirrorreal}

Since $D$ is even in $\kappa$, a mirror pair needs only the landscape to change sign. Particles of opposite charge and equal mobility in one electrostatic landscape and one magnetic field see $U$ and $-U$ and realize the pair exactly. Their odd couplings also have opposite signs, so that their Hall angles have equal magnitude and opposite sign, while their diffusivities are compared as in Sec.~\ref{sec:height}. For skyrmions, reversing the magnetization of the film together with the bias field reverses the topological charge, and with it $\kappa$, and the Zeeman energy in the stray field of a fixed external magnetic pattern, but not the pinning by variations of anisotropy or thickness, which is even in the magnetization. The reversal therefore realizes a mirror pair only where the external landscape dominates, and to first order in the stray field. Near the compensation temperature of the angular momentum of a ferrimagnet the gyrotropic force is reduced~\cite{Woo2018} and vanishes~\cite{Hirata2019}, which provides an ordinary-particle reference on the same landscape; since $D_s$ changes with $\kappa$ (Sec.~\ref{sec:langevin}), the comparison then uses $D/D_s$ at the two settings, and a change of temperature also changes $\beta$, the damping, and, through the magnetization, $U$.

\section{Conclusion}\label{sec:conclusion}

We have studied the long-time diffusion of particles with an odd mobility in two-dimensional random landscapes by mapping it onto a Hall conductor with the Boltzmann factor as carrier density. In Gaussian landscapes at large P\'eclet number, these particles spend most of their time away from the percolating level but travel almost only near it, and Brownian dynamics confirms the known stochastic-layer law, Eq.~\eqref{eq:layer}, with its exponent $10/13$. The mirror ratio $R=D[U]/D[-U]$ makes the selected level measurable. For every periodic realization it is, up to the factor $Z_-/Z_+$, an average of Boltzmann factors over one positive weight, and the two limits of $\ln R$ depend on different properties of the landscape. At weak disorder and fixed $\kappa$, $\ln R$ is of third order in the disorder strength and set by a three-point statistic. At weak disorder and fixed P\'eclet number, its leading term is of first order and proportional to the mean level of the weight, which tends to the percolating level as the P\'eclet number increases. Where the limiting values of $\ln R$ have opposite signs, the member of a pair that diffuses faster changes with the odd coupling, as it does in one of the two families we examined.

Two kinds of mirror pairs separate the percolating level from the low-order statistics of the landscape. The members of the speckle-type pair have the same one-point distribution and covariance. The transport at $\Pe=10^4$ and $\beta\sigma=1$ places the percolating level of $U_+$ at $(-0.304\pm0.006)\sigma$, and the geometry of the landscape alone at $(-0.3057\pm0.0015)\sigma$. The members of the matched pair have the same statistics up to three points but differ in connectivity. Here ordinary particles reach less than 3\% of the percolation limit of $\ln R$ up to $\beta\sigma=4$ in the construction used (numerical homogenization), whereas odd particles reach $(93.5\pm3.0)\%$ at $\beta\sigma=0.5$ and $\Pe=10^4$, where they diffuse 39\% more slowly in the member with the higher percolating level.

The dispersion exponent depends on the shape of the level. If the potential is flat to order $\mu$ there, a scaling argument gives $10/(10+3\mu)$ instead of $10/13$, and the effective exponents over the highest decade of $\Pe$ agree with this within 2.2\%; the dependence of the dispersion on the width of the layer, $\Delta G^{-10/3}$, stays the same. Under a weak force, the members of a mirror pair have equal Hall angles although their diffusivities differ. In statistically symmetric landscapes the Hall angle follows from the diffusion gain; sparse deep traps lower the Hall angle with little gain in diffusion at $\kappa\lesssim3$.

We have not proved that the weight concentrates on the percolating level. The concentration follows from the stochastic-layer law, in the passive limit through a comparison that requires a bounded landscape, but this law is itself a scaling result. We have confirmed the concentration numerically for one field, and a proof would turn the measurement of Sec.~\ref{sec:height} into an exact statement. Experiments are limited by the odd couplings available. The level selection on speckle-type landscapes needs $\kappa\approx10$--30; the full effect on matched disorder needs $\kappa\sim10^4$, beyond any Brownian carrier we know. Smaller odd couplings already show part of it: the mirror ratio of the speckle-type pair at $\beta\sigma=1$ is 1.31 at $\kappa=3$, compared with 1.08 for ordinary particles, and at $\beta\sigma=2$ and $\kappa=30$ odd particles diffuse 31\% more slowly in the member of the matched pair with the higher percolating level, whereas for ordinary particles the two diffusivities agree within the statistical error of 0.2\%. We also know of no physical system in which a flat percolating level arises naturally. Electrons thermally activated above a quantum Hall plateau have large $\kappa$ and a local conductivity of the same form. Because the exact representation concerns the effective conductivity tensor alone, it applies to them as well; the mirror ratio, without the factor $Z_-/Z_+$, then compares the activated conductivities for potentials of opposite sign, such as those of attractive and repulsive impurities~\cite{Haug1987}. The weak-drive relations of Sec.~\ref{sec:hall} end where the force tilts the landscape across the stochastic layer, and what replaces them at finite drive is a separate question~\cite{Chepelianskii2011}.

\begin{acknowledgments}
We acknowledge support from the National Natural Science Foundation of China (Grant No. 12104147) and the industry-university cooperation project with DataComp AI (Project No. H202591470640).
\end{acknowledgments}

\section*{Data availability}
The code used to generate the random landscapes, perform the simulations, and analyze the results, together with the data underlying the figures and tables of this article, is openly available~\cite{ourcodes}.

\appendix
\section{Proofs}\label{app:proofs}

\subsection{Homogenization, drift, and the Onsager relation}

With a uniform force $\bm f$ added, the drift of Eq.~\eqref{eq:model} is $-\gamma^{-1}(\one+\kappa\J)(\nabla U-\bm f)$. Because $\nabla\cdot(\J\nabla p)=0$, the Fokker--Planck equation can be written $\partial_tp=\nabla\cdot[\gamma^{-1}(\one+\kappa\J)(k_BT\nabla p+p\nabla U-p\bm f)]$, and with $p=n\phi$, $n=e^{-\beta U}$,
\begin{equation}
\partial_t(n\phi)=\nabla\cdot\bigl[\Sig(\nabla\phi-\beta\bm f\phi)\bigr],
\label{eq:FPf}
\end{equation}
which for $\bm f=0$ is Eq.~\eqref{eq:conductor}. The current $\bm j=-\Sig(\nabla\phi-\beta\bm f\phi)$ differs from the probability current by $D_s\kappa\J\nabla p$, which is divergence free and averages to zero over a period. For a periodic landscape, let $\chi_j$ solve the cell problem, Eq.~\eqref{eq:cell}. Standard periodic homogenization of Eq.~\eqref{eq:FPf} at $\bm f=0$, with the invariant density $n/Z_+$, gives the long-time diffusion tensor $\mathrm{sym}\,\Sig^*/Z_+$ with $\Sig^*=\langle\Sig\E\rangle$, whose half trace is Eq.~\eqref{eq:D}. To first order in $\bm f$ the stationary solution is $\phi=1-\beta\bm\chi\cdot\bm f$, because $\nabla\cdot[\Sig(\nabla\phi-\beta\bm f)]=-\beta f_j\nabla\cdot[\Sig(\bm e_j+\nabla\chi_j)]=0$. The current is then $\bm j=\beta\Sig\E\bm f$, and the mean velocity, the average current divided by $Z_+$, is $\bm v=\Sig^*\bm f/(k_BTZ_+)$. Since $\langle\nabla\chi_i\cdot\Sig\E\bm e_j\rangle=-\langle\chi_i\nabla\cdot(\Sig\E\bm e_j)\rangle=0$, the effective tensor also has the energy form $\Sig^*=\langle\E^{\mathsf T}\Sig\E\rangle$. The cell problem of the transposed conductor $\Sig^{\mathsf T}$, which is the conductor with $-\kappa$, has the effective tensor $(\Sig^*)^{\mathsf T}$; this is the Onsager relation $\Sig^*(-\kappa)=\Sig^*(\kappa)^{\mathsf T}$.

\subsection{The three identities}

(i)~The columns of $\E$ are the gradients of $\bm\Phi=\bm r+\bm\chi$ with $\bm\chi$ periodic. Then $W=\det\E=1+\nabla\cdot\bm\chi+\det(\nabla\bm\chi^{\mathsf T})$, and both $\nabla\cdot\bm\chi$ and the Jacobian determinant of a periodic map are divergences of periodic fields, so $\langle W\rangle=1$.

(ii)~The columns of $\Sig\E$ are divergence free. In two dimensions every divergence-free field is $\J\nabla\Psi$ for some potential $\Psi$, so $\Sig\E=\J\nabla\bm\Psi^{\mathsf T}$, with each $\Psi_k$ linear plus periodic because $\langle\Sig\E\rangle=\Sig^*$ is constant. The Jacobian determinant is a null Lagrangian, so $\langle\det(\Sig\E)\rangle=\det\J\,\langle\det\nabla\bm\Psi^{\mathsf T}\rangle=\det\langle\J\nabla\bm\Psi^{\mathsf T}\rangle=\det\Sig^*$. With $\det\Sig=D_s^2(1+\kappa^2)e^{-2\beta U}$ this is Eq.~\eqref{eq:exactdet}.

(iii)~Rotating fields and currents, $\nabla\phi\to\J\bm j$ and $\bm j\to c\J\nabla\phi$, maps a two-dimensional conductor $\Sig$ onto $c\J\Sig^{-1}\J^{-1}$, and effective tensors transform in the same way~\cite{Keller1964,Dykhne1971,Mendelson1975,Dykhne1970Hall,Milton1988}. For $\Sig=D_sn(\one+\kappa\J)$ and $c=D_s^2(1+\kappa^2)$, the image is $D_sn^{-1}(\one-\kappa\J)$, the conductor of $-U$ with odd coupling $-\kappa$. With the identity $\J\mathsf A^{-1}\J^{-1}=\mathsf A^{\mathsf T}/\det\mathsf A$ for $2\times2$ matrices, $\Sig^*[-U,-\kappa]=c\,\Sig^*[U,\kappa]^{\mathsf T}/\det\Sig^*[U,\kappa]$, and the Onsager relation turns this into Eq.~\eqref{eq:mirror}. Taking traces and using Eq.~\eqref{eq:D}, $R=(Z_-/Z_+)\tr\Sig^*[U]/\tr\Sig^*[-U]=(Z_-/Z_+)\det\Sig^*[U]/c$, which with Eq.~\eqref{eq:exactdet} is Eq.~\eqref{eq:exactR}. The trace is used because Eq.~\eqref{eq:D} defines $D$ by the half trace; no isotropy is assumed. The same map takes the field matrix: the columns of $\J\Sig\E$ are curl free with mean $\J\Sig^*$, so the field matrix of $(-U,-\kappa)$ is $\E'=\J\Sig\E(\Sig^*)^{-1}\J^{-1}$, and $W[-U,-\kappa]=\det\E'=(\det\Sig/\det\Sig^*)\,W$, which with Eq.~\eqref{eq:exactdet} is Eq.~\eqref{eq:Wdual}.

(iv)~For $2\times2$ matrices, $\mathsf M^{\mathsf T}\J\mathsf M=(\det\mathsf M)\J$. The energy form then gives $\Sig^*=D_s\langle n\E^{\mathsf T}\E\rangle+D_s\kappa\langle nW\rangle\J$: the symmetric part is positive definite and the antisymmetric part is Eq.~\eqref{eq:exactH}. At first order in $\kappa$, steps (i), (ii), and (iv) reduce to the low-field results of Refs.~\cite{Bergman1983,BrianeManceauMilton2008}.

\subsection{Weak disorder}

Write $x=\beta\sigma$, with $\langle V\rangle=0$ (Sec.~\ref{sec:weight}), and expand $\E=\one+x\E_1+x^2\E_2+\dots$. At first order the cell problem gives $\Delta\chi_1^j=\partial_jV+\kappa(\J\bm e_j)\cdot\nabla V$, hence $\E_1=\mathsf T(\one+\kappa\J)$ with $\mathsf T=\nabla\nabla\Delta^{-1}V$, $\tr\E_1=V$, and $\det\E_1=(1+\kappa^2)\det\mathsf T$. Thus $W=1+xV+x^2W_2+x^3W_3+\dots$ with $W_2=\tr\E_2+(1+\kappa^2)\det\mathsf T$. At second order the cell problem reads $\Delta\chi_2^j=\nabla\cdot[V(\one+\kappa\J)\nabla\chi_1^j]-\nabla\cdot[\tfrac12V^2(\one+\kappa\J)\bm e_j]$. Integrating by parts against $\partial_j\Delta^{-1}V$ and using $\tr(\mathsf T\J\mathsf T\J)=-2\det\mathsf T$ and $\tr\mathsf T^2=V^2-2\det\mathsf T$ gives $\langle V\tr\E_2\rangle=\langle V^3\rangle/2-2(1+\kappa^2)\langle V\det\mathsf T\rangle$, so that $\langle VW_2\rangle=\langle V^3\rangle/2-(1+\kappa^2)B_3/2$. Because $\langle W\rangle=1$ at every $x$, $\langle W_k\rangle=0$ for $k\ge1$, and expanding $\langle e^{-2xV}W\rangle$ to third order gives $\ln\langle e^{-2xV}\rangle_W=x^3[(1+\kappa^2)B_3-\langle V^3\rangle/3]+O(x^4)$. The cumulant expansion gives $\ln(Z_-/Z_+)=x^3\langle V^3\rangle/3+O(x^5)$. Finally $R(-x)=1/R(x)$, because changing the sign of $x$ exchanges $U$ and $-U$, so $\ln R$ contains only odd powers of $x$, and Eq.~\eqref{eq:cubic} follows. It holds for each realization, with $B_3$ and $\langle V^3\rangle$ the averages over that realization.

\subsection{Passive limit}

At fixed $\Pe=\kappa x$ and $x\to0$, $\Sig/D_s=e^{-xV}(\one+\kappa\J)=(\Pe/x)\J+\one-\Pe\,V\J+O(x)$. A constant antisymmetric tensor does not enter the cell problem, because $\nabla\cdot(\J\nabla\chi)=0$, so $\E$ and $W$ tend to those of the passive conductor $\mathsf A_\Pe=\one-\Pe\,V\J$, and Eq.~\eqref{eq:exactR} gives $\ln R=-2x(\langle V\rangle_{W_\Pe}-\langle V\rangle)+O(x^2)$, which is Eq.~\eqref{eq:m1} for $\langle V\rangle=0$. Steps (ii) and (iv) applied to $\mathsf A_\Pe$, whose determinant is $1+\Pe^2V^2$ and whose local Hall part is $-\Pe\,V$, give $\det\mathsf A_\Pe^*=1+\Pe^2\langle V^2\rangle_{W_\Pe}$ and the antisymmetric part $-\Pe\langle V\rangle_{W_\Pe}\J$. Since $\det\mathsf A^*_\Pe=\det\Ss+(\Pe\langle V\rangle_{W_\Pe})^2$, Eq.~\eqref{eq:width} follows.

For a bounded landscape, the stochastic-layer law at fixed disorder strength also covers the passive limit. Let $V$ be bounded uniformly in the box size, $v_0>\sup V$ a constant, and $n=v_0-V$. The landscape $U_n=-k_BT\ln n$ increases with $V$, so it has the contours of $V$ and percolates at $-k_BT\ln(v_0-u_c)$. In units of $D_s$, its conductor at $\kappa=\Pe$ is
\begin{equation}
\Sig_n=n(\one+\Pe\J)=\mathsf A_\Pe+\Pe\,v_0\J+(n-1)\one.
\label{eq:aux}
\end{equation}
Let $\E_n$ and $\bar\E$ be the field matrices of $\Sig_n$ and $\mathsf A_\Pe^{\mathsf T}$. Because the currents are divergence free, $\Sig_n^*-\mathsf A_\Pe^*-\Pe\,v_0\J=\langle(n-1)\bar\E^{\mathsf T}\E_n\rangle$. The symmetric parts $\Ss_n$ of $\Sig_n^*$ and $\Ss$ of $\mathsf A_\Pe^*$ have the energy forms $\bm e\cdot\Ss_n\bm e=\langle n|\E_n\bm e|^2\rangle$ and $\bm e\cdot\Ss\bm e=\langle|\bar\E\bm e|^2\rangle$, and the Cauchy--Schwarz inequality gives, for any vectors $\bm e$ and $\bm f$,
\begin{equation}
\bigl|\bm e\cdot(\Sig_n^*-\mathsf A_\Pe^*-\Pe\,v_0\J)\bm f\bigr|\le C\,[(\bm e\cdot\Ss\bm e)(\bm f\cdot\Ss_n\bm f)]^{1/2}
\label{eq:compare}
\end{equation}
with $C=\sup|n-1|/n^{1/2}$. For $\bm f=\bm e$ it follows that $\bm e\cdot\Ss\bm e\le K^2\,\bm e\cdot\Ss_n\bm e$ with $K=[C+(C^2+4)^{1/2}]/2$. The antisymmetric parts, $\Pe\langle n\rangle_{W_n}$ and $\Pe(v_0-\langle V\rangle_{W_\Pe})$, where $W_n$ is the weight of $U_n$, then differ by at most $CK\|\Ss_n\|$; $C$ and $K$ depend neither on the box size nor on $\Pe$. If the law holds for $U_n$ and $-U_n$, the argument of Sec.~\ref{sec:meter} at fixed disorder strength gives $\|\Ss_n\|/\Pe\to0$ and $\langle n\rangle_{W_n}\to v_0-u_c$ in an isotropic infinite system. Hence $\langle V\rangle_{W_\Pe}\to u_c$, and $\det\Ss/\Pe^2\to0$ gives $\Var_{W_\Pe}(V)\to0$ by Eq.~\eqref{eq:width}. The law is thus assumed for a landscape with the contours of $V$ and, like $V$, a finite slope at the percolating level.

\subsection{Statistically symmetric landscapes and mirror products}

If $U$ and $-U$ have the same statistics, the effective tensor of an isotropic, ergodic ensemble is deterministic and the same for both, so Eq.~\eqref{eq:mirror} gives $\det\Sig^*=D_s^2(1+\kappa^2)$; at $\kappa=0$ isotropy then gives $\Sig^*=D_s\one$, so $D(0)Z_+=D_s$. With $\Sig^*=\Sigma_{xx}\one+\Sigma_H\J$, $\Sigma_{xx}=D(\kappa)Z_+=D_sD(\kappa)/D(0)$, and $\cos\theta_H=\Sigma_{xx}/(\det\Sig^*)^{1/2}$ gives Eq.~\eqref{eq:hallsym}. For an isotropic mirror pair, Eq.~\eqref{eq:mirror} gives $\Sigma_{xx}[-U]=D_s^2(1+\kappa^2)\Sigma_{xx}[U]/\det\Sig^*[U]$, and with $\det\Sig^*=\Sigma_{xx}^2/\cos^2\theta_H$, $D[U]D[-U]Z_+Z_-=D_s^2(1+\kappa^2)\cos^2\theta_H$.

\subsection{Perfectly conducting traps}

On a plateau $U=0$ ($n=1$), let nonpercolating traps $\Omega_i$ have $n\to\infty$, so that $\phi$ is constant on each. Outside the traps $\nabla\cdot(\J\nabla\phi)=0$, and since $\nabla\phi$ is normal to $\partial\Omega_i$, the Hall current $D_s\kappa\J\nabla\phi$ has no normal component there. Neither the equation on the plateau nor the conditions on the traps (constant $\phi$ and zero net current into each trap) involve $\kappa$, so $\phi$ is the $\kappa=0$ solution. The plateau contributes $D_s(\one+\kappa\J)\langle\nabla\phi\rangle$ to the mean current, where $\nabla\phi$ vanishes inside the traps, and each trap contributes a dipole fixed by the normal current it receives, which does not depend on $\kappa$. Hence $\Sig^*=\Sigma_0\one+D_s\kappa\J$, with $\Sigma_0/D_s=1+2c_t+O(c_t^2)$ for disks covering an area fraction $c_t$, as for normal--superconducting composites~\cite{StroudBergman1984,Balagurov1982}. A Gaussian well is not such an inclusion: the radius inside which $n\gg1$ grows as $w_t[2\ln(\beta U_0)]^{1/2}$ with the depth $U_0$, so the reference applies to a fixed trap geometry rather than to deep wells of fixed width. The same composite bounds the passive dispersion by compact vortices~\cite{AvellanedaMajda1991}.

\section{Numerical methods}\label{app:methods}

\subsection{Landscapes}

Gaussian fields are drawn on periodic grids of spacing $h$ by filtering white noise with the square root of the spectrum $e^{-k^2\ell^2/2}$; the landscape between grid points is the interpolating uniform cubic B-spline through the node values, which is twice continuously differentiable and gives exact gradients. The main runs use boxes of $256\ell$ with $h=\ell/4$ (Gaussian, skewed, speckle-type, and trap landscapes; $512\ell$ for Gaussian landscapes at $\Pe\ge5\times10^3$), $128\ell$ with $h=\ell/16$ for the flat levels, $16\ell$ with $h=\ell/32$ for the reversal families, and 32 grid points per period with 64, 128, and 256 periods for the matched ensembles; boxes from $128\ell$ to $1024\ell$ and halved grid spacings serve as checks. For the refinement tests, the node field is refined by exact band-limited interpolation, so that the refined field agrees with the original one at the original nodes to $5\times10^{-15}$. For the flat levels with $\mu=3$ and 5, the error of the spline gradient is below 0.1\% of the slope at the edge of the layer at $\Pe=10^4$ (one-dimensional test over grid phases, $|\nabla G|\ell=1$ and 1.4). For $\mu=2$, whose $f''$ jumps at $G=0$, it reaches 10\%--14\% of that slope, and the spline leaves a residual slope $\varepsilon=0.01$--0.03 at the level itself (half as much at $h=\ell/32$), which by Sec.~\ref{sec:flatth} matters only at $\Pe\sim\varepsilon^{-16/3}$, far beyond $10^5$. For the matched ensembles, the spline through the values of Eq.~\eqref{eq:matched} has tails outside each bump of at most $2\times10^{-4}$, below $10^{-6}$ at a distance 3 from its center. Table~\ref{tab:runs} (Appendix~\ref{app:tables}) summarizes all Brownian-dynamics simulation sets.

\subsection{Brownian dynamics}

Equation~\eqref{eq:model} is integrated in a fused GPU kernel with double-precision positions and the counter-based random number generator Philox4x32-10, whose counter contains the time step, the particle, and the landscape, with a key set by the seed of the run, so that every particle in every landscape and run has its own noise. Two schemes are used. The stochastic Heun scheme (the same noise increment in predictor and corrector, single-precision forces), which is of weak order two for additive noise, has the time step $dt=\min[10^{-3},\,c/(\sqrt2\max(\kappa,1)s_{\max})]$ with $c=0.01$, where $s_{\max}$ bounds $|\nabla U|$, so that the drift displacement per step is at most $0.01\ell$. Passive tracers are simulated with the gradient part of the drift switched off and $\kappa\sigma=\Pe$ (in units with $k_BT=1$), so that the same rule gives $dt=\min[10^{-3},\,c\sigma/(\sqrt2\,\Pe\,s_{\max})]$. The RK4-drift scheme advances the drift by a classical fourth-order Runge--Kutta step, assembled in double precision, and adds the noise once per step; it is of weak order one for the full equation, and its higher order serves the noise-free Hall flow along the contours, which it follows more accurately than the Heun scheme (below). It uses $c=0.025$. Particles start from the Boltzmann distribution of the node values of $U$, placed uniformly within a grid cell, which approximates the Boltzmann distribution on the spline surface, or uniformly for passive tracers. The diffusivity is one quarter of the least-squares slope of the mean-squared displacement over $[T/2,T]$, and errors are jackknife estimates over landscapes (over landscape pairs for mirror ratios, which keeps $D[U]$ and $D[-U]$ of one landscape paired). Quantities that combine several runs on the same landscapes, such as Hall angles, gains, and residuals, are recomputed on each leave-one-landscape-out replicate of all runs, so that covariances are included. We use 1024 to 4096 particles per landscape (8192 in the longest repetitions of Sec.~\ref{sec:bdhom}, 16\,384 and 65\,536 in the drift runs with the smallest forces, 32\,768 in the $12\ell$ boxes) and run times from $T=40$ to 6000 in units of $\ell^2/D_s$ (or of $1/D_s$ in the matched ensembles), up to $T=19\,200$ for the deepest traps; longer runs are used where trapping is strong.

The Heun scheme does not conserve $U$ exactly in the pure Hall drift. Without noise, it produces a spurious drift across contours equal to 0.7\% of the physical drift across them, the downhill drift $-\gamma^{-1}\nabla U$, at $\kappa=3\times10^4$ on a Gaussian landscape ($\beta\sigma=0.3$, with a weak uniform force), and $8\times10^{-5}$ on the matched landscapes at $\kappa=2\times10^4$; the RK4-drift scheme reduces both by more than an order of magnitude [Fig.~\ref{fig:valid}(c)]. With noise, paired runs of the two schemes on the same landscapes and initial positions agree within two standard errors at every $\kappa$ or $\Pe$ we checked: $D_{\rm Heun}/D_{\rm RK4}=0.981\pm0.016$, $1.008\pm0.012$, and $0.990\pm0.016$ for the flat levels $\mu=2$, 3, 5 at $\Pe=10^4$; $0.996\pm0.018$ and $1.008\pm0.015$ for the Gaussian passive tracer at $\Pe=10^4$ and $5\times10^3$; $1.019\pm0.016$ and $1.005\pm0.019$ for $\mu=3$ at $\Pe=3\times10^4$ and $10^5$; and the mirror ratios change by $+0.006\pm0.022$, $-0.011\pm0.022$, and $+0.002\pm0.028$ in $\ln R$ for the speckle-type pair at $\Pe=10^4$ ($\beta\sigma=1$, 2) and $3\times10^4$. These comparisons resolve about 1.5\% in $D$ [Fig.~\ref{fig:valid}(b)]. Following a rule fixed before the comparison (Appendix~\ref{app:tests}), all points with $\kappa\ge3\times10^4$ use the RK4-drift scheme. A noise-free two-step comparison of the GPU kernel with a double-precision reference implementation agrees to $3\times10^{-8}\ell$.

Further checks: at $\beta\sigma=1$ and $\Pe=300$, $10^3$, and $3\times10^3$, halving the time step, halving the grid spacing, doubling the box, or doubling $T$ changes $D$ by at most 3.3\%, within two standard errors; for the Gaussian passive tracer at $\Pe=10^4$, doubling the box changes $F$ by a factor $0.986\pm0.016$. The code reproduces the exact $\kappa=0$ diffusivity of Gaussian landscapes, $D_s/\sqrt{Z_+Z_-}$, within 1.7 standard errors for $\beta\sigma=0.25$--1.5 at $T=320$; at $T=40$ the slope overestimates the $\kappa=0$ value by 2\%--6\% for $\beta\sigma\ge1$ because of trapped particles, so the Gaussian runs at small $\kappa$ use $T\ge160$ (for the speckle-type pair see Appendix~\ref{app:finite}). On the matched landscapes at $\kappa=2\times10^4$, the occupation of the level bins agrees with the Boltzmann distribution on the spline surface within 0.2\% in every bin ($\chi^2=21$ and 32 for $U$ and $-U$, summed over the 40 occupied bins, a diagnostic that ignores the correlations between bins and between times).

\subsection{Numerical homogenization}

The cell problem, Eq.~\eqref{eq:cell}, is solved by a spectral Lippmann--Schwinger iteration with a homogeneous reference medium, preconditioned with the Riesz operator and solved by the generalized minimal residual method (GMRES) to a relative residual of $10^{-10}$--$10^{-12}$ on odd grids (on even grids the Nyquist mode of the Riesz operator is not real). At $\kappa=0$ the operator is symmetric and positive definite, and we use conjugate gradients, which agree with GMRES to $10^{-9}$ or better. For the deep-trap family, where the local conductivity varies by about two orders of magnitude, GMRES needs $10^4$ iterations; a finite-volume sparse LU factorization as right preconditioner reduces this fivefold and gives the same solution to $2\times10^{-11}$. A GPU implementation of the same discretization reproduces the CPU solutions to $10^{-11}$. The correctors give $\Sig^*$, $\E$, and $W$. Resolution: on the same continuum fields with 12, 18, 24, and 36 grid points per $\ell$, the passive $m_1(\Pe)$ and the width of $W$ agree to five digits up to $\Pe=30$, and the mass of negative $W$ falls from $2\times10^{-3}$ (12 points) to $10^{-11}$ (24 points), as expected for a positive Jacobian. The comparison between finite $\beta\sigma$ and the passive limit in Sec.~\ref{sec:meter} uses a second solver, linear finite elements with a sparse LU factorization, on $256^2$ nodes at $\Pe=10$ and 30 and $384^2$ nodes at $\Pe=100$ and 300; at $\Pe=100$ and $\beta\sigma=1$ the two grids give rms differences that agree within 2\%, and in eight boxes of $24\ell$ the differences at $\Pe=30$ and 100 are smaller than in the $12\ell$ boxes. For the cellular flow of Sec.~\ref{sec:flatnum}, with the stream function $\pm\Pe\,|\sin x\sin y|^\mu$ in cells of side $\pi$, we solve one cell with finite volumes on grids refined toward the separatrices, with 160 and 240 intervals per side, and extrapolate $F$ to zero spacing, which changes it by less than $3\times10^{-4}$ for $\mu=3$ and 5; the finite elements give the same $F$ within $10^{-6}$ for $\mu=3$ and $\Pe\le800$. For the $\kappa=0$ solutions of the matched ensemble at $\beta\sigma=3$ and 4, conjugate gradients on a GPU converge to a relative residual of $10^{-10}$ in about $6\times10^3$ and $4\times10^4$ iterations. In the 64-period boxes, grids of 2025 and 3125 points per side agree to $10^{-5}$ in $\ln R$, and the duality $\det\Sig^*[U]\det\Sig^*[-U]=D_s^4$ holds to $10^{-12}$. In the 128-period boxes we solve for $U$ on 3969 points per side and obtain $D[-U]$ from the duality; on one box a direct solution for $-U$ at $\beta\sigma=4$ confirms this to $10^{-12}$, and a grid of 5103 points per side changes $\ln R$ by less than $10^{-7}$ at both $\beta\sigma$. For the $\kappa=0$ solutions on the landscapes of the Brownian dynamics, the spline surface is sampled on grids of 1029 to 3125 points per side; at $\beta\sigma\ge2$ the 1029-point values are not converged, and we correct them by the mean difference between the 3125-point and 1029-point solutions on eight of the landscapes, $+0.0047$ and $+0.028$ in $\ln R$ at $\beta\sigma=2$ and 3, which varies between these landscapes with standard deviations of 0.0002 and 0.0012 and so adds at most 0.0004 to the error of $\ln R$; there the 2025- and 3125-point solutions differ by $2\times10^{-5}$ and $3\times10^{-4}$. The solutions at $(\beta\sigma,\kappa)=(3,1)$ and $(2,5)$ on the landscapes of the Brownian dynamics, where the local conductivity varies by factors of up to $3\times10^4$ and $10^3$, were obtained with the stabilized biconjugate gradient method [BiCGStab(8)] on a GPU to a relative residual below $10^{-5}$; on the 1029-point grid they satisfy Eq.~\eqref{eq:mirror} within $4\times10^{-5}$. We use the 2025-point grid at $(3,1)$, where 1029 points give a value of $\ln R$ lower by 0.024 and 3125 points one higher by $2\times10^{-4}$ (two landscapes), and 1029 points at $(2,5)$, with the correction $+0.0014$ found on four of the landscapes with 2025 points (with 1575 points, $\ln R$ is lower by only $6\times10^{-5}$).

The identities of Sec.~\ref{sec:weight} were checked on single realizations of the speckle-type field and of anisotropic and skewed fields (the relation between the weights of a pair, Eq.~\eqref{eq:Wdual}, holds pointwise to $5\times10^{-8}$, and the identity for $\det(\mathrm{sym}\,\Sig^*)$ to $10^{-11}$): $\langle W\rangle=1$ to $10^{-9}$; $R$ computed from $D[U]$ and $D[-U]$ and from Eq.~\eqref{eq:exactR} agree to $10^{-8}$ or better (for anisotropic fields with principal diffusivities in the ratios 2.5 and 7.0, at $\beta\sigma=1$, $\kappa=3$ and $\beta\sigma=1.5$, $\kappa=10$, both give $R=1.270$ and 2.258); Eq.~\eqref{eq:exactH} holds to $10^{-10}$ and Eq.~\eqref{eq:exactdet} to $10^{-11}$; Eq.~\eqref{eq:mirror} holds to $10^{-13}$; in the passive limit, $-2\langle V\rangle_{W_\Pe}$, the coefficient of $\J$ in the passive tensor divided by $\Pe/2$, and $\ln R/\beta\sigma$ at $\beta\sigma=0.01$ agree to $10^{-5}$ at $\Pe=1$, 3, and 10, and Eq.~\eqref{eq:width} holds to machine precision.

\subsection{Brownian dynamics against numerical homogenization}\label{sec:bdhom}

\begin{figure*}[t]
\includegraphics[width=\textwidth]{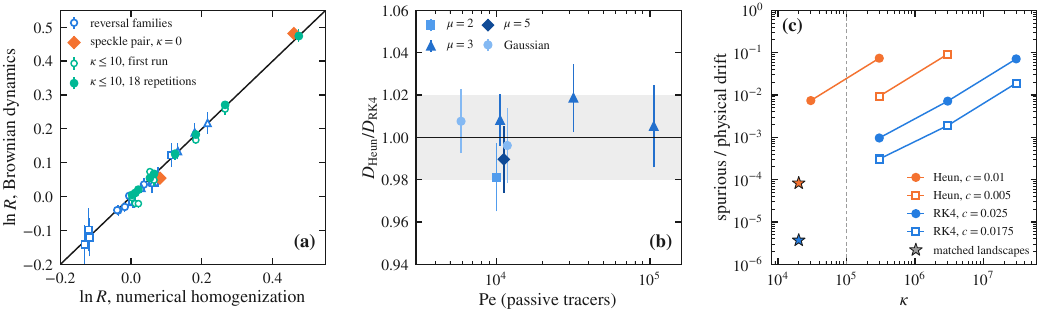}
\caption{Validation of the numerical methods. (a)~$\ln R$ from Brownian dynamics against numerical homogenization of the same landscapes: reversal families at $\beta\sigma=0.5$ and $\kappa\le60$ (open blue; circles two-scale, squares deep traps, triangles control), speckle-type pair at $\kappa=0$ (orange diamonds), and speckle-type pair at $\kappa=1$, 3, 10 and $\beta\sigma\le1$ (green; open: the first run, filled: the mean of 18 repetitions); line: equality. (b)~Ratio of the diffusivities from the Heun and RK4-drift schemes on the same landscapes and initial positions, for Gaussian and flat-level passive tracers, displaced horizontally for clarity; band: $\pm2\%$. (c)~Spurious drift across contours without noise, relative to the physical drift across them (the downhill drift), for both schemes on a Gaussian landscape ($\beta\sigma=0.3$, with a weak uniform force) and on the matched landscapes (stars, $\kappa=2\times10^4$); $c$ sets the time step (text), with $c=0.01$ (Heun) and 0.025 (RK4-drift) in the simulations and smaller values for comparison; dashed: $\kappa=10^5$, the largest odd drift used in this paper ($\kappa\sigma=\Pe=10^5$ for the passive tracers, which have no downhill drift and are checked by the paired runs of panel b). Errors are jackknife estimates over landscapes.}
\label{fig:valid}
\end{figure*}

On the same landscapes the two methods agree within the accuracy of the Brownian dynamics [Fig.~\ref{fig:valid}(a)], except at strong disorder and small $\Pe$, where the runs are too short (below). For the reversal families at $\beta\sigma=0.5$ and $\kappa\le60$, all 18 comparisons of $\ln R$ agree within $\max(2\,{\rm SE},0.01)$. For the speckle-type pair at $\beta\sigma\le1$ and $\kappa=1$, 3, and 10 (16 pairs), the first Brownian-dynamics run agrees within 1.5 jackknife errors at six of nine points and differs by 0.02--0.04 in $\ln R$, 2.4--3.6 jackknife errors, at three points with $\Pe\le2.5$; the values of numerical homogenization there change by less than $10^{-5}$ when the grid is refined from 1029 to 1575 points per side ($10^{-3}$ at $\beta\sigma=1$, $\kappa=10$). Because both methods use the same landscapes, the error of their difference is the noise of the Brownian dynamics, which the jackknife over pairs estimates (the run-to-run scatter below confirms it). The nine points of this run are independent jobs with their own noise seeds and the same settings as the repetitions; measured in units of these errors, their deviations give $\chi^2=31.5$ for nine points ($p\approx5\times10^{-3}$; since the errors are estimated from 16 pairs, we compare $\chi^2$ here and below with the sum of as many squared Student $t$ variables with 15 degrees of freedom). We repeated all nine points on the same landscapes with new noise: eight runs with the original settings, eight with half the time step, and two with half the time step and four times the run time and particle number. Pooled within each set, they agree with numerical homogenization at every point, with $\chi^2=7.6$, 6.7, and 4.8 for nine points and a largest deviation of 1.7 pooled errors; all 18 runs combined, with inverse-variance weights of the three sets, give $\chi^2=4.6$ and a largest deviation of 1.5 standard errors [these are the values shown in Fig.~\ref{fig:eta}(b), Fig.~\ref{fig:valid}(a), and Table~\ref{tab:etamap}]. The scatter of $\ln R$ between runs equals the single-run jackknife error: the ratio of the rms deviation of single-run values from the mean of their set to the rms single-run jackknife error is $1.00$ for 126 degrees of freedom (nine points and two sets of eight runs, each set centered on its own mean), with a 95\% range of 0.88--1.12 under correct errors, and 2 of the 162 repeated single-run values deviate by more than three of their own errors. The repetitions thus show no bias of the Brownian dynamics at these nine points ($\beta\sigma\le1$, $\Pe\le10$) within the pooled errors; they do not reproduce the deviations of the first run, whose cause we have not identified.

The other 19 points of Table~\ref{tab:etamap} with $\Pe\le100$ had also been computed only once. We repeated each of them eight times on the same landscapes with new noise [with $T=160$ instead of 40 at $(1,100)$]; Table~\ref{tab:etamap} and Fig.~\ref{fig:eta}(b) show the means of these repetitions. The first runs, which are not part of the means, agree with them: $\chi^2=27.5$ for 19 points ($p=0.21$). The largest deviation, 2.7 jackknife errors of the paired difference, occurs at $(\beta\sigma,\kappa)=(0.5,30)$, where the first run gave $\eta=0.97\pm0.03$ and the repetitions give $0.857\pm0.016$; numerical homogenization of the same pairs gives $0.851\pm0.007$ on the 1029-point grid (a grid of 1575 points, used for two pairs, raises it by 0.006), and the paired difference between the repetitions and this value is $0.002\pm0.005$ in $\ln R$.

At strong disorder and small $\Pe$ the Brownian dynamics approaches the long-time limit slowly. The diffusivities decrease toward it, $D[-U]$ more slowly than $D[U]$, so that $\ln R$ increases with the run time: at $(3,1)$ the relative excess of $D$ over its long-time value $D_\infty$ is nearly the same function of $D_\infty t$ for both signs, and $D_\infty[-U]$ is the smaller one. At $(3,1)$ the eight runs of $T=1280$ give $\eta=0.594$ in the time window $[T/4,T/2]$ and 0.616 in $[T/2,T]$, whereas numerical homogenization of the same 16 pairs, which involves no time window, gives $0.642\pm0.007$; the paired difference in $\ln R$ shrinks from $-0.088\pm0.006$ to $-0.049\pm0.004$. At $(3,3)$ $\eta$ still rises by 0.017 between the two windows, at $\kappa=10$ and 30 by at most 0.005; at $\beta\sigma=1.5$ and 2 it changes by at most 0.011, within 1.4 standard errors. Because the excess decays only about as $1/t$, these changes do not bound the bias that remains. We therefore also solved the time-dependent Fokker--Planck equation, which has no particle noise, on three independent landscape pairs of $256\ell$, with linear finite elements at $h=\ell/4$ and a Laplace transform in time (on $96\ell$ boxes, $h=\ell/8$ changes the bias at $\kappa=3$, 10, and 30 by less than 10\%). For the window $[T/2,T]$ of the runs it gives a bias of $\eta$ of $-0.024\pm0.001$, $-0.021\pm0.002$, $-0.011\pm0.001$, and $-0.009\pm0.001$ at $\beta\sigma=3$ and $\kappa=1$, 3, 10, and 30, and, on $128\ell$ boxes, of at most 0.005 in size at the five points checked with $\beta\sigma=1.5$ and 2. The entries of Table~\ref{tab:etamap} at $\beta\sigma=3$ are thus too low by 0.02--0.03 at $\kappa\le3$ and by about 0.01 at $\kappa=10$ and 30. Appendix~\ref{app:finite} gives the corresponding bias of Table~\ref{tab:speckle}.

For the speckle-type pair at $\kappa=0$, the Brownian dynamics gives $\ln R=0.055\pm0.017$ at $\beta\sigma=1$, compared with 0.081 from numerical homogenization on the same 16 pairs ($-1.6$ standard errors), and $0.481\pm0.011$ at $\beta\sigma=2$, compared with 0.460 ($+1.9$ standard errors; relative to the unconverged value 0.455 of the 1029-point grid, on which the test fixed in advance was evaluated, $+2.35$, so that test failed; Table~\ref{tab:tests}); a repetition with new noise and four times the run time gives $0.455\pm0.021$ ($-0.2$ standard errors) in the original time window and 0.452--0.475 in later windows, so the repetition does not reproduce the original deviation. In the passive limit ($\Pe=100$, 32 boxes of $12\ell$), Brownian dynamics extrapolated to $\beta\sigma\to0$ gives $m_1=0.63\pm0.11$ (Heun) and $0.54\pm0.09$ (RK4-drift scheme); numerical homogenization gives 0.623. This comparison resolves about 15\%. The diffusivities themselves are resolved much better: in these 32 boxes, at $\kappa=500$, 1000, and 2000, the geometric mean $(D[U]D[-U]Z_+Z_-)^{1/2}$ from Brownian dynamics agrees with the dispersion from numerical homogenization within 0.25\%, with errors of about 0.15\%, for both schemes.

\subsection{Percolating levels}

For continuum fields we determine, on the torus, the lowest level at which the sublevel set contains a noncontractible cycle and the highest level at which the superlevel set does, each with 4- and 8-connectivity, on a grid refined to $h=\ell/8$ or finer. We assume that the two thresholds converge to the same level as the box grows (Sec.~\ref{sec:meter}); for ensemble~1 this follows from Refs.~\cite{GaretMarchandMarcovici2018,vandenBergErmakov1996}. The interval between them, the \textit{wrapping band}, has a midpoint that cancels the leading effect of connectivity and of the asymmetry between sub- and superlevel sets; this midpoint is our percolating level of a box. For the infinite-system level of the speckle-type field we use the Newman--Ziff union--find method~\cite{NewmanZiff2000} on every box and take, for each box size, the level at which the probability of wrapping in a given direction reaches its universal value at criticality (Appendix~\ref{app:finite}). For the sizes of the contours near the percolating level (Sec.~\ref{sec:flatnum}) we labeled the clusters of $\{G>u\}$ and $\{G<-u\}$ on 16 Gaussian fields of $2048\ell$ with $h=\ell/4$, deciding each ambiguous plaquette by the field value at its center, a rule under which the critical level is exactly zero on any grid. The second-moment correlation length of the finite clusters is $\xi_2=(4.13\pm0.06)\,\ell u^{-4/3}$ for $u=0.06$--0.6 (a free fit gives the exponent $1.34\pm0.02$; 4- and 8-connectivity give prefactors 3.96 and 4.32), and the area-weighted mean radius of gyration is $29.7\ell$, $11.3\ell$, $6.8\ell$, and $4.2\ell$ at $u=0.087$, 0.20, 0.31, and 0.47. For the matched ensembles the barrier between neighboring valleys is $s_{ij}a_{ij}$ for $a_{ij}\le2/3$. For larger $a_{ij}$, which occur only in ensemble~3, the bump turns the saddle into a local extremum, and the barrier, the lowest pass around it, is lower in magnitude by less than 0.011 (0.740 at $a_{ij}=0.75$). The barriers keep their order, and every box level of ensemble~3 lies below 0.35 in magnitude, so this changes no box level. A union--find pass over the bonds of the valley lattice in order of increasing level, with lattice offsets, gives the lowest level at which open bonds contain a noncontractible cycle; the same pass on the dual lattice gives the level of $-U$.

\subsection{Level-resolved transport}

Every $k$ time steps the displacement accumulated since the last record is added to $\bm S_b$ of the bin $b$ that contains the level at the start of the block ($k=16$ in the main runs, 4 and 64 in the check of Sec.~\ref{sec:levels}). With snapshots at $T/2$ and $T$, the $C_b$ of Eq.~\eqref{eq:Cb} sum to the two-point slope of the mean-squared displacement to $2\times10^{-16}$ (relative), and accumulating the $\bm S_b$ does not change the trajectories. This slope differs from the least-squares slope by 0.4\% (root mean square over all ensembles), without a mean offset. Bins are uniform in $U$ for the speckle-type pair and uniform in a nonlinear grid of $G$, finest near $G=0$, for the Gaussian and flat-level landscapes; there the bin edges in $G$ are mapped to $U$ through the transform $f$, and the level of a particle is the value of the spline surface of $U$ at its position. Negative bins, at the outer edges of the layer, carry $-0.8\%$ to $-1.4\%$ of the net excess transport for Gaussian landscapes and $-2.2\%$ to $-6.2\%$ for the flat levels; the first negative bin lies at 1.3--3 times the half-width of the band that carries 70\% of the transport, so the cumulative profile is monotone where the widths are taken. For the Gaussian landscape at $\beta\sigma=1$ and $\kappa=1000$ (Sec.~\ref{sec:levels}), a repetition on new landscapes with displacement increments attributed to bins in blocks of 4, 16, and 64 time steps gives 98.8\%--98.9\% of the excess transport in $|U|<0.47\sigma$ and 22.8\% of the particles; the attribution rule changes the transported fraction by less than 0.1 percentage points. The mean level of the excess transport is $-0.004\sigma$ at $\kappa=1000$ and $+0.009\sigma$ at $\kappa=100$.

\section{Finite size and extrapolation}\label{app:finite}

\subsection{Percolating level of the speckle-type field}

Each finite box has its own percolating level, and the levels of boxes of size $L$ scatter with a standard deviation that falls as $L^{-0.64}$ in our data. The level of the infinite system therefore requires an extrapolation, and different estimators converge at different rates. Our first determination with a protocol fixed in advance used the midpoints of the wrapping bands (Appendix~\ref{app:methods}) of 256 boxes of $48\ell$ down to 32 boxes of $384\ell$, corrected for the grid spacing, and the extrapolation $U_\infty+bL^{-3/4}$. It gave $U_{c+}=(-0.3013\pm0.0048)\sigma$, but with $\chi^2=9.0$ for two degrees of freedom: the sublevel and superlevel thresholds behind the midpoint converge at different rates, the first being nearly constant near $-0.315\sigma$ from $192\ell$ on and the second still moving by $-0.018\sigma$ per doubling of $L$ at $384\ell$, and a single correction $\propto L^{-3/4}$ does not describe their mean. Reasonable alternative estimators from the same boxes spanned $-0.301\sigma$ to $-0.316\sigma$.

We therefore determined the level with the method of Newman and Ziff~\cite{NewmanZiff2000}. For each box, a union--find pass over the grid points in order of increasing (and, for superlevel sets, decreasing) level gives the levels at which the set first wraps in each of the two directions; for each box size, the estimate of the level is the level at which the probability of wrapping in a given direction, with both directions pooled, reaches its universal value at criticality on a square torus, $R_h=0.521058$~\cite{Pinson1994,NewmanZiff2001}, and we average the four estimates from sub- and superlevel sets with 4- and 8-connectivity. Table~\ref{tab:uc} lists the results for $h=\ell/16$. For $L\le128\ell$ we also computed the first 2048, 1024, and 256 fields on grids with $h=\ell/8$ and $\ell/32$; on these common fields the level converges as $h^2$, and its extrapolation to $h\to0$ lies $(0.0011\pm0.0002)\sigma$ below the value at $h=\ell/16$, the same at the three box sizes within their errors. We apply this shift as a correction. For uncorrelated percolation the leading finite-size correction of this estimator scales as $L^{-2-1/\nu}=L^{-11/4}$~\cite{NewmanZiff2000}; we use this form as an ansatz for the correlated field and test it with the exponents 2 and $3/4$. A fit to $L\ge64\ell$, the window fixed in advance, gives $U_{c+}=(-0.3057\pm0.0009)\sigma$ with $\chi^2=0.4$ for two degrees of freedom; including $L=32\ell$ gives $(-0.3066\pm0.0008)\sigma$ with $\chi^2=4.7$ for three, and the exponents 2 and $3/4$ instead give $-0.3055\sigma$ and $-0.3044\sigma$. The statistical error, the largest shift with the exponent, and the error of the grid correction combine to $U_{c+}=(-0.3057\pm0.0015)\sigma$ for the continuum field. The sublevel and superlevel sets alone give $(-0.3059\pm0.0009)\sigma$ and $(-0.3054\pm0.0009)\sigma$: the critical levels of $U_+$ and of $-U_+$ agree, as assumed in Sec.~\ref{sec:meter}.

The dynamics uses the spline surface through the node values at $h=\ell/4$ (Appendix~\ref{app:methods}). On the same fields at $h=\ell/8$, its wrapping band lies above that of the continuum field by $(0.0008\pm0.0004)\sigma$ and $(0.0032\pm0.0012)\sigma$ for the two sets of 16 pairs of the Brownian dynamics ($256\ell$; $(0.0020\pm0.0007)\sigma$ for all 32), and by $(0.0026\pm0.0018)\sigma$ and $(0.0006\pm0.0002)\sigma$ for 16 fields of $128\ell$ and of $512\ell$; the spread between these sets ($\chi^2=5.8$ for three degrees of freedom) makes them sensitivity estimates rather than an extrapolated level of the spline surface. The spline also skews the one-point distribution (third central moment $0.0019\sigma^3$ on the 32 pairs, zero for the continuum field) and raises $\ln(Z_-/Z_+)$ by 0.00048 and 0.0023 at $\beta\sigma=1$ and 2. Together with the level shift of the 32 pairs, this makes the prediction for the spline surface lower than for the continuum field by $0.0035\pm0.0013$ and $0.0057\pm0.0026$ (Sec.~\ref{sec:speckle}). At this level the sublevel set of $U_+$ covers 41.2\% of the area, in line with the area fraction of about 41\% at which the dark regions of a speckle pattern percolate~\cite{SmithLobb1979,Weinrib1982}. Spanning thresholds with open boundaries in 16 boxes of $256\ell$ give $(-0.317\pm0.007)\sigma$.

\begin{table}[t]
\caption{Percolating level of the speckle-type field $V_+$ from the wrapping probability (Newman--Ziff method), grid spacing $h=\ell/16$, before the correction for $h\to0$.}
\label{tab:uc}
\begin{ruledtabular}
\begin{tabular}{rrc}
$L/\ell$ & boxes & $U_{c+}(L)/\sigma$ \\ \hline
32 & 8192 & $-0.3020\pm0.0019$ \\
64 & 4096 & $-0.3083\pm0.0017$ \\
128 & 2048 & $-0.3045\pm0.0013$ \\
256 & 768 & $-0.3049\pm0.0014$ \\
512 & 192 & $-0.3051\pm0.0017$ \\
\end{tabular}
\end{ruledtabular}
\end{table}

\subsection{Speckle-type pair}

The extrapolation form $\ln R=\ln R_\infty-c_R\Pe^{-\omega}$ with $\omega=6/13$ was fixed before the runs. Fitted separately with a free exponent and diagonal weights, the data give $\omega=0.39\pm0.11$ ($\beta\sigma=1$) and $0.61\pm0.09$ ($\beta\sigma=2$), with $\eta_\infty=1.022$ and 1.004. Because the same landscape pairs enter every point, the points at different $\Pe$ and the two values of $\beta\sigma$ are correlated (coefficients up to 0.7); we estimate their covariance by a jackknife over the 32 pairs. A joint fit of both $\beta\sigma$ with a common exponent, which minimizes the generalized least-squares $\chi^2$ with this covariance, gives $\omega=0.55\pm0.08$, $\eta_\infty=1.011\pm0.014$ and $1.014\pm0.015$, and $\chi^2=7.4$ for 6 degrees of freedom. Because the covariance is itself estimated from the 32 pairs, we take $p$ values from a Monte Carlo null distribution: Gaussian samples of 32 pairs, whose mean scatters around the fitted curves with this covariance, are each analyzed with their own covariance estimate. The joint fit has $p\approx0.4$. Table~\ref{tab:omega} lists the extrapolated selection efficiency for fixed exponents. The exponent $\omega=6/13$ has $p=0.85$ and 0.09 at $\beta\sigma=1$ and 2. Over the whole range of $\Pe$, $\omega=3/13$ is excluded by the data at $\beta\sigma=2$ ($p<0.001$), and $\omega=1$ is mildly disfavored ($p=0.07$ and 0.02 at $\beta\sigma=1$ and 2). Both statements rest on the points at $\Pe=10$. Without them, fits weighted with the covariance exclude none of the four exponents (the smallest $p$ is 0.05, for $\omega=1$ at $\beta\sigma=2$) and give $\eta_\infty$ between 1.00 and 1.05, and the joint fit no longer determines the exponent, $\omega=0.18\pm0.24$. The errors of $\eta_\infty$ come from a jackknife that removes one landscape pair at a time and refits the whole curve; they are 1.2--1.6 times the errors of a fit that treats the points as independent.

\begin{table}[t]
\caption{Selection efficiency of the speckle-type pair extrapolated to $\Pe\to\infty$ with the correction $\Pe^{-\omega}$, normalized by the geometric level $U_{c+}=(-0.3057\pm0.0015)\sigma$, with jackknife errors over the 32 landscape pairs. Fixed $\omega$: least squares with diagonal weights for each $\beta\sigma$; $\chi^2$ evaluated with the covariance of the points, for 4 ($\beta\sigma=1$) and 3 ($\beta\sigma=2$) degrees of freedom. Last row: joint fit of both $\beta\sigma$ with a common free exponent that minimizes the covariance $\chi^2$, which is 7.4 for 6 degrees of freedom.}
\label{tab:omega}
\begin{ruledtabular}
\begin{tabular}{ccccc}
$\omega$ & $\eta_\infty$, $\beta\sigma=1$ & $\chi^2$ & $\eta_\infty$, $\beta\sigma=2$ & $\chi^2$ \\ \hline
$3/13$ & $1.066\pm0.018$ & 3.5 & $1.102\pm0.017$ & 40.6 \\
$6/13$ & $1.012\pm0.014$ & 1.6 & $1.022\pm0.013$ & 8.1 \\
$1/2$ & $1.009\pm0.013$ & 2.2 & $1.017\pm0.013$ & 6.3 \\
1 & $0.989\pm0.012$ & 12.1 & $0.984\pm0.011$ & 13.7 \\
$0.55\pm0.08$ (joint) & $1.011\pm0.014$ & & $1.014\pm0.015$ & \\
\end{tabular}
\end{ruledtabular}
\end{table}

At $\Pe\ge10^3$ we find no dependence on run time or box size within the errors. At $\beta\sigma=2$, runs on the first set of 16 pairs with four times the standard length ($T=320$, RK4-drift scheme) give $\ln R=1.204\pm0.026$, $1.203\pm0.021$, and $1.189\pm0.016$ in successive time windows at $\Pe=10^3$, and $1.209\pm0.034$, $1.200\pm0.032$, and $1.215\pm0.030$ at $\Pe=10^4$; in the standard window they differ from the standard runs on the same 16 pairs by $-0.008\pm0.023$ ($\Pe=10^3$) and by $-0.019\pm0.021$ and $-0.008\pm0.021$ ($\Pe=10^4$, Heun and RK4-drift scheme). At $\Pe=10^4$ they lie below the 32-pair value of Table~\ref{tab:speckle} because the first set of pairs has the lower $\ln R$ there (1.229 and 1.218 in the standard runs). At $\Pe=10^4$, boxes of $128\ell$, $256\ell$, and $512\ell$ give $\ln R=0.618\pm0.023$, 0.608--0.614, and $0.631\pm0.017$ at $\beta\sigma=1$, and $1.223\pm0.053$, 1.218--1.248, and $1.234\pm0.022$ at $\beta\sigma=2$, where the ranges for $256\ell$ cover the runs with both schemes and both sets of landscapes. The two sets of 16 pairs differ in the mean percolating level of their boxes, $-0.312\sigma$ and $-0.299\sigma$ (errors 0.006 and 0.009); the levels implied by their transport at $\Pe=10^4$ (the mean over pairs of $-\ln(D[U_+]/D[U_-])/2\beta\sigma$) are $-0.305\sigma$ and $-0.304\sigma$ at $\beta\sigma=1$ and $-0.308\sigma$ and $-0.312\sigma$ at $\beta\sigma=2$, and correlate with the band of each pair with $r=0.61$--0.65.

At small $\Pe$ and strong disorder the standard run times are too short for the accuracy of Table~\ref{tab:speckle}. The repeated runs of Table~\ref{tab:etamap} last four to eight times longer. At $\beta\sigma=1$, $\ln R$ in the standard window $[20,40]$ equals that in the second half of these runs within the errors (differences of $0.000\pm0.004$, $0.001\pm0.007$, and $0.006\pm0.006$ at $\Pe=10$, 30, and 100). At $\beta\sigma=2$, $\ln R$ in the standard window $[40,80]$ is lower by $0.024\pm0.008$, $0.027\pm0.009$, and $0.011\pm0.006$ at $\Pe=6$, 20, and 60. Numerical homogenization of the 32 pairs at $\Pe=10$ and $\beta\sigma=2$ gives $\ln R=0.925\pm0.006$ ($\eta=0.756\pm0.005$), compared with $\ln R=0.892\pm0.013$ in Table~\ref{tab:speckle} (paired difference $-0.033\pm0.013$). We keep the values of Table~\ref{tab:speckle}, on which the fits fixed in advance rest. The bias hardly affects the extrapolation: with $\ln R$ raised by 0.033 at $\Pe=10$ and by 0.011 at $\Pe=10^2$, the joint fit gives $\omega=0.56$ and $\eta_\infty=1.011$ and 1.014, and $\omega=3/13$ remains excluded at $\beta\sigma=2$ ($\chi^2=37$ for 3 degrees of freedom). 

At $\Pe\ge10^3$ the bias is smaller than the statistical errors. Over the 16 Heun runs with $\beta\sigma=1$--3 behind Tables~\ref{tab:speckle} and \ref{tab:eta12}, $\ln R$ in the window $[T/4,T/2]$ differs from that in $[T/2,T]$ by $-0.006\pm0.005$ on average, and by $-0.013\pm0.009$ for the six runs at $\beta\sigma=2$. Both windows can contain part of the relaxation, however: at $\beta\sigma=3$ (five runs with $\Pe\ge900$), $\ln R$ in $[T/8,T/4]$ is lower than in $[T/2,T]$ by $0.054\pm0.010$, because $D[U_-]$ is still 5\% higher. Fits of $D=D_\infty+A/t$ to the mean-squared displacements over $[T/8,T]$ of 24 runs with $\Pe\ge900$ give a remaining bias of $\eta$ of $0.000\pm0.006$, $+0.002\pm0.007$, $-0.003\pm0.003$, and $-0.012\pm0.003$ at $\beta\sigma=1$, 1.5, 2, and 3; with exponents of 0.8 or 1.5 instead of 1 the last value becomes $-0.017$ or $-0.005$. The statistical error of $\eta$ is 0.015--0.03.

In the Gaussian landscapes $D$ relaxes slowly at the strongest disorder: at $\beta\sigma=2.5$ and $\kappa=1.2$ it still decreases by 7\% between the windows $[T/4,T/2]$ and $[T/2,T]$ of a run of $T=640$. Without particle noise (Appendix~\ref{app:methods}; here three landscapes of $128\ell$), $D$ in the window $[T/2,T]$ exceeds its long-time value by 7\%, 4\%, 2\%, and 2\% at the four points of Sec.~\ref{sec:layer} closest to the duality bound, $(\beta\sigma,\kappa)=(2.5,1.2)$, $(2.5,4)$, $(2,1.5)$, and $(1.5,0.67)$, where numerical homogenization (linear finite elements, 12 independent boxes of $48\ell$, extrapolated in the grid spacing) gives long-time ratios to the bound of $0.989\pm0.004$, $0.957\pm0.006$, $0.962\pm0.004$, and $0.967\pm0.002$. The points $(2.5,40)$ and $(2.5,120)$ of Fig.~\ref{fig:gauss}(b), with $T=80$, are too high by about 5\% and 3\%, so that the approach from below is slightly slower than drawn.

\subsection{Statistically matched disorder}

Table~\ref{tab:matchedL} lists the selection efficiency of ensemble~1 for all box sizes. At fixed $\Pe$ the box sizes agree within the errors. The extrapolation $\eta_\infty-c_\eta\Pe^{-\omega}$ of the original 256-period data (16 landscapes at each $\Pe$) gives $\eta_\infty=0.949\pm0.039$, $1.023\pm0.059$, and $1.035\pm0.062$ for $\omega=1$, $1/2$, and $6/13$, all with $\chi^2<0.4$; three values of $\Pe$ cannot distinguish these exponents. In smaller boxes the same fit overshoots: $\eta_\infty=1.067\pm0.033$ in 64-period boxes, $2.0$ standard errors above one, with $\chi^2=3.4$ for one degree of freedom, and $1.015\pm0.040$ in 128-period boxes (errors from a jackknife over landscapes that refits the whole curve, as for the 256-period boxes; the 64- and 128-period fits are unweighted, which changes $\eta_\infty$ by at most 0.001); an extrapolation from $\Pe=10^3$ and $3\times10^3$ alone gives $1.164\pm0.061$ in 64-period boxes. Either the points at $\Pe\le3\times10^3$ in small boxes are slightly high, or the approach to the limit is not $\propto\Pe^{-1/2}$ there. We therefore quote extrapolations only for the largest boxes.

\begin{table}[t]
\caption{Selection efficiency $\eta$ of matched ensemble~1 at $\beta\sigma=0.5$, from $\ln R=\ln(\langle D[U]\rangle/\langle D[-U]\rangle)$, 16 landscapes per entry (32 for the combined 256-period entry at $\Pe=10^4$). Errors are jackknife estimates over landscapes.}
\label{tab:matchedL}
\begin{ruledtabular}
\begin{tabular}{cccc}
periods & $\Pe=10^3$ & $3\times10^3$ & $10^4$ \\ \hline
64 & $0.776\pm0.024$ & $0.940\pm0.022$ & $0.959\pm0.023$ \\
128 & $0.759\pm0.041$ & $0.882\pm0.037$ & $0.928\pm0.038$ \\
256 & $0.769\pm0.034$ & $0.870\pm0.041$ & $0.935\pm0.030$ \\
\end{tabular}
\end{ruledtabular}
\end{table}

Independent runs on the same landscapes measure the noise of the Brownian dynamics directly. At the nine small-$\Pe$ points of the speckle-type pair, the scatter of $\ln R$ between 16 runs equals the single-run jackknife error (Appendix~\ref{app:methods}). Ten further groups of runs on the same landscapes, with new noise, the other integrator, or longer runs, give twelve independent contrasts (two groups contain three runs), consistent with the jackknife errors: for a group of $n$ landscapes and $p$ contrasts, Hotelling's $T^2$ with the jackknife covariance of the paired differences has the mean $p(n-1)/(n-p-2)$ under correct errors; for $n=4$ to 16 these means sum to 17.3 (seven groups have $n=16$, two $n=8$, and one $n=4$; $p=2$ in one group with $n=16$ and one with $n=8$), and the data give 15.0. The largest differences come from ensemble~2 at $\Pe=10^3$ in 128-period boxes, where three runs on the same eight landscapes gave $\eta=0.741$, 0.894, and 0.820, with pairwise differences of 1.3--2.2 paired errors. A common error of a whole run is thus not detected in these repetitions: if every run added an independent shift of standard deviation $\tau$ to $\ln R$, the best estimate would be $\tau=0$, with $\tau<0.021$ at 95\% from a Monte Carlo of the null distribution.

The 19 groups of eight runs behind Table~\ref{tab:etamap} give a tighter limit, $\tau<0.008$ [$p=0.71$ for the scatter between the runs, tested in each group against the interaction of run and landscape pair ($F$ statistic with 7 and 105 degrees of freedom)]. The first runs of all 28 points with $\Pe\le100$, compared with numerical homogenization at the nine small-$\Pe$ points and with the means of the repetitions at the other 19, scatter somewhat more than their errors allow, $\chi^2=59$ against an expected 32 ($p=0.012$; with the same null distribution, $\tau=0.013$, 0.004--0.022 at 95\%); most of the excess comes from the nine small-$\Pe$ points (Appendix~\ref{app:methods}). As a sensitivity bound, $\tau=0.021$ would raise the error of the matched $\eta(10^4)$ from 0.030 to 0.032, because that value combines two sets of 16 landscapes, computed in four and eight separate runs, with inverse-variance weights, and the errors of $\ln R(10^4)$ of the speckle-type pair, which rest on two runs, from 0.013 and 0.018 to 0.020 and 0.023.

In ensemble~2 at $\Pe=10^3$--$10^4$, the single-run noise of the $\ln R$ of one landscape is about 0.06, and the spread between landscapes net of this noise about 0.045, so about 60\% of the per-landscape variance comes from the finite number of particles. An apparent finite-size drop of ensemble~2 in 256-period boxes at $\Pe=3\times10^3$, $\eta=0.797\pm0.036$, was not reproduced by a repetition on the same landscapes ($0.903\pm0.047$) or on eight new ones ($0.969\pm0.060$); the pooled value, decided after the repetition, averages the original run and its repetition per landscape on the first eight landscapes and adds the eight new ones; it is $0.909\pm0.035$. The value of $\eta$ from the standard fitting window $[T/2,T]$ differs from that of the earlier window $[T/4,T/2]$ by $+0.005\pm0.013$ on average over 20 runs, and runs three and four times longer than the standard ones change it between an early and a late window by $-0.012\pm0.061$ and $+0.018\pm0.091$.

\subsection{Numerical homogenization of the weight}

For the concentration tests of Secs.~\ref{sec:meter} and \ref{sec:matched}, the results do not change with the grid: the $24\ell$ boxes at $\Pe=300$ on grids of 1125 and 1575 points per side, and the 8-period matched boxes at $\Pe=100$ on grids of 1575 and 2187 points, agree to five digits. The 18 matched boxes of 32 periods at $\Pe=100$ were solved separately, with linear finite elements and a sparse LU factorization on 16 and 24 cells per period, and extrapolated to zero cell size with an error proportional to its square; in one box, the extrapolations from 16 and 20 and from 20 and 26 cells agree within 0.004. The one-period cell problems of Sec.~\ref{sec:matched} with all saddles lowered or raised were solved with finite volumes. The $48\ell$ boxes use 18, 33, and 46 grid points per $\ell$ at $\Pe=30$, 100, and 300. The mass of negative $W$, which a resolved solution does not have, stays below $10^{-4}$ at $\Pe\le100$; at $\Pe=300$ it reaches $2\times10^{-3}$ ($48\ell$) and $5\times10^{-3}$ ($24\ell$, 47 points per $\ell$), and refining the $24\ell$ grid to 65 points per $\ell$ reduces it to $3\times10^{-5}$ without changing the $W$-mean level.

\section{Tests with criteria fixed in advance}\label{app:tests}

Before each set of runs we wrote down the predictions, the criteria for passing, and, for the later sets, the analysis scripts, and recorded the MD5 checksums of these files with the time in a log; files, checksums, and log are part of the data repository. The checksums allow one to verify that a file was not changed afterward; that it was written before the runs rests on the log. For publication, paths and remarks about the course of the work were removed from some files; the predictions and criteria are unchanged, but the recorded checksums of these files belong to the unedited versions. According to the log, two analysis scripts were corrected for programming errors after their data existed, without a change of method. Table~\ref{tab:tests} lists the tests on which the claims of this paper rest, including those that failed. The extrapolation forms were among the choices fixed before the runs: $\Pe^{-6/13}$ for the speckle-type pair, $\Pe^{-1/2}$ for the matched ensembles, and the exponents $10/(10+3\mu)$ for the flat levels. The main analyses that were not foreseen are the grouping of the matched boxes by their own level in Sec.~\ref{sec:matched}; the jackknife over landscape pairs that refits the whole curve, introduced after the first transport test of the speckle-type pair and fixed in advance for the second; the extrapolation in grid size of the $\kappa=0$ solutions; the per-pair correlations, the joint fit of the speckle-type pair, and its fits without the points at $\Pe=10$ in Appendix~\ref{app:finite}; the pooling of the two runs of ensemble~2 in 256-period boxes (Appendix~\ref{app:finite}); the weight test in matched boxes of 32 periods and the comparison of saddle shapes (Sec.~\ref{sec:matched}); and the check of the nine small-$\Pe$ points by numerical homogenization at finite $\kappa$, whose criteria were fixed before those solutions were computed but after the Brownian dynamics was known. The comparison of the speckle-type runs with numerical homogenization of the same landscapes at $(\beta\sigma,\kappa)=(3,1)$ and $(2,5)$, and that of their time windows (Appendices~\ref{app:methods} and \ref{app:finite}), were made after the repetitions had failed the test at $(3,1)$ in Table~\ref{tab:tests}. The expected values of these solutions, $\eta=0.63$--0.65 at $(3,1)$ and $\ln R=0.917\pm0.015$ at $(2,5)$, and the decision to leave Table~\ref{tab:speckle} and its fits unchanged were written down beforehand, except that a solver test on one landscape at $(3,1)$ had been run; both expectations were met. The calculation without particle noise in Appendix~\ref{app:methods} was added last.

Two of the tests in Tables~\ref{tab:tests} and \ref{tab:tests2} changed how we state the results. The first test of the level of the speckle-type pair failed at $\beta\sigma=2$. We determined the level again with a better estimator; the second test used the same transport data, and its estimator, error model, and window were fixed after the result of the first test was known but before the new geometric data existed. It passed with that error model and failed with uncorrelated errors. Section~\ref{sec:speckle} therefore states the agreement through the direct measurement at $\Pe=10^4$ and gives the extrapolation only as a range. The exponent of the flat level with $\mu=3$ over the highest decade lies 2.8 statistical standard errors below the prediction, within the combined error once the systematic error of Sec.~\ref{sec:flat} is included; Sec.~\ref{sec:flat} calls the measured exponents effective exponents.

\begin{table*}[!htbp]
\caption{Tests with criteria fixed before the runs. SE: standard error; $z$: difference in units of the combined SE.}
\label{tab:tests}
\begin{ruledtabular}
\begin{tabular}{p{0.22\textwidth}p{0.38\textwidth}p{0.33\textwidth}}
Test & Criterion & Outcome \\ \hline
\multicolumn{3}{l}{\textit{Weight}} \\
Concentration, $12\ell$ boxes, $\Pe=100$ & $W$-mean level within $0.02\sigma$ of the mean level of the boxes; per-box $r\ge0.9$, slope $\ge0.8$; width in $[0.40,0.55]$ & $0.004\sigma$; $r=0.98$, slope 0.92; width 0.43: passed \\
Concentration, $24\ell$ and $48\ell$, $\Pe\le300$ & concentration continues; width exponent closer to $-3/13$ than at $12\ell$ & speckle-type field: passed; matched ensemble: concentration slower, claim restricted \\[2pt]
\multicolumn{3}{l}{\textit{Speckle-type pair}} \\
Prediction for $\Pe=10^4$ & extrapolation from $\Pe\le4\times10^3$ within 2 SE & $z=-0.30$, $+0.15$: passed \\
First transport test & $|\ln R_\infty+2\beta U_{c+}|\le2$ SE, level from the midpoints of wrapping bands, $(-0.3013\pm0.0048)\sigma$ & $z=+1.29$ ($\beta\sigma=1$): passed; $+2.01$ ($\beta\sigma=2$): failed \\
Level, Newman--Ziff & $U_{c+}\in[-0.315,-0.298]\sigma$, error $\le0.003\sigma$ & $(-0.3060\pm0.0012)\sigma$: passed; $(-0.3057\pm0.0015)\sigma$ after the grid correction was recomputed on common fields (Appendix~\ref{app:finite}) \\
Second transport test (same transport data; estimator and error model fixed after the first result was known) & as above, with the new level and errors from the pair jackknife; uncorrelated errors reported alongside & $z=+0.62$, $+1.56$: passed; uncorrelated: $+0.79$, $+2.36$. Recomputed with the RK4-drift point at $\Pe=3\times10^4$ on all 32 pairs: $+0.79$, $+1.57$ (uncorrelated: $+1.03$, $+2.33$) with the same level, $-0.3060\sigma$; $+0.85$, $+1.61$ ($+1.09$, $+2.32$) with the revised one, $-0.3057\sigma$ (the changes at $\beta\sigma=2$ come from rounded inputs of the original evaluation) \\
Second set of 16 pairs at $\Pe=3\times10^4$, $\beta\sigma=1$ & expected $\ln R=0.615\pm0.025$, within 2 SE of the first set; all 32 pairs in $[0.60,0.635]$ & $0.614\pm0.017$, compared with $0.631\pm0.018$ ($z=-0.7$); all pairs $0.622\pm0.012$: as expected \\
Selection efficiency, $\Pe=4\times10^3$ & $\eta\in[0.90,1.02]$ ($\beta\sigma=0.25$, 0.5, 1.5), $[0.80,1.00]$ ($\beta\sigma=3$); $\eta(0.25)\ge0.9$ with $\eta(\kappa=0)\approx0.01$ & passed \\
Brownian dynamics against numerical homogenization, $\kappa=0$ & difference within 2 SE on the same landscapes & $\beta\sigma=1$: $-1.6$, passed; $\beta\sigma=2$: $+2.35$ against the 1029-point value, failed; $+1.9$ after the grid extrapolation; repetition $-0.2$ \\
Time windows and duality product, $\beta\sigma=2$, $\Pe=10^3$ and $10^4$ & no drift beyond 2 SE; identity within 2 SE & passed \\
Box size, $128\ell$ and $512\ell$ & agreement with $256\ell$ & passed \\
Nine small-$\Pe$ points, check by numerical homogenization (post hoc; criteria fixed before these solutions) & $\ln R>0$ at all 9 points; within 30\% of Eq.~\eqref{eq:cubic} at $\Pe\le0.75$; Brownian dynamics deviates by $>2$ SE at $(0.25,3)$ and $(0.5,1)$ only & first two met; third not met: deviations at $(0.25,3)$ and $(0.5,1)$ ($-3.1$, $-3.6$) and also at $(0.25,10)$ ($+2.4$) \\
Nine small-$\Pe$ points, repetitions & rules fixed in advance for agreement of the pooled repetitions with numerical homogenization at all nine points (no bias), persistence in all sets (bias), or disappearance with half the time step (time-step error) & all sets agree within 1.7 pooled errors: no bias; the deviations of the first run ($\chi^2=31.5$ for nine points) are not reproduced \\
Repetition of the 19 single runs of Table~\ref{tab:etamap} at $\Pe\le100$ & first runs consistent with the means of eight repetitions ($p\ge0.01$); these within 2 SE of numerical homogenization: of the same pairs at $(\beta\sigma,\kappa)=(0.5,30)$, and of independent boxes (200 of $48\ell$ and 30 of $96\ell$), adjusted to the same pairs by regression on two or three points at $\beta\sigma\le1$, at $(3,1)$ and $(3,3)$ ($\eta=0.638\pm0.003$ and $0.768\pm0.003$) & $p=0.21$, and $+0.3$ at $(0.5,30)$: passed; $(3,3)$: $-1.5$, passed; $(3,1)$: $-2.6$, failed because the runs are too short (Appendix~\ref{app:methods}); with the first runs the range of $\eta$ for $\kappa\ge30$ would have been 0.90--1.00 instead of 0.86--1.00 \\
\end{tabular}
\end{ruledtabular}
\end{table*}

\begin{table*}[!htbp]
\caption{Tests with criteria fixed before the runs, continued from Table~\ref{tab:tests}.}
\label{tab:tests2}
\begin{ruledtabular}
\begin{tabular}{p{0.22\textwidth}p{0.38\textwidth}p{0.33\textwidth}}
Test & Criterion & Outcome \\ \hline
\multicolumn{3}{l}{\textit{Matched disorder}} \\
Ordinary particles & $|\ln R|<0.05$ at $\beta\sigma=0.5$ for every ensemble and box size & passed (largest $+0.0497\pm0.032$, on the first 8 landscapes of ensemble~1 in 256-period boxes) \\
Ordinary particles, $\beta\sigma=3$ and 4 (numerical homogenization, 64 periods) & expected $\eta\in[0,0.06]$ and $[0.01,0.12]$; grid differences below $\max(0.003,0.1|\ln R|)$ & $0.006\pm0.002$ and $0.021\pm0.003$; grid differences $<10^{-5}$: as expected \\
The same, 128 periods & expected $\eta\in[-0.005,0.02]$ and $[0.005,0.04]$, $\ln R$ within 2 SE of 64 periods; grid differences as above; duality within $10^{-8}$ & $0.006\pm0.001$ and $0.022\pm0.001$ ($z=-0.4$, $-0.2$); grid differences $<10^{-7}$, duality within $10^{-12}$: as expected \\
Ensemble~1, 256 periods & $\eta(3\times10^3)\ge0.80$ and within 2 SE of 64 periods; $\eta(10^4)>\eta(3\times10^3)$ paired, $\eta(10^4)\ge0.85$; $\eta_\infty\in[0.90,1.10]$ & $0.870$, $-1.5$; $+0.075\pm0.055$, 0.946; $1.023\pm0.059$: passed \\
Repetition at $\Pe=10^4$ & new landscapes within 2 SE & $z=-0.33$: passed \\
Small boxes & $\eta(10^4)$ independent of box size; $\eta_\infty$ (64 periods) within 2 SE of 1 & passed; $1.067\pm0.033$ ($+2.02$): failed \\
Ensemble~2, finite size & $\eta$ at 256 periods more than 2 SE below that at 64 periods (finite-size effect) or not (none) & drop of 3.1 SE, not reproduced by repetition (0.8 SE): noise; pooled value of Sec.~\ref{sec:matched} decided after the repetition \\
Longer runs & early and late windows within 2 SE & passed (the errors exclude drifts larger than 0.12--0.18 in $\eta$) \\[2pt]
\multicolumn{3}{l}{\textit{Reversal}} \\
Two families & $\ln R<0$ at $\kappa=2$, $>0$ at $\kappa=60$, each $\ge2$ SE, numerical homogenization and Brownian dynamics & two-scale: passed; deep-trap: failed (16 and 32 landscapes) \\
Control family & $\ln R>0$ for all $\kappa>0$ & passed \\
Brownian dynamics against numerical homogenization & within $\max(2\,{\rm SE},0.01)$ & 18 of 18: passed \\[2pt]
\multicolumn{3}{l}{\textit{Flat levels}} \\
Exponents, $\Pe=10^2$--$10^4$ & $\theta=0.625\pm0.04$, $0.53\pm0.05$, $0.40\pm0.05$; $\lambda$ within $\pm0.03$; slope $-10/3\pm0.25$ & passed \\
Highest decade, 64 landscapes & within 2 SE of $10/(10+3\mu)$ & $\mu=2$: $+1.6$, $\mu=5$: $-1.9$, passed; $\mu=3$: $-2.8$, failed \\
Grid, box, and time step at $\Pe=10^5$ & changes within 2 SE & passed \\
Crossover for a residual slope & ratio $3^{19/6}\approx32$ within a factor 3 & passed: 11.8 for the crossover defined by $F(\varepsilon)/F(0)=1.5$, at the edge of the allowed range, and 22--29 for 2.0, 2.5, and 3.0 \\[2pt]
\multicolumn{3}{l}{\textit{Integrator and Hall drift}} \\
Integrator choice & points with $\kappa\ge3\times10^4$ use the RK4-drift scheme & applied (Table~\ref{tab:speckle}; for passive tracers, $\kappa\sigma=\Pe\ge3\times10^4$: the flat levels) \\
Integrators at $\Pe=10^4$ & rerun everything at $\Pe\ge10^3$ if any of the four paired ratios $D_{\rm Heun}/D_{\rm RK4}$ (flat levels $\mu=2$, 3, 5; Gaussian passive tracer) differs from one by more than 2\% or by more than 3 SE & not triggered (largest 1.9\%, $\mu=2$) \\
Smaller forces, $\kappa=300$, $10^3$ & drift per unit force at $f=6.25\times10^{-4}$ and $1.25\times10^{-3}\,k_BT/\ell$ equal to that at $f=0.0025\,k_BT/\ell$ within 2 SE & passed \\
\end{tabular}
\end{ruledtabular}
\end{table*}

\section{Further landscapes}\label{app:other}

\subsection{Skewed monotone transforms}

The landscape $U=\sigma[G+c(\sqrt{1+G^2}-1)]$ with $|c|<1$ is a monotone function of $G$, so its percolating level is $U_c=0$, the median, and its slope there is $\sigma$. For $c=\pm0.6$ and $\beta\sigma=1$, $Z_+=1.20$ and 2.59, the mean is $\pm0.21\sigma$, and the variance $1.06\sigma^2$. Table~\ref{tab:skew} compares the diffusivity with three predictions: Eq.~\eqref{eq:layer} with $U_c=0$ and the passive dispersion $F$ measured on Gaussian landscapes; the prediction for a Gaussian landscape of the same variance; and a Boltzmann factor taken at the mean level. The ratio to Eq.~\eqref{eq:layer} rises toward one with $\Pe$, reaching 0.999 and 0.993 at $\Pe=3\times10^3$, whereas the other two predictions miss by 20\%--39\% at the same $\Pe$, in opposite directions for the two signs of $c$. At $\kappa=0$ no exact result exists for these landscapes, and Eq.~\eqref{eq:layer} is claimed only for $\Pe\gg1$.

\begin{table}[!htbp]
\caption{Skewed landscapes at $\beta\sigma=1$: diffusivity divided by three predictions, Eq.~\eqref{eq:layer} with $U_c=0$ (``layer''), a Gaussian landscape of equal variance (``Gauss''), and a Boltzmann factor at the mean level (``mean''). Statistical errors are about 1\%.}
\label{tab:skew}
\begin{ruledtabular}
\begin{tabular}{rrcccc}
$c$ & $\Pe$ & $D/D_s$ & layer & Gauss & mean \\ \hline
$+0.6$ & 30 & $12.17\pm0.14$ & 0.941 & 1.304 & 1.166 \\
$+0.6$ & 300 & $72.2\pm0.8$ & 0.978 & 1.352 & 1.208 \\
$+0.6$ & 3000 & $437\pm4$ & 0.999 & 1.385 & 1.238 \\
$-0.6$ & 30 & $5.32\pm0.07$ & 0.887 & 0.570 & 0.718 \\
$-0.6$ & 300 & $32.7\pm0.4$ & 0.956 & 0.612 & 0.773 \\
$-0.6$ & 3000 & $201.6\pm3.3$ & 0.993 & 0.639 & 0.801 \\
\end{tabular}
\end{ruledtabular}
\end{table}

\subsection{Plateaus with traps}

Pinning landscapes reconstructed for micrometer skyrmions consist of deep traps on a plateau~\cite{Frohlich2026}. We simulated $U=\sigma_bG-\sum_iU_0e^{-|\bm r-\bm r_i|^2/2w_t^2}$ with $w_t=\ell$ and a density of $0.015/\ell^2$, with and without a smooth Gaussian background $\sigma_b$. On a flat plateau ($\sigma_b=0$) Brownian dynamics on 64 landscapes shows that the odd coupling raises $D$ only slowly, by 3.6\%, 2.0\%, and 1.8\% at $\kappa=1$ and by 10.7\%, 9.4\%, and 8.5\% at $\kappa=3$ for wells $3$, 6, and $9\,k_BT$ deep, placed so that they do not overlap; at $\beta U_0=6$ the gain reaches 1.29, 1.67, and 2.30 at $\kappa=10$, 30, and 100. This is the deep-trap limit of Sec.~\ref{sec:traps}, $D(\kappa)/D(0)=1$, with corrections from the soft edges of the wells. In a single circular well the odd drift is azimuthal and leaves the radial motion unchanged, so neither capture nor escape depends on $\kappa$. A weak background restores a finite slope at the percolating level, and with it the generic class: at $\beta U_0=6$ and $\kappa=3$ the gain is 29\% for $\beta\sigma_b=0.25$ and 59\% for $\beta\sigma_b=0.5$, and for Poisson-distributed wells $3\,k_BT$ deep with $\beta\sigma_b=0.5$ the gain reaches a factor of 52 at $\kappa=300$. In all these landscapes, Eq.~\eqref{eq:layer} with the measured $U_c$ and the passive dispersion measured on the same landscapes gives $D$ within 3\%--5\% for $\kappa\ge30$.

\subsection{Unshaped speckle}

For speckle potentials without the transform of Eq.~\eqref{eq:speckle}, $U_\pm=\pm\alpha_sI$ with $I$ exponentially distributed, attracted and repelled particles no longer share their one-point distribution: $Z_+=\langle e^{-\beta U}\rangle$ is $1/(1+\beta\alpha_s\langle I\rangle)$ for repelled and $1/(1-\beta\alpha_s\langle I\rangle)$ for attracted particles, the latter divergent for $\beta\alpha_s\langle I\rangle\ge1$. With the percolating intensity $I_c\approx0.53\langle I\rangle$ for both, Eq.~\eqref{eq:Rlimit} predicts a ratio of 1.77 at $\beta\alpha_s\langle I\rangle=0.5$, and a Boltzmann factor at the median intensity predicts 1.50. The two rules then differ by 18\%, compared with a factor of 3.4 for the shaped pair at $\beta\sigma=2$, so a discriminating experiment needs intensity shaping.

\subsection{Crossover from a flat level}

For $f=(1+\varepsilon)G-\tanh G$, which has the slope $\varepsilon$ at the percolating level, the ratio $F(\Pe,\varepsilon)/F(\Pe,0)$ for $\varepsilon=0.1$ and 0.3 collapses onto one curve of $y=\Pe\,\varepsilon^{19/6}$ within 2\%--7\% for $y\gtrsim0.7$, as the crossover of Sec.~\ref{sec:flatth} predicts; for $\varepsilon=0.03$ the runs reach only $y=0.15$.

\subsection{Families for the reversal test}

The two-scale family is $V=\mathcal S\{\mathcal S[V_+]+0.7\,\mathcal S[-G_s-0.6(G_s^2-1)]\}$, and the deep-trap family $V=\mathcal S\{\mathcal S[V_+]+0.65\,\mathcal S[-\exp(G_s)]\}$, where $\mathcal S[\cdot]$ standardizes a field to zero mean and unit variance over the box, $V_+$ is the speckle-type field of Eq.~\eqref{eq:speckle}, and $G_s$ is a Gaussian field with correlation length $\ell/3$. The control family maps the deep-trap field onto a uniform one-point distribution by its area quantiles, which reverses the sign of $B_3$ while keeping the level sets. In boxes of $16\ell$, $B_3=-0.14$ and $U_{c+}=-0.09\sigma$ for the two-scale family, $B_3=-0.33$ and $U_{c+}=-0.24\sigma$ for the deep-trap family, and $B_3=+0.07$ and $U_{c+}=-0.17\sigma$ for the control. In our screen, monotone transforms of Gaussian and speckle fields and fields with raised saddles had $B_3$ and $U_{c+}$ of opposite sign, with one exception, the logarithm of a speckle intensity (regularized at the dark points), which has the same signs ($B_3=-0.26$, $U_{c+}=-0.08\sigma$ in boxes of $16\ell$) and which we did not examine further.

\section{Summary of results and data tables}\label{app:tables}

Table~\ref{tab:known} lists the results of this work and their relation to earlier ones. Table~\ref{tab:etamap} lists the selection efficiency of the speckle-type pair on the full grid of Fig.~\ref{fig:eta}(b), including $\beta\sigma=1.5$, Table~\ref{tab:eta12} the values at fixed $\Pe$ shown in Fig.~\ref{fig:eta}(a), and Table~\ref{tab:runs} summarizes the Brownian-dynamics simulation sets. The data repository contains the record of every run, with its parameters and seeds, and the results behind all figures and tables.

\begin{table*}[!htbp]
\caption{What is known and what is new in this work. ``Known'' results are used and cited; ``new'' results are derived or measured here; a ``corollary'' follows directly from known results.}
\label{tab:known}
\begin{ruledtabular}
\begin{tabular}{p{0.42\textwidth}p{0.11\textwidth}p{0.41\textwidth}}
Result & Status & Basis, and relation to earlier work \\ \hline
Fokker--Planck equation equals charge conservation in a Hall conductor with local tensor $\propto e^{-\beta U}(\one+\kappa\J)$, the conductor of carriers thermally activated above a quantum Hall plateau & known & $\kappa=0$: Refs.~\cite{Dykhne1971,DeanDrummondHorgan2007}; Hall conductor: Refs.~\cite{SimonHalperin1994,FoglerShklovskii1995,PolyakovShklovskii1995} (Sec.~\ref{sec:model}) \\
At large P\'eclet number, transport through a stochastic layer around the percolating contour; dispersion $\propto\Pe^{10/13}$ & known & Refs.~\cite{DreizinDykhne1973,Isichenko1989,Gruzinov1990,Isichenko1992,Floser2011,Floser2013}; confirmed here for Gaussian landscapes (Sec.~\ref{sec:gauss}) \\
Duality of two-dimensional conductors, with and without a Hall component; positive Jacobian of harmonic coordinates; Hall conductivity as an average over the Jacobian weight at any field, Eq.~\eqref{eq:exactH}; determinant of the effective tensor as the average of the local determinant over that weight, of which Eq.~\eqref{eq:exactdet} is a special case & known & Refs.~\cite{Keller1964,Dykhne1971,Mendelson1975,Dykhne1970Hall,Milton1988,Milton2002,BaumanMariniNesi2001,AlessandriniNesi2009,Bergman1983,BrianeManceauMilton2008,BrianeMilton2010,BrianeMilton2011} (Sec.~\ref{sec:known}) \\
Activated transport selects the percolating level (critical path) & known & Refs.~\cite{AHL1971,PolyakovShklovskii1995} \\[2pt]
Mirror ratio as an average over the Jacobian weight, $R=(Z_-/Z_+)\det\Sig^*/[D_s^2(1+\kappa^2)]=(Z_-/Z_+)\langle e^{-2\beta U}\rangle_W$, Eq.~\eqref{eq:exactR}; relation between the weights of a landscape and its mirror image & new, corollary & Eq.~\eqref{eq:exactdet}, duality, and Onsager relation (Sec.~\ref{sec:identities}, Appendix~\ref{app:proofs}) \\
Cubic law of $\ln R$, Eq.~\eqref{eq:cubic}: at $\kappa=0$ from the third-order term of the weak-contrast expansion; the factor $1+\kappa^2$ and the cancellation of the one-point skewness & known at $\kappa=0$; new & $\kappa=0$: Refs.~\cite{Brown1955,Milton2002} with the duality; Sec.~\ref{sec:cubic}, Appendix~\ref{app:proofs} \\
Passive-limit mean and width identities, Eqs.~\eqref{eq:m1} and \eqref{eq:width} & new, corollary & Eqs.~\eqref{eq:exactH} and \eqref{eq:exactdet} in the passive limit (Sec.~\ref{sec:passive}) \\
Limits of $R$ and $\Sigma_H$ at large $\Pe$ and fixed $\beta\sigma$, Eq.~\eqref{eq:Rlimit} & corollary & Stochastic-layer law; equal critical levels of sub- and superlevel sets, assumed (a theorem for ensemble~1) (Sec.~\ref{sec:meter}) \\
Concentration of the weight on the percolating level as $\Pe$ grows at fixed $\beta\sigma$ & corollary & Stochastic-layer law (Sec.~\ref{sec:meter}) \\
The same in the passive limit, $\beta\sigma\to0$ first, for bounded landscapes & new, corollary; resolved numerically here & Stochastic-layer law for an auxiliary landscape with the same contours (Appendix~\ref{app:proofs}); speckle-type field, numerical homogenization in boxes of $12\ell$--$48\ell$ up to $\Pe=300$ (Sec.~\ref{sec:meter}) \\
Smooth disorder with identical one-, two-, and three-point statistics but opposite connectivity, and the comparison of ordinary and odd transport on it & new & Connectivity of the discrete analogue: Ref.~\cite{GaretMarchandMarcovici2018}; low-order statistics and connectivity: Refs.~\cite{BenjaminiGGPeled2012,Zhang2026,Goel2026} (Sec.~\ref{sec:matched}) \\
Change of sign of $\ln R$ with $\kappa$ when its limits at $\kappa=0$ and at large $\Pe$ differ in sign; an example & new, corollary; numerical & Eqs.~\eqref{eq:cubic} and \eqref{eq:Rlimit} (Sec.~\ref{sec:reversal}) \\
Flat percolating levels: $\theta=10/(10+3\mu)$, $\lambda=3/(10+3\mu)$, and $F\propto\Delta G^{-10/3}$ for every $\mu$ & new, scaling prediction & Scaling argument; effective exponents for $\mu=2$, 3, 5 support it (Sec.~\ref{sec:flat}) \\
Level-resolved transport & method & An additive estimator of the mean-squared displacement by level (Sec.~\ref{sec:levels}) \\
Equal Hall angles of mirror pairs at weak drive & new, corollary & Eq.~\eqref{eq:mirror} and the Onsager relation (Sec.~\ref{sec:hallmirror}) \\
$\cos\theta_H=[D(\kappa)/D(0)]\cos\theta_0$ for statistically symmetric landscapes; $\Sig^*=\Sigma_0\one+D_s\kappa\J$ for ideal traps & known in conductor form; derived and tested here & Refs.~\cite{FoglerShklovskii1995,SimonHalperin1994}; traps: Refs.~\cite{StroudBergman1984,Balagurov1982} (Secs.~\ref{sec:hallsym}, \ref{sec:traps}) \\
\end{tabular}
\end{ruledtabular}
\end{table*}

\begin{table*}[tp]

\caption{Selection efficiency $\eta=-\ln R/2\beta\sigma u_c$ of the speckle-type pair, $u_c=-0.3057$, with $\ln R=\ln(\langle D[U_+]\rangle/\langle D[U_-]\rangle)$. Brownian dynamics on 16 landscape pairs, with jackknife errors over pairs in units of the last digit: means of 18 repeated runs for $\kappa\le10$ and $\beta\sigma\le1$, means of eight for the other points with $\Pe\le100$, single runs elsewhere (Appendix~\ref{app:methods}). The errors do not include the 0.5\% uncertainty of $u_c$. In brackets, numerical homogenization of the same 16 pairs; at $\beta\sigma=3$ and $\kappa\le30$ the runs end before the long-time limit is reached, which lowers $\eta$ by 0.02--0.03 at $\kappa\le3$ and by about 0.01 at $\kappa=10$ and 30. $\kappa=0$: ordinary particles, numerical homogenization of 32 pairs, which include the 16 (Appendix~\ref{app:methods}).}
\label{tab:etamap}
\begin{ruledtabular}
\begin{tabular}{cccccccccc}
$\beta\sigma$ & $\kappa=0$ & 1 & 3 & 10 & 30 & 100 & 300 & 1000 & 3000 \\ \hline
0.25 & 0.010 & $0.03(2)$ [0.019] & $0.07(2)$ [0.078] & $0.36(2)$ [0.348] & $0.75(3)$ & $0.94(3)$ & $0.93(4)$ & $0.86(12)$ & $0.91(11)$ \\
0.5 & 0.037 & $0.07(1)$ [0.067] & $0.22(1)$ [0.212] & $0.600(9)$ [0.598] & $0.86(2)$ [0.851] & $0.95(2)$ & $0.90(5)$ & $0.94(4)$ & $0.92(5)$ \\
1 & 0.133 & $0.207(5)$ [0.203] & $0.443(5)$ [0.434] & $0.775(6)$ [0.775] & $0.91(1)$ & $0.95(1)$ & $1.00(2)$ & $1.00(3)$ & $0.97(3)$ \\
1.5 & 0.252 & $0.335(6)$ & $0.579(8)$ & $0.82(1)$ & $0.92(1)$ & $0.97(2)$ & $0.99(2)$ & $0.98(2)$ & $0.99(2)$ \\
2 & 0.374 & $0.453(6)$ & $0.65(1)$ & $0.856(8)$ & $0.93(1)$ & $1.00(1)$ & $0.97(2)$ & $0.99(2)$ & $0.99(2)$ \\
3 & 0.573 & $0.616(8)$ [0.642] & $0.755(8)$ & $0.87(1)$ & $0.92(1)$ & $0.95(1)$ & $0.96(2)$ & $1.00(2)$ & $1.00(2)$ \\
\end{tabular}
\end{ruledtabular}
\par\medskip

\begin{minipage}{\dimexpr(\textwidth-\columnsep)/2\relax}
\caption{Selection efficiency of the speckle-type pair at fixed $\Pe$, the points of Fig.~\ref{fig:eta}(a): Brownian dynamics on 16 landscape pairs, $\eta=-\ln R/2\beta\sigma u_c$ with $u_c=-0.3057$ and $\ln R=\ln(\langle D[U_+]\rangle/\langle D[U_-]\rangle)$; jackknife errors over pairs in units of the last digit.}
\label{tab:eta12}
\begin{ruledtabular}
\begin{tabular}{ccccc}
$\beta\sigma$ & $\kappa$ & $\eta$ ($\Pe=10^3$) & $\kappa$ & $\eta$ ($\Pe=4\times10^3$) \\ \hline
0.25 & 4000 & $1.10(9)$ & 16000 & $0.97(10)$ \\
0.5 & 2000 & $0.96(5)$ & 8000 & $1.01(5)$ \\
1 & 1000 & $0.997(27)$ & 4000 & $1.023(30)$ \\
1.5 & 667 & $0.984(21)$ & 2667 & $0.972(23)$ \\
2 & 500 & $0.991(23)$ & 2000 & $0.991(20)$ \\
3 & 333 & $0.988(18)$ & 1333 & $0.991(21)$ \\
\end{tabular}
\end{ruledtabular}
\end{minipage}\par\medskip

\begingroup\scriptsize

\caption{Brownian-dynamics simulation sets. $L$: box size (matched ensembles: periods of the valley lattice); $h$: node spacing; $M$: landscapes per run (points that pool independent runs use more: 64 landscapes for the flat levels at $\Pe\ge10^4$, 32 landscape pairs for the speckle-type pair in Table~\ref{tab:speckle}); $N/M$: particles per landscape; $T$: run time in units of $\ell^2/D_s$ ($1/D_s$ for the matched ensembles, whose period is $2\pi$); $\Pe$ is given for passive tracers; schemes: Heun scheme (H) and RK4-drift scheme (RK4, Appendix~\ref{app:methods}). For the plateau with traps, $\beta\sigma$ is that of the background, $\beta\sigma_b$, and the traps are 3--$9\,k_BT$ deep. Every run, with its seeds, is listed in the data repository.}
\label{tab:runs}
\begin{ruledtabular}
\begin{tabular}{lllllllllll}
Set & Sec. & $L/\ell$ & $h$ & $M$ & $N/M$ & $T$ & $\beta\sigma$ & $\kappa$ & $\Pe$ (passive) & Scheme \\ \hline
Gaussian, passive tracer & \ref{sec:layer} & 256, 512, 1024 & $\ell/4$ & 16 & 2048 & 40 & -- & -- & 0.5--$10^{4}$ & H+RK4 \\
Gaussian, odd particle & \ref{sec:layer} & 256, 512, 1024 & $\ell/8$, $\ell/4$ & 16--128 & 2048 & 40--640 & 0.1--2.5 & 0--$1.43\times10^{4}$ & -- & H \\
Gaussian, level-resolved & \ref{sec:levels} & 256 & $\ell/4$ & 16 & 2048 & 40 & 1 & 100--1000 & 10--$10^{4}$ & H \\
Gaussian, drift & \ref{sec:hallsym} & 256 & $\ell/4$ & 16 & 4096--65\,536 & 80--160 & 1--1.5 & 0--1000 & -- & H \\
Skewed & \ref{app:other} & 256 & $\ell/4$ & 16--32 & 2048 & 40--320 & 1 & 0--3000 & -- & H \\
Speckle-type pair & \ref{sec:speckle} & 128, 256, 512 & $\ell/4$ & 16 & 2048--8192 & 40--1280 & 0.25--3 & 0--$3\times10^{4}$ & -- & H+RK4 \\
Speckle-type pair, drift & \ref{sec:hallmirror} & 256 & $\ell/4$ & 16 & 4096 & 80 & 1--2 & 3--5000 & -- & H+RK4 \\
Speckle-type pair, small boxes & \ref{app:methods} & 12 & $0.0236\,\ell$ & 32 & 32\,768 & 40 & 0.05--0.2 & 500--2000 & -- & H+RK4 \\
Matched ensembles & \ref{sec:matched} & 64, 128, 256 per. & per./32 & 2--16 & 1024--2048 & 1000--6000 & 0.5--2 & 0--$2\times10^{4}$ & -- & H+RK4 \\
Reversal families & \ref{sec:reversal} & 16 & $\ell/32$ & 16 & 2048 & 200 & 0.5 & 0--60 & -- & H \\
Flat levels & \ref{sec:flat} & 128, 256 & $\ell/32$, $\ell/16$ & 8--16 & 1024--2048 & 40--160 & 1 & 0--$10^{4}$ & 1--$10^{5}$ & H+RK4 \\
Plateau with traps & \ref{sec:traps} & 256 & $\ell/4$ & 8--64 & 2048 & 160--19\,200 & 0--0.5 & 0--1000 & 0--500 & H \\
\end{tabular}
\end{ruledtabular}
\par\medskip
\endgroup

\end{table*}
\clearpage

\bibliography{refs}

\end{document}